\documentclass[11pt,a4paper]{article}
\usepackage[T1]{fontenc}
\usepackage[utf8]{inputenc}
\usepackage{lmodern}
\usepackage[margin=25mm,top=24mm,bottom=25mm,headheight=15pt]{geometry}
\usepackage{amsmath,amssymb,amsthm,mathtools,microtype,graphicx}
\usepackage{booktabs,array,needspace,placeins,fancyhdr,xurl}
\usepackage[font=small,labelfont=bf]{caption}
\usepackage{tikz}
\usetikzlibrary{arrows.meta,positioning,calc,fit,backgrounds}
\usepackage{hyperref}
\usepackage{bookmark}
\definecolor{coreblue}{HTML}{345A7C}
\definecolor{branchgreen}{HTML}{297F73}
\definecolor{cutorange}{HTML}{B65B32}
\definecolor{palegray}{HTML}{C7CED4}
\tikzset{
 vertex/.style={circle,draw=black!70,fill=white,inner sep=0pt,minimum size=4.3pt},
 core/.style={vertex,draw=coreblue,fill=coreblue,minimum size=5.5pt},
 extra/.style={vertex,draw=branchgreen,fill=branchgreen,minimum size=5.5pt},
 marked/.style={rectangle,draw=coreblue,fill=coreblue,inner sep=0pt,minimum size=6.5pt},
 ghost/.style={vertex,draw=palegray,fill=white},
 selected/.style={draw=coreblue,line width=1.15pt},
 residual/.style={draw=branchgreen,line width=1.1pt},
 removed/.style={draw=cutorange,dashed,line width=.9pt},
 ordinary/.style={draw=black!65,line width=.55pt},
 fade/.style={draw=palegray,dashed,line width=.65pt},
 figtext/.style={font=\small,align=center},
 annotation/.style={font=\footnotesize,align=center},
 arrow/.style={-{Stealth[length=2mm]},draw=black!65,line width=.65pt}
}
\newcommand{\opt}{\operatorname{opt}}
\newcommand{\ord}[1]{|V(#1)|}
\newcommand{\sz}[1]{|E(#1)|}

\newcommand{\RR}{\mathbb{R}}

\allowdisplaybreaks[2]
\definecolor{blueink}{HTML}{204E70}
\definecolor{greenink}{HTML}{146E64}
\definecolor{rust}{HTML}{A64421}

\hypersetup{colorlinks=true,linkcolor=blueink,urlcolor=blueink,citecolor=greenink}

\newtheorem{theorem}{Theorem}
\newtheorem{lemma}[theorem]{Lemma}
\newtheorem{proposition}[theorem]{Proposition}
\newtheorem{corollary}[theorem]{Corollary}
\newcounter{companion}[theorem]

\newtheorem{addtheorem}[companion]{Theorem}
\newtheorem{addlemma}[companion]{Lemma}
\newtheorem{addcorollary}[companion]{Corollary}
\newcommand{\OPT}{\operatorname{OPT}}
\newcommand{\eps}{\varepsilon}
\newcommand{\poly}{\operatorname{poly}}

\newcommand{\stref}[1]{\ref{st:#1}}

\tikzset{pt/.style={circle,fill=blueink,inner sep=2pt},dotg/.style={pt,fill=greenink},
 link/.style={-{Stealth[length=1.8mm,width=1.4mm]},draw=black!66,line width=.63pt,shorten <=1.6pt,shorten >=1.6pt,rounded corners=2.4pt},
 cell/.style={draw=blueink,fill=blueink!4,rounded corners=2pt,text width=3.75cm,minimum height=1.04cm,inner sep=3pt,align=center,font=\small},
 goalbox/.style={cell,draw=greenink,fill=greenink!5},
 inkline/.style={line width=1.05pt,draw=blueink},
 keep/.style={line width=1.15pt,draw=greenink}, cut/.style={draw=rust,dashed,thick}}
\definecolor{ink}{HTML}{172F47}
\definecolor{teal}{HTML}{006B69}
\definecolor{brick}{HTML}{9B3032}
\definecolor{pale}{HTML}{EDF5F4}
\newcommand{\cC}{\mathcal{C}}\newcommand{\cD}{\mathcal{D}}

\tikzset{v/.style={circle,fill=ink,draw=ink,inner sep=2.2pt},mid/.style={circle,fill=white,draw=teal,line width=.72pt,inner sep=1.75pt},pin/.style={v,fill=brick,draw=brick},seg/.style={draw=ink,line width=.72pt},conn/.style={draw=brick,line width=1pt},box/.style={font=\sffamily\footnotesize,inner sep=4pt,minimum height=8mm,rounded corners=2pt,draw=teal!70,fill=pale,align=center,text=ink},arr/.style={-{Latex[length=1.75mm]},shorten >=1.5pt,shorten <=1.5pt,line width=.65pt,draw=ink!85}}

\newcommand{\el}{\ell_1}
\newcommand{\ZZ}{\mathbb Z}
\newcommand{\td}{\operatorname{td}}
\newcommand{\tw}{\operatorname{tw}}
\newcommand{\pw}{\operatorname{pw}}

\hypersetup{pdftitle={Maximum Common Edge Subgraphs of Forests and Graphs of Bounded Width},
 pdfauthor={Bodhayan Roy and Vorapong Suppakitpaisarn},
 pdfsubject={Approximation algorithms for forests, bounded width and bounded treedepth},
 bookmarksnumbered=true,linkcolor=ink,citecolor=teal,urlcolor=teal}
\title{\bfseries Maximum Common Edge Subgraphs\\[2pt] of Forests and Graphs of Bounded Width}
\author{Bodhayan Roy\\[-1pt]{\small Indian Institute of Technology Kharagpur}
\and Vorapong Suppakitpaisarn\\[-1pt]{\small The University of Tokyo}}
\date{18 December 2026}
\begin{document}
\maketitle
\begin{abstract}
How many edges can two graphs share after relabelling? We allow disconnected common subgraphs and impose no condition on nonedges. For two forests we give a deterministic relative EPTAS. For a graph of fixed arboricity at most $a$ against a fixed proper minor-closed class we obtain an $(a+\varepsilon)$-approximation. When both pathwidths are at most two, the factor improves to $7/5+\varepsilon$, although the problem is APX-complete even on two 2-vertex-connected bipartite graphs.

We characterize the proper minor-closed classes admitting a PTAS against planar graphs, assuming $\mathrm P\ne\mathrm{NP}$. One outerplanar host suffices. The first hard pair of treedepth bounds is $(3,4)$, also for products of edge weights with bounded alphabet sizes. With unrestricted weights it drops to $(2,3)$, already for a star forest against caterpillars of diameter at most six. For weighted forests, bounding one host's maximum degree gives a relative EPTAS. A key tool is a deterministic list of partial bipartite matchings approximating every attainable vector of logarithmically many scores in relative $\ell_1$ error.
\end{abstract}

\section{Introduction}\label{intro}

Let $G$ and $H$ be two forests with $n$ vertices each. If both are paths, a relabelling can preserve all $n-1$ edges. If $G$ is a star and $H$ is a nonempty matching, only one edge can be preserved. The latter example persists when each forest has at least $(n-1)/2$ edges. Thus an approximation that loses a small fraction of the input size can miss the entire optimum. We ask when a polynomial-time algorithm can preserve almost as many edges as the best relabelling.

\paragraph{The problem.}
All graphs are finite, simple and undirected, except where multigraphs are expressly allowed. A common subgraph is a graph $F$ with injective maps to $G$ and to $H$ taking edges to edges. It may have many components. Two vertices nonadjacent in $F$ may be adjacent in either image. We discard isolated vertices of $F$ freely. We call $G,H$ the hosts. Pad the smaller host with isolated vertices to order $n=\max\{|V(G)|,|V(H)|\}$. With unit weights, the objective is to maximize $|E(F)|$.

In the weighted problem the weights are nonnegative rationals, of total binary encoding length $L$. Write $a_{uv}$ and $b_{xy}$ for the weights in $G$ and $H$, setting missing entries to zero. Each selected edge earns the product of its image weights. In either version the optimum is
\begin{equation}\label{eq:objective}
 K=\OPT(G,H)=\max_{\pi:V(G)\,\to\, V(H)\ \mathrm{bijective}}
 \ \sum_{\{u,v\}\in\binom{V(G)}2} a_{uv} b_{\pi(u)\pi(v)}.
\end{equation}
Indeed, two embeddings specify a partial bijection that can be extended arbitrarily, with no loss of profit. Conversely, take all pairs contributing positively to a bijection. This equivalence will let us build a solution on only the vertices used by its edges. In particular a matching of $j$ edges in each host always gives a common graph consisting of $j$ independent edges, even if either host has extra edges between their endpoints. We drop edges of weight zero and return the empty graph if either host has no positive edge.

A $\rho$-approximation for $\rho\ge1$ returns value at least $K/\rho$. A relative polynomial-time approximation scheme (PTAS) returns at least $(1-\varepsilon)K$ for each fixed $0<\varepsilon<1$. An efficient PTAS (EPTAS) has running time $f(1/\varepsilon)(n+L)^{O(1)}$, with fixed structural parameters also allowed in $f$. We may take accuracies rational. An additive scheme with error $\varepsilon n$ returns at least $K-\varepsilon n$. Throughout, the algorithms produce embeddings. Our dichotomies separate a PTAS from APX-hardness under the usual assumption $\mathrm P\ne\mathrm{NP}$.

\paragraph{Context.}
Equation~\eqref{eq:objective} is the undirected adjacency-matrix case of maximum quadratic assignment, with each unordered pair counted once. Makarychev, Manokaran and Sviridenko~\cite{mms} study the general problem. For binary symmetric matrices, minimizing the squared Frobenius distance under simultaneous permutation of rows and columns gives the same optimizers, since its value is $2|E(G)|+2|E(H)|-4K$ at optimum. This additive translation can change approximation ratios. See Grohe, Rattan and Woeginger~\cite{grohe} for the graph similarity problem. Requiring the common graph to be connected also changes the question. For example, Akutsu and Tamura~\cite{at} treat the connected problem on bounded-degree outerplanar graphs.

For two forests Rautenbach and Werner~\cite[Theorems 1 and 2]{rw} give a factor four and an additive scheme with error $\varepsilon n$. Our first result gives a relative EPTAS. Two steps are needed. We find small subforests in which nearly all the optimum survives, and we control the polynomial exponent in the additive step. For weighted forests the picture changes even on caterpillars, trees in which all vertices of degree at least two lie on a path. We obtain a degree-sensitive scheme and hardness with logarithmically many weight values.

\paragraph{Beyond forests.}We write MCES for the maximum common edge subgraph problem. At width two a pair of vertices can have arbitrarily many common neighbors. Theorem~\ref{omain} identifies the obstruction to a PTAS against planar graphs. It requires many such pairs sharing a center and many disjoint copies of this configuration. Theorem~\ref{two} gives hardness even when neither host has a cut vertex. When both hosts have bounded treedepth, Theorems~\ref{tmain} and~\ref{wclass} locate the first hard pairs for unit weights, fixed alphabets and unrestricted weights.

A host component can supply several common components to different partners. We describe the pieces it supplies by a vector of scores. Matching two roots fixes the destination of pieces incident to those roots, while the others remain available globally. Related work studies matching with multiple budgets or objectives \cite{cvz,grandoni} and packing with additional budgets \cite{agtw}. Here one list must cover every attainable score vector. The score of two compatible supplies $u,v$ is $\sum_i\min(u_i,v_i)$, so changing the two vectors by total $\ell_1$ distance $\delta$ costs at most $\delta$ in profit. Section~\ref{vectors} proves that we can allow logarithmically many coordinates by controlling the total absolute error relative to the vector's mass.

\subsection{Results and proof organization}\label{guide}
Table~\ref{tab:results} lists the principal guarantees. The appendix guide on page~\pageref{guidea} covers further algorithms and limitations. The proofs for forests can be read independently of the machinery for larger widths. The notation $a\le b$ refers to fixed upper bounds on the respective width or depth parameters, with $a\ge1$. A fixed alphabet bounds the number of distinct positive weights in a host. The weights themselves may be part of the input.

\begin{table}[!htbp]\centering
\caption{Principal results. The last two columns link to the statement and its page. All guarantees are deterministic.}\label{tab:results}
\fontsize{9.4}{11.4}\selectfont\renewcommand{\arraystretch}{1.00}
\begin{tabular*}{\linewidth}{@{\extracolsep{\fill}}llrr@{}}
\toprule
Hosts or auxiliary problem & Guarantee & No. & Page\\\midrule
\multicolumn{4}{@{}l}{\textbf{Unit weights}}\\
Two forests & Relative EPTAS & \ref{thm:main} & \pageref{thm:main}\\
Treewidth $a,b$ & $a+\varepsilon$, PTAS if one degree is bounded & \ref{twapprox} & \pageref{twapprox}\\
One minor-closed class vs.\ planar & Dichotomy by excluded bundles & \ref{omain} & \pageref{omain}\\
Bipartite, pathwidth two & APX-complete even without cut vertices & \ref{two} & \pageref{two}\\
Nearly outerplanar vs.\ planar & Relative PTAS & \ref{outerplanar} & \pageref{outerplanar}\\
Arboricity $a$ vs.\ minor-closed & $a+\varepsilon$ for a fixed proper class & \ref{forestdecomp} & \pageref{forestdecomp}\\
Treedepth $a,b$ & PTAS if $a\le2$ or $b\le3$, hard otherwise & \ref{tmain} & \pageref{tmain}\\
A local exceptional vertex & PTAS with bounded global exceptions & \ref{ext} & \pageref{ext}\\
Pathwidth at most two & $7/5+\varepsilon$ & \ref{pwapprox} & \pageref{pwapprox}\\
\midrule
\multicolumn{4}{@{}l}{\textbf{Products of edge weights}}\\
Forests, one degree bounded & Relative EPTAS & \stref{degree} & \pageref{st:degree}\\
Star forest vs.\ forest & Scheme parameterized by profiles & \stref{supply} & \pageref{st:supply}\\
Two connected caterpillars & APX-hard with $O(\log n)$ weights & \stref{apx} & \pageref{st:apx}\\
Restricted source profiles & Polynomial and quasi-polynomial schemes & \stref{types} & \pageref{st:types}\\
Forests, one side unweighted & $2+\varepsilon$ & \stref{parity} & \pageref{st:parity}\\
Small core and separate stars & Exact and parameterized algorithms & \stref{exact}, \stref{balanced} & \pageref{st:exact}, \pageref{st:balanced}\\
Bounded alphabets & PTAS under two bounded-core conditions & \ref{weighted} & \pageref{weighted}\\
Star forest vs.\ short caterpillars & APX-hard at diameter at most six & \ref{weighted-short} & \pageref{weighted-short}\\
Treedepth $a,b$ & First hard pair $(3,4)$ or $(2,3)$ & \ref{wclass} & \pageref{wclass}\\
\midrule
\multicolumn{4}{@{}l}{\textbf{Tools}}\\
Partial bipartite matchings & Relative $\ell_1$ lists in logarithmic dimension & \ref{m} & \pageref{m}\\
Packing with specified vertices & Relative PTAS at fixed pathwidth & \ref{pack} & \pageref{pack}\\
Assembly by root pairs & Relative PTAS for the represented score & \ref{assemble} & \pageref{assemble}\\
\bottomrule
\end{tabular*}
\end{table}

\begin{figure}[!htbp]\centering
\begin{tikzpicture}[every node/.style={box,minimum width=3.35cm,minimum height=.93cm}]
\node (p) at (0,0) {\ref{p}\enspace Path lists};
\node (l) at (9.5,0) {\ref{l}\enspace Light edges};
\node (c) at (0,-1.68) {\ref{catalogue}\enspace Packing lists};
\node (m) at (6.35,-1.68) {\ref{m}\enspace Matching lists};
\node (q) at (0,-3.36) {\ref{pack}\enspace Pins};
\node (a) at (4.72,-3.36) {\ref{assemble}\enspace Root pairs};
\node (t) at (9.5,-3.36) {\ref{third}\enspace Third solution};
\draw[arr](p)--(c);\draw[arr](p.east)--++(1.65,0) -- (m.north west);
\draw[arr](l)--(m);\draw[arr](c)--(q);\draw[arr](c.south east)--(a.north west);
\draw[arr](m)--(a);\draw[arr](m)--(t);
\end{tikzpicture}
\caption{How the list algorithms are used. The root-pair algorithm combines a packing list for each region with a matching list for the collection of regions. The pathwidth-two algorithm also uses path lists directly.}\label{fig:overview}
\end{figure}
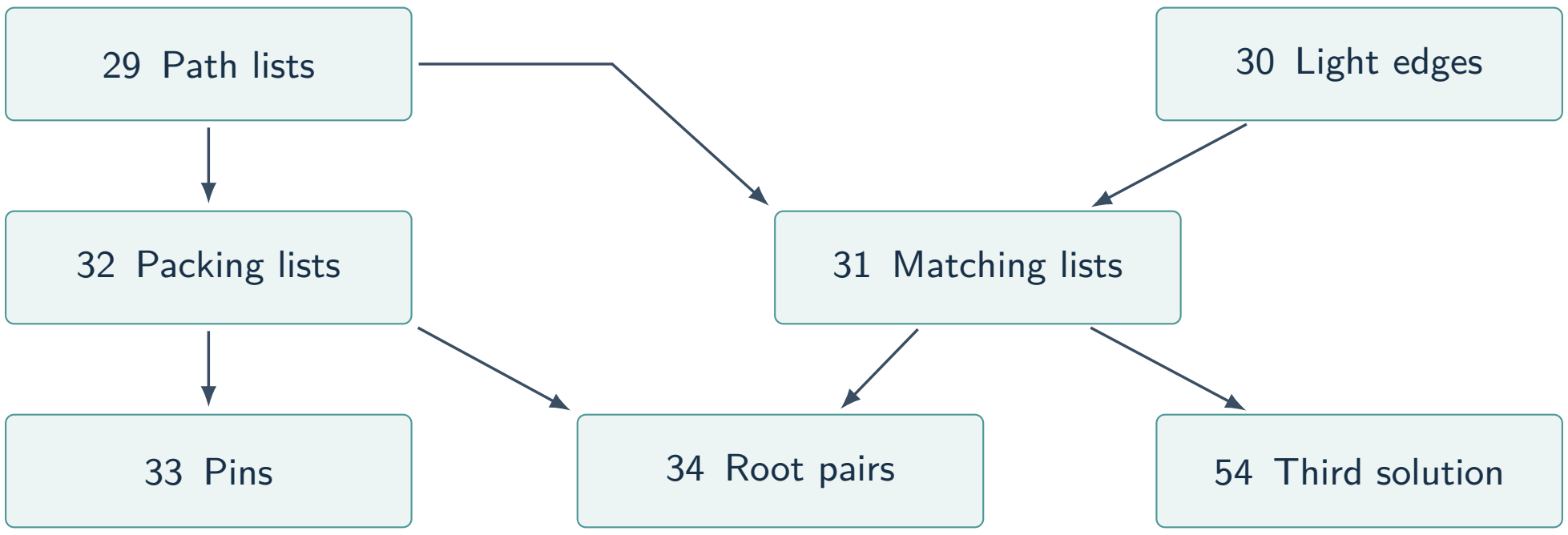

The two forest arguments have their own diagrams in Figures~\ref{fig:dependencies} and~\ref{fig:map}. Figure~\ref{fig:overview} shows where the two types of lists enter the rest of the paper. The table below it identifies the additional statements used in the applications. A repeated number in the diagram denotes the same statement.

\begin{center}\small
\renewcommand{\arraystretch}{1.00}
\begin{tabular}{@{}ll@{}}
\toprule
Argument & Statements used\\\midrule
\ref{thin}\quad Minor-closed classes & \ref{layers} (layers)\\
\ref{twapprox}\quad Treewidth approximation & \ref{layers}, \ref{onecore} (one core vertex), \ref{pack}\\
\ref{omain}\quad One restricted side & \ref{thin}, \ref{struct} (cores), \ref{pack}, \ref{ohard} (bundles)\\
\ref{two}\quad No cut vertices & \ref{ohard} and the connector construction\\
\ref{tmain}\quad Treedepth & \ref{pack}, \ref{roots} (aligned roots), \ref{assemble}, \ref{thard} (split clauses)\\
\ref{ext}\quad Exceptional vertices & \ref{thin}, \ref{roots}, \ref{struct}, \ref{assemble}\\
\ref{weighted}\quad Fixed alphabets & \ref{thin}, \ref{roots}, \ref{catalogue}, \ref{assemble}\\
\ref{wclass}\quad Weighted treedepth & \ref{weighted}, \ref{thard}, \ref{identity-weights}, \ref{weighted-short} (short caterpillars)\\
\ref{twochoices}\quad First two solutions & \ref{pairs} (private neighbors), \ref{pack} and the degree split\\
\ref{bonus}\quad Pairing score & \ref{pairs}, \ref{offers} (leaf allocation)\\
\ref{third}\quad Third solution & \ref{bonus}, \ref{p}, \ref{m}\\
\ref{pwapprox}\quad Pathwidth two & \ref{twochoices}, \ref{third}\\
\bottomrule
\end{tabular}
\end{center}
\FloatBarrier

\subsection{Width and two elementary bounds}
A tree decomposition of a graph is a tree of bags of vertices. Each vertex occurs in a nonempty connected set of bags, and some bag contains both ends of each edge. The width is the maximum bag size minus one. The minimum width is the treewidth $\tw$. Restricting the tree to a path gives the pathwidth $\pw$. For fixed bounds one may construct the required decompositions in polynomial time~\cite{bk}. We define treedepth by the height of a rooted forest in Section~\ref{width}. A graph class is minor-closed if it is closed under taking subgraphs and contracting edges. It is proper if it omits some graph.

\paragraph{Star forests.}
A star with $p$ leaves can supply at most one component containing an edge, because every such edge uses its center. Thus for two unweighted star forests we pair the stars by decreasing size and take the smaller size in each pair. Indeed, at every integer level $j\ge1$ the number of pairs contributing at least $j$ is bounded by the smaller number of stars reaching $j$ on the two sides. The same pairing attains all these bounds. In the weighted version sort each star's weights in decreasing order, pad by zeros, and use the dot product as the profit for a pair. Interchanging two out-of-order partners increases the profit by the product of the two differences. Maximum-weight bipartite matching of stars is therefore exact, also for stars with one edge.

Following the parity approach of Akutsu and Halld\'orsson~\cite{akutsu}, root every tree of a forest and separate the edges according to the parity of the child's depth. Each part is a star forest. The edges of an optimum fall into four classes according to their parities in the two embeddings. The best of the four exact solutions has value at least $K/4$ for arbitrary weights. Uniform independent parity choices give the same guarantee in expectation.

\paragraph{Forest partitions.}
Given partitions into $a$ and $b$ forests, respectively, some pair carries at least $K/(ab)$. Any forest factor $\rho$ therefore gives $\rho ab$. For unit weights Theorem~\ref{thm:main} with relative error $\varepsilon/(ab+\varepsilon)$ gives $ab+\varepsilon$ for fixed bounds. A graph of treewidth at most $k$ has a vertex of degree at most $k$ in every nonempty subgraph. Restrict the decomposition and contract neighboring bags when one contains the other. A vertex private to a leaf bag has all neighbors in that bag. A single bag also suffices. Delete such vertices successively and give the edges to still present neighbors distinct colors from $k$ choices. A monochromatic cycle is impossible at its first deleted vertex. Thus we have elementary factors $4k^2$ for arbitrary weights and $k^2+\varepsilon$ for unit weights at width $k$. Section~\ref{width} reduces the latter dependence to linear.

\FloatBarrier

\section{A relative scheme for two forests}\label{forests}
Consider first the case in which every edge has weight one. We write $\opt(G,H)$ for the largest number of common edges. Two forests may each have linearly many edges and still have very small overlap. Our first step will reduce the order of both inputs to a multiple of their overlap.
\begingroup\begin{theorem}\label{thm:main}
For every $\varepsilon\in(0,1)$, the largest common subgraph problem on two forests admits a deterministic $(1-\varepsilon)$-approximation in time $f(1/\varepsilon)n^{O(1)}$. The algorithm returns the subgraph and its embeddings in the two forests.
\end{theorem}\endgroup

The proof consists of two parts. First, we prune the inputs until their orders are proportional to the optimum, using a small core in one forest and a catalogue of rooted trees in the other. Second, we give an additive scheme with a fixed polynomial exponent. The latter uses a configuration LP and rounds a fractional bipartite matching with a bounded number of additional equations, in the spirit of the multi-objective matching algorithms of Grandoni et al.~\cite{grandoni}. After compression, an error proportional to the input order is also proportional to the original optimum.

\begin{figure}[htbp]
\centering
\begin{tikzpicture}[
depbox/.style={draw=black!65,rounded corners=2pt,inner xsep=4pt,inner ysep=4pt,minimum height=1.13cm,text width=2.9cm,align=center,font=\small},
 compbox/.style={depbox,fill=coreblue!7,draw=coreblue},
 algbox/.style={depbox,fill=branchgreen!7,draw=branchgreen},
 resultbox/.style={depbox,fill=cutorange!7,draw=cutorange},
 depedge/.style={-{Stealth[length=2.0mm,width=1.5mm]},draw=black!75,line width=.65pt,rounded corners=2.5pt,shorten <=1pt,shorten >=1pt}
]
\node[font=\small\bfseries,text=coreblue] at (3.5,0.98) {Compression};
\node[font=\small\bfseries,text=branchgreen] at (11.25,0.98) {Additive approximation};
\node[compbox] (templates) at (1.7,0) {Lemma~\ref{lem:templates}\\Rooted templates};
\node[compbox] (down) at (5.3,0) {Lemma~\ref{lem:downward}\\Downward\\embedding};
\node[compbox] (storage) at (5.3,-1.85) {Lemma~\ref{lem:storage}\\Storage at\\marked roots};
\node[compbox] (small) at (1.7,-4.0) {Lemma~\ref{lem:smaller}\\Smaller-host\\pruning};
\node[compbox] (large) at (5.3,-4.0) {Lemma~\ref{lem:larger}\\Larger-host\\pruning};
\node[resultbox,text width=3.55cm] (comp) at (3.5,-5.95) {Theorem~\ref{thm:compression}\\Compression to order\\$O_\eta(K)$};
\node[algbox] (round) at (9.4,-1.85) {Lemma~\ref{lem:round}\\Matching rounding};
\node[algbox] (config) at (13.1,-1.85) {Lemma~\ref{lem:config}\\Local\\configurations};
\node[algbox,text width=3.35cm] (bound) at (11.25,-4.0) {Lemma~\ref{lem:bounded-additive}\\Bounded-branch\\scheme};
\node[resultbox,text width=3.55cm] (add) at (11.25,-5.95) {Theorem~\ref{thm:additive}\\Additive EPTAS};
\node[resultbox,text width=3.8cm] (main) at (7.375,-8.0) {Theorem~\ref{thm:main}\\Relative EPTAS};
\draw[depedge] (templates.south) -- (1.7,-3.0) -- (4.5,-3.0) -- ([xshift=-.8cm]large.north);
\draw[depedge] (down.south) -- (storage.north);
\draw[depedge] (storage.south) -- (large.north);
\draw[depedge] (down.east) -- (7.30,0) -- (7.30,-4.0) -- (large.east);
\draw[depedge] (small.south) -- (1.7,-5.0) -- (2.65,-5.0) -- ([xshift=-.85cm]comp.north);
\draw[depedge] (large.south) -- (5.3,-5.0) -- (4.35,-5.0) -- ([xshift=.85cm]comp.north);
\draw[depedge] (round.south) -- (9.4,-3.0) -- (10.5,-3.0) -- ([xshift=-.75cm]bound.north);
\draw[depedge] (config.south) -- (13.1,-3.0) -- (12.0,-3.0) -- ([xshift=.75cm]bound.north);
\draw[depedge] (bound.south) -- (add.north);
\draw[depedge] (comp.south) -- (3.5,-7.0) -- (6.625,-7.0) -- ([xshift=-.75cm]main.north);
\draw[depedge] (add.south) -- (11.25,-7.0) -- (8.125,-7.0) -- ([xshift=.75cm]main.north);
\end{tikzpicture}
\caption{Direct proof dependencies for the forest scheme. The two branches are independent until the proof of Theorem~\ref{thm:main}.}
\label{fig:dependencies}
\end{figure}
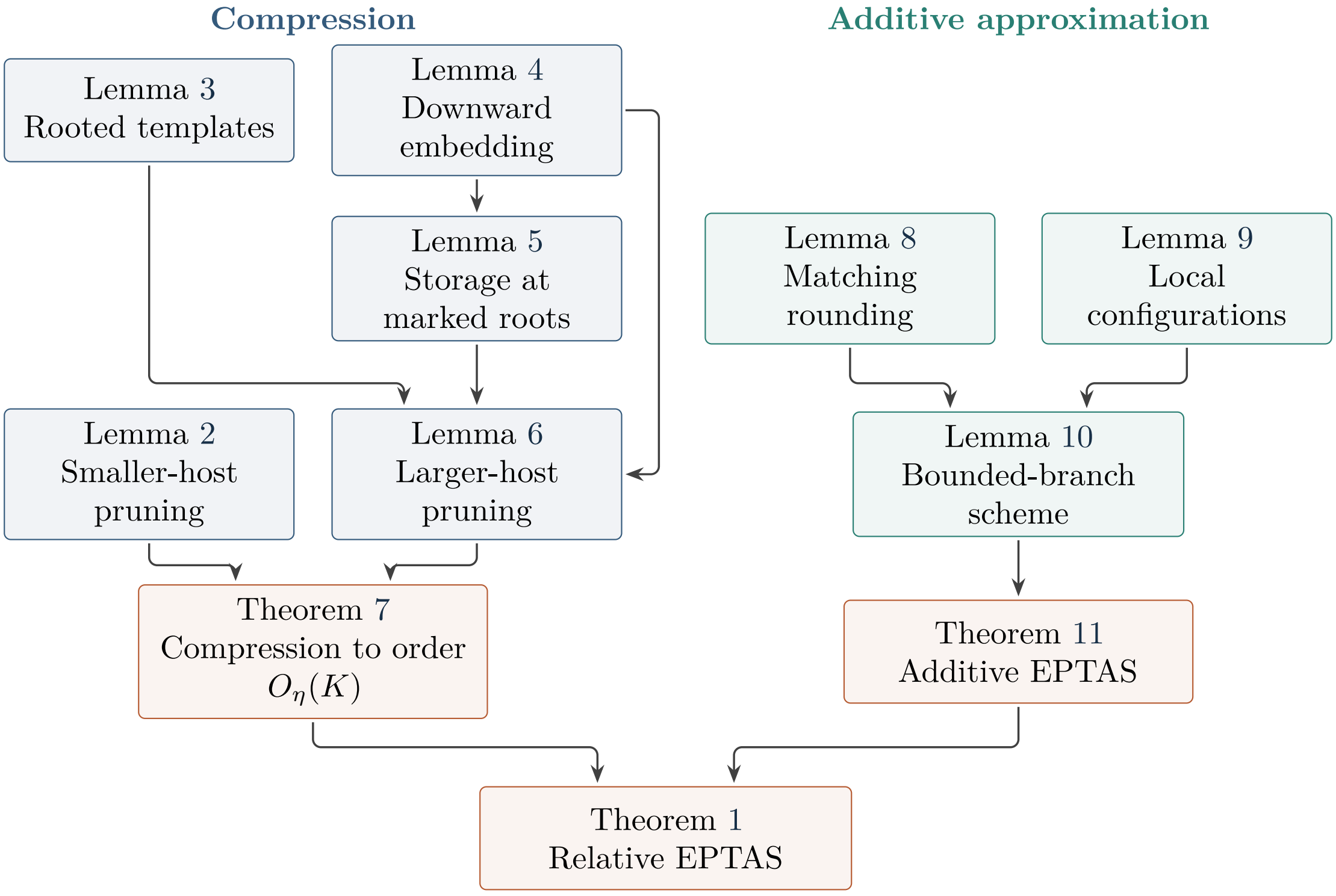

Figure~\ref{fig:dependencies} records the direct proof dependencies. An arrow points from a statement to a statement whose proof uses it.

\paragraph{Notation.}
For a graph $X$, write $\nu(X)$ for its maximum matching size, $\deg_X(v)$ for the degree of $v$, and $|X|=\ord{X}$ for its order. For a rooted tree, a branch at its root is a connected component after deletion of the root, rooted at the vertex adjacent to the deleted root. A downward embedding of a rooted tree into a rooted forest is an injective edge-preserving map taking children to children. All subgraphs considered below are ordinary subgraphs. When we delete edges or vertices from a common subgraph, we restrict both embeddings to the resulting graph. Polynomial-time algorithms for maximum matching, bipartite matching and rational linear programming are used throughout. In this section $n$ is any upper bound on the orders of the input forests. A running time of the form $f(\theta)n^{O(1)}$ means that $f$ is computable and the polynomial exponent is independent of the parameter tuple $\theta$. Unless otherwise stated, the algorithms are deterministic. The accuracy parameters may be taken to be rational.
\subsection{Compression of the input forests}\label{sec:compression}
Our aim is to remove vertices that are redundant for a nearly optimal common subgraph. A single high-degree star may account for almost the entire optimum. We first reduce the forest with the smaller matching number, and then use the reduced forest to bound the resources needed in the other host. Throughout this section fix $0<\eta<1/10$ and write $K$ for the optimum of the two forests under consideration. Neither compression algorithm is given $K$ or a witnessing common subgraph.

\subsubsection{Pruning the forest with smaller matching number}

A matching of size $k$ is just the disjoint union of $k$ edges. Hence the smaller matching number is at most $K$. The forest attaining it has a small vertex cover, which we enlarge to obtain a core with only leaves outside it (apart from isolates). The task is to bound the leaf bundles without discarding many edges of an optimum.

\begin{lemma}\label{lem:smaller}
If $\nu(G)\leq\nu(H)$, one can find a subforest $A\subseteq G$ in time $f_1(1/\eta)n^{O(1)}$ such that
\[
 |A|\leq C_1(\eta)K,\qquad \opt(A,H)\geq(1-3\eta)K.
\]
\end{lemma}
\begin{proof}
Put $K=\opt(G,H)$. If either forest has no edge, then $K=0$ and we return the empty forest. Otherwise, let $C_0$ be the set of endpoints of a maximum matching in $G$. Since a matching of $\nu(G)$ edges is a common subgraph of $G$ and $H$, we have $\nu(G)\leq K$. The set $C_0$ is a vertex cover. Let $X$ be the set of vertices outside $C_0$ of degree at least two. As $G[C_0\cup X]$ is a forest and every member of $X$ has at least two neighbors in $C_0$, we have $2|X|\leq |C_0|+|X|$. Put $C=C_0\cup X$. Thus
\begin{equation}\label{eq:core}
 |C|\leq 4K.
\end{equation}
Every nonisolated vertex outside $C$ is a leaf with its unique neighbor in $C$. We call these the private leaves of that neighbor. Figure~\ref{fig:core} illustrates the distinction between the matching endpoints, the added vertices, and the private leaves. For $v\in C$, let $L_v$ denote its number of private leaves and put $c_v=1+\deg_{G[C]}(v)$. Since $G[C]$ is a forest,
\begin{equation}\label{eq:cv}
 \sum_{v\in C}c_v\leq 3|C|\leq12K.
\end{equation}

\begin{figure}[htbp]
\centering
\begin{tikzpicture}[x=1cm,y=1cm]
\foreach \shift/\lab in {0/{The forest $G$},7.1/{After pruning}}{
 \begin{scope}[shift={(\shift,0)}]
 \node[figtext] at (2.4,1.5) {\lab};
 \coordinate (a) at (1,0); \coordinate (x) at (2.4,0); \coordinate (b) at (3.8,0);
 \coordinate (a0) at (.25,1); \coordinate (b0) at (4.55,1);
 \draw[ordinary] (a)--(x)--(b);
 \draw[selected,line width=1.6pt] (a)--(a0) (b)--(b0);
 \foreach \i/\xx/\yy in {1/-.05/-.65,2/.4/-1.12,3/1.05/-1.25,4/1.65/-.97,5/3.15/-.97,6/3.75/-1.25,7/4.4/-1.12,8/4.85/-.65}{
   \coordinate (l\i) at (\xx,\yy);
   \ifnum\i<5 \def\parent{a}\else\def\parent{b}\fi
   \ifdim\shift pt=0pt
     \draw[ordinary] (\parent)--(l\i); \node[vertex] at (l\i){};
   \else
     \ifnum\i=2 \draw[ordinary] (\parent)--(l\i);\node[vertex] at (l\i){};
     \else\ifnum\i=3 \draw[ordinary] (\parent)--(l\i);\node[vertex] at (l\i){};
     \else\ifnum\i=6 \draw[ordinary] (\parent)--(l\i);\node[vertex] at (l\i){};
     \else \draw[fade] (\parent)--(l\i);\node[ghost] at (l\i){};
     \fi\fi\fi
   \fi
 }
 \foreach \v in {a,b,a0,b0}{\node[core] at (\v){};}
 \node[extra] at (x){};
 \node[annotation,above=4pt] at (x) {$x$};
 \node[draw=coreblue!60,rounded corners=4pt,densely dotted,fit=(a)(a0)(x)(b)(b0),inner sep=7pt] {};
 \node[font=\footnotesize,text=coreblue] at (2.4,.83){$C$};
 \end{scope}
}
\draw[arrow] (5.2,0)--(6.6,0) node[midway,above,font=\footnotesize]{prune};
\node[core] at (.1,-1.93){};\node[anchor=west,font=\footnotesize] at (.22,-1.93){$C_0$: matching endpoints};
\node[extra] at (4.45,-1.93){};\node[anchor=west,font=\footnotesize] at (4.57,-1.93){$X$: added vertices};
\node[vertex] at (8,-1.93){};\node[anchor=west,font=\footnotesize] at (8.12,-1.93){private leaves};
\end{tikzpicture}
\caption{A maximum matching of size two (thick edges) gives $C_0$. The vertex $x$ is added to the core because it has two neighbors in $C_0$. Pruning preserves the core and retains selected private leaves. The dashed pale edges on the right are omitted. The retained counts in this illustration are schematic.}
\label{fig:core}
\end{figure}
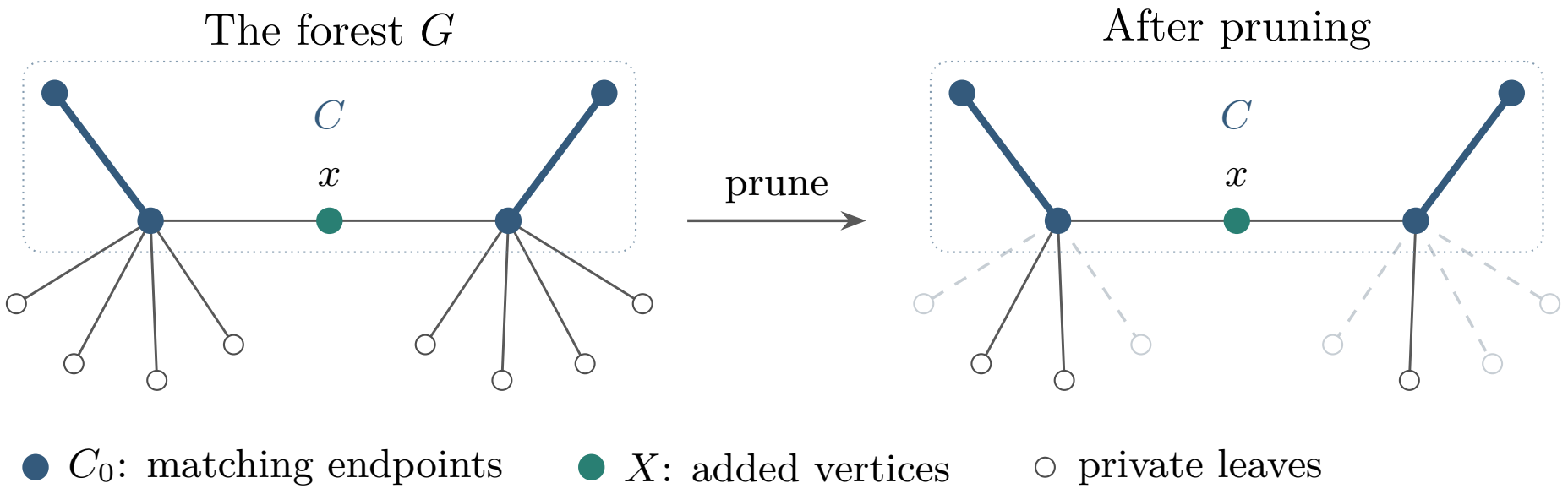

\emph{Construction.}
We keep a baseline number of leaves proportional to the local core degree. A second set of reservations protects large stars that cannot be kept by this baseline alone. Set $R=\lceil8/\eta\rceil$ and $M=\lceil1/\eta\rceil$. Consider the sequence of positive integers $s_0,s_1,\ldots$ given by $s_0=1$ and
\[
 s_{i+1}=s_i+\max\{1,\lfloor\eta s_i\rfloor\}.
\]
For each positive integer $\ell$, the largest grid point $s\leq\ell$ satisfies $s\geq\ell/(1+\eta)$. If $\eta s<1$, then $s_{i+1}=s+1$ and $\ell=s$. Otherwise the next point is at most $(1+\eta)s$. Also $s_{i+1}\geq(1+\eta/2)s_i$, since $\max\{1,\lfloor x\rfloor\}\geq x/2$ for $x\geq0$. It follows that for every $z\geq1$,
\begin{equation}\label{eq:grid}
 \sum_{i:s_i\leq z}s_i\leq (1+2/\eta)z.
\end{equation}
Fix an ordering of the private leaves at every core vertex. For each $T\in\{1,R,\ldots,R^{M-1}\}$ construct a subforest $A_T$ as follows. Retain $G[C]$ and the first $\min\{L_v,Tc_v\}$ private leaves at every $v\in C$, together with their incident edges. For every grid point $s$ not exceeding $n$, define
\[
 E_s=\{v\in C:L_v\geq s,\ c_v\leq (1+\eta)s/(RT)\},\qquad
 N_H(s)=|\{u\in V(H):\deg_H(u)\geq s\}|.
\]
Let $P_s$ consist of $\min\{|E_s|,N_H(s)\}$ vertices of $E_s$ with largest $c_v$, breaking ties arbitrarily. For each $v\in P_s$ retain at least the first $s$ private leaves of $v$. Output $A=\bigcup_T A_T$.

\emph{Preservation of a common subgraph.}
Fix an optimum common forest with its embeddings in $G,H$. In its embedding in $G$ let $\ell_v$ count the selected private-leaf edges at $v$. Since $\sum_v\ell_v\leq K$ and the $M$ intervals $(R^j,R^{j+1}]$ are disjoint, there is a threshold $T$ for which
\[
 \sum_{v:T<\ell_v/c_v\leq RT}\ell_v\leq K/M\leq\eta K.
\]
Call a center low, middle or high according as $\ell_v\leq Tc_v$, $Tc_v<\ell_v\leq RTc_v$, or $\ell_v>RTc_v$ (Figure~\ref{fig:bands}). Thus the baseline suffices for low centers, the middle band has small total mass, and a high center uses many more leaf edges than core edges. Delete all selected private-leaf edges at middle centers. At high centers delete all selected incident core edges, losing at most
\[
 \sum_{v\text{ high}}c_v\leq\frac{1}{RT}\sum_{v\text{ high}}\ell_v\leq K/R
\]
edges. The high pieces are now disjoint stars. Round each of their degrees $\ell_v$ down to its greatest grid point $s$, losing at most $\eta K$ further edges. Its center belongs to $E_s$ because $L_v\geq\ell_v\geq s$ and $RTc_v<\ell_v\leq(1+\eta)s$. The remaining stars have distinct centers in each host. In particular, there are at most $N_H(s)$ star demands of size at least $s$.

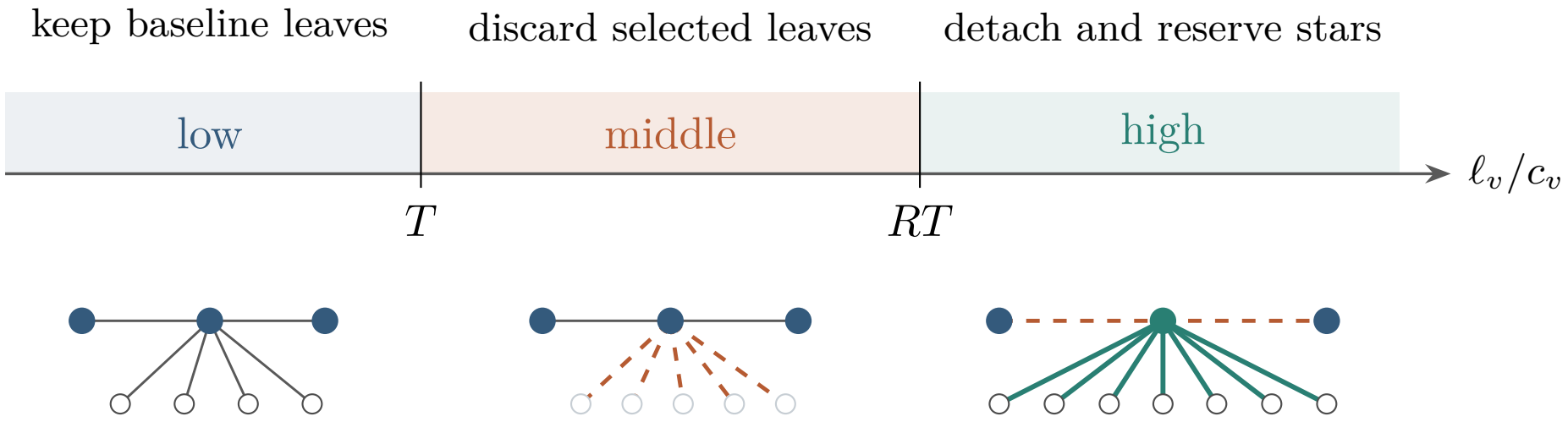
\begin{figure}[htbp]
\centering
\begin{tikzpicture}[x=1cm,y=1cm]
 \fill[coreblue!9] (.35,0) rectangle (3.6,.64);
 \fill[cutorange!13] (3.6,0) rectangle (7.5,.64);
 \fill[branchgreen!10] (7.5,0) rectangle (11.25,.64);
 \draw[arrow] (.35,0)--(11.65,0) node[right,font=\footnotesize]{$\ell_v/c_v$};
 \foreach \x/\l in {3.6/T,7.5/RT}{\draw (\x,-.11)--(\x,.72);\node[below,font=\small] at (\x,-.11){$\l$};}
 \node[figtext,text=coreblue] at (1.95,.32){low};
 \node[figtext,text=cutorange] at (5.55,.32){middle};
 \node[figtext,text=branchgreen] at (9.4,.32){high};
 \node[annotation] at (1.95,1.15){keep baseline leaves};
 \node[annotation] at (5.55,1.15){discard selected leaves};
 \node[annotation] at (9.4,1.15){detach and reserve stars};
 \draw[ordinary] (.95,-1.15)--(2.85,-1.15);
 \foreach \x in {1.25,1.75,2.25,2.75}{\draw[ordinary] (1.95,-1.15)--(\x,-1.8);\node[vertex] at (\x,-1.8){};}
 \node[core] at (1.95,-1.15){};\node[core] at (.95,-1.15){};\node[core] at (2.85,-1.15){};
 \draw[ordinary] (4.55,-1.15)--(6.55,-1.15);
 \foreach \x in {4.85,5.25,5.65,6.05,6.45}{\draw[removed] (5.55,-1.15)--(\x,-1.8);\node[ghost] at (\x,-1.8){};}
 \node[core] at (5.55,-1.15){};\node[core] at (4.55,-1.15){};\node[core] at (6.55,-1.15){};
 \draw[removed] (8.12,-1.15)--(9.4,-1.15)--(10.68,-1.15);
 \foreach \x in {8.12,8.55,8.98,9.4,9.82,10.25,10.68}{\draw[residual] (9.4,-1.15)--(\x,-1.8);\node[vertex] at (\x,-1.8){};}
 \node[extra] at (9.4,-1.15){};\node[core] at (8.12,-1.15){};\node[core] at (10.68,-1.15){};
\end{tikzpicture}
\caption{The threshold argument, illustrated on the selected edges of a comparison forest. Dashed orange edges are deleted. The interval boundaries are schematic. The proof chooses one of the bands $(R^j,R^{j+1}]$ having small total leaf mass. High centers become separate stars.}
\label{fig:bands}
\end{figure}
We show that the high stars can be reassigned injectively to reserved centers. Start with their eligible assignment at the original centers. Process demands in nonincreasing order of size. If a demand of size $s$ is assigned to a center $v\notin P_s$, then $|P_s|=N_H(s)$. At most $N_H(s)-1$ other demands have size at least $s$. Thus some $u\in P_s$ is unoccupied or carries a smaller demand $s'<s$. Move the current demand to $u$. In the latter case reassign the smaller demand to $v$. Since $u$ was reserved and $v$ was not, $c_v\leq c_u$, and hence
\[
 c_v\leq c_u\leq(1+\eta)s'/(RT),\qquad L_v\geq s>s'.
\]
The smaller demand is therefore eligible at $v$. No processed demand is disturbed. Induction establishes the desired assignment, including demands of equal size.

The residual comparison forest (after setting aside the high stars) has at most $Tc_v$ private-leaf edges at every center. It can therefore be embedded using the base leaves in $A_T$, retaining the original core vertices. To accommodate a high star of size $s$ at its reassigned center $u$, delete all residual comparison edges incident to $u$. The number is at most
\[
 (T+1)c_u\leq\frac{(T+1)(1+\eta)s}{RT}\leq 3s/R.
\]
Discard any isolated vertices of the residual forest. All collisions are resolved because the core excludes private leaves and different centers have disjoint private-leaf sets. The high stars use their original disjoint embeddings in $H$. The residual embedding there is restricted by the same deletions. Consequently
\begin{equation}\label{eq:small-loss}
 \opt(A_T,H)\geq K-(2\eta+4/R)K\geq(1-3\eta)K.
\end{equation}
The threshold was selected only for the analysis, and all thresholds occur in the output.

\emph{Size and running time.}
Sort the private-leaf counts $L_i$ of $C$ and the degrees $d_i$ of $H$ in nonincreasing order, padding by zeros, and let $Z=\sum_i\min\{L_i,d_i\}$. Root $H$ arbitrarily. Its sorted child counts $h_i$ satisfy $h_i\geq d_i-1$ coordinatewise. Pair the leaf bundles of $G$ with the vertices of $H$ in this order (up to the shorter list). This gives at least $Z-|C|$ matched star edges before resolving conflicts among the selected stars in $H$. Remove all chosen centers from their child lists. Every vertex is a child of at most one parent, so at most $|C|$ further slots are lost. The resulting stars are vertex-disjoint in both hosts. Hence $K\geq Z-2|C|$, and by~\eqref{eq:core}, $Z\leq9K$.

Write $N_G^L(s)=|\{v\in C:L_v\geq s\}|$. For a fixed $T$, the number of additionally retained leaves is at most
\begin{align*}
 \sum_s s\min\{N_G^L(s),N_H(s)\}
 &=\sum_i\sum_{s\leq\min\{L_i,d_i\}}s\\
 &\leq (1+2/\eta)Z\leq9(1+2/\eta)K,
\end{align*}
where sums over $s$ run over the grid and the inequality uses~\eqref{eq:grid}. The base-leaf count, summed over thresholds, is at most $12K\sum_{j=0}^{M-1}R^j$ by~\eqref{eq:cv}. We may therefore take
\[
 C_1(\eta)=4+12\frac{R^M-1}{R-1}+9M(1+2/\eta).
\]
Maximum matching, sorting and the reservations require polynomial time, with $M$ thresholds and $O(\eta^{-1}\log(n+2))$ grid points. Thresholds exceeding all leaf counts can be capped for the base-leaf selection. Their bit lengths are bounded by a function of $1/\eta$ plus $O(\log(n+2))$. This proves the claimed running time. Together with~\eqref{eq:small-loss} this completes the proof.
\end{proof}

\subsubsection{A catalogue of rooted trees}
After the first pruning, one host has small order. To prune the other, we cannot directly use its matching number. Instead we describe the components of a near-optimal common forest by rooted templates. Each template may have a large root degree, but its branches are small. The next lemma shows that a bounded number of templates per degree scale is sufficient.

The degree of a root can range from $1$ to $m$, so a catalogue with a fixed bound on the degree would not suffice. We group the degrees into \emph{dyadic scales}. Each scale $q=2^j$ consists initially of degrees $q\leq d<2q$. There are $O(\log(m+2))$ scales. Within one scale we round the number of branches of each rooted type. After rounding a degree may fall below $q$, but not below $q/2$. This is the reason for the slightly wider interval in the statement.

More precisely, for $m\geq1$ and suitable integers $B,P$ depending only on $\eta$, we want a catalogue $\mathcal T_m$ of rooted trees on at most $m$ vertices. It must have at most $P$ templates per scale $q=1,2,4,\ldots\leq m$. Each such template has root degree in $[\lceil q/2\rceil,2q)$, order at most $(2B+1)q$, and branches of order at most $B$. The same catalogue must work for any common forest $F$ of forests $A,H$ with $|A|=m$, where $H$ is rooted arbitrarily.

\begin{lemma}\label{lem:templates}
The catalogue $\mathcal T_m$ described above can be constructed in time $f(1/\eta)m^{O(1)}$. By deleting edges and isolates from $F$, one can retain at least $(1-4\eta)\sz{F}$ edges in components belonging to this catalogue, each embedding downward into $H$.
\end{lemma}
\begin{proof}
Let $K=\sz{F}$, and assume $K>0$. Let $\Delta=\lceil2/\eta\rceil$, $L=\lceil1/\eta\rceil$, and $B_0=(\Delta+1)^{L+2}$. Root each component of $F$ and delete the parent edge of every nonroot vertex of original degree at least $\Delta$. There are at most $2K/\Delta\leq\eta K$ such vertices. Each remaining component contains at most one of these high-degree vertices, since every high-degree vertex has become a root of a component. Reroot at that vertex if present, and otherwise arbitrarily. Delete all edges whose child depths belong to one sparsest residue class modulo $L$, losing at most $K/L\leq\eta K$ additional edges. Each resulting component has bounded height in this auxiliary rooting. Components without a high-degree vertex have order at most $B_0$. Every branch at a high-degree vertex has order at most $B_0$.

For a component having at most $B_0/\eta$ edges, choose as its root the vertex mapped highest in the actual rooting of $H$. Its order is at most $\lceil B_0/\eta\rceil+1$, and its embedding is downward. For a larger component, root at its unique high-degree vertex. If the component includes the parent edge of this root in $H$, delete that entire branch, including its connecting edge. This loses at most $B_0$ edges, hence at most an $\eta$ fraction of that component's edges. All remaining components embed downward in $H$ and have branches of order at most $B=\lceil B_0/\eta\rceil+2$. The accumulated loss is at most $3\eta K$.

\begin{figure}[htbp]
\centering
\begin{tikzpicture}[x=1cm,y=1cm]
 \node[figtext] at (2.25,1.13){Bounded branches};
 \coordinate (r) at (2.25,.5);
 \foreach \x/\i in {.35/1,1.05/2,1.75/3,2.75/4,3.45/5,4.15/6}{
   \coordinate (b\i) at (\x,-.33);\draw[ordinary] (r)--(b\i);
   \ifnum\i<4
    \draw[residual] (b\i)--++(-.18,-.45) (b\i)--++(.18,-.45);
    \node[vertex] at ($(b\i)+(-.18,-.45)$){};\node[vertex] at ($(b\i)+(.18,-.45)$){};
   \else
    \draw[selected] (b\i)--++(0,-.48);\node[vertex] at ($(b\i)+(0,-.48)$){};
   \fi
   \node[vertex] at (b\i){};
 }
 \node[core] at (r){};
 \node[annotation] at (1.05,-1.22){type $\tau_1$};\node[annotation] at (3.45,-1.22){type $\tau_2$};
 \draw[arrow] (4.65,-.05)--(5.9,-.05) node[midway,above,font=\footnotesize]{count};
 \node[figtext] at (9,1.13){Round within one scale};
 \node[draw=black!30,rounded corners,inner sep=9pt,align=center,font=\small] at (9,-.03){$q\leq d<2q$\\[4pt] $g=\max\{1,\lfloor q/M_0\rfloor\}$\\[4pt] $a_\tau\longmapsto g\lfloor a_\tau/g\rfloor$};
 \node[annotation] at (9,-1.22){$a_\tau$: number of branches of type $\tau$};
\end{tikzpicture}
\caption{A template is specified by the multiplicities of its bounded rooted branch types. A dyadic scale fixes the rounding unit $g$. A multiplicity $a_\tau$ is rounded down by deleting fewer than $g$ branches. The drawing illustrates the types for a schematic choice of parameters.}
\label{fig:templates}
\end{figure}
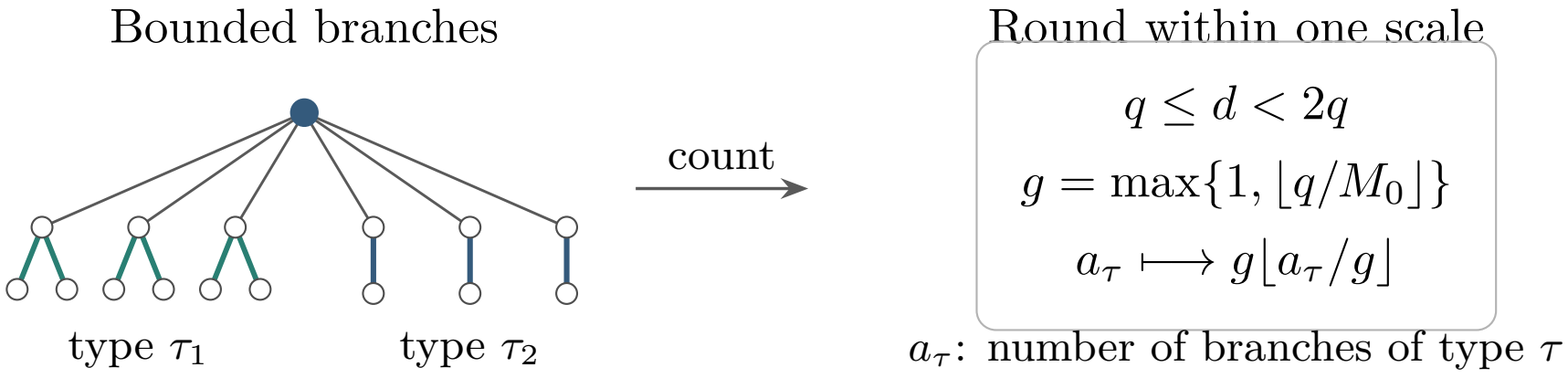
Let $p$ denote the number of rooted tree types of order at most $B$. Set $M_0=\lceil Bp/\eta\rceil+1$. For a nontrivial remaining component with root degree $d$, let $q$ be the dyadic integer with $q\leq d<2q$ and put $g=\max\{1,\lfloor q/M_0\rfloor\}$. Round each branch-type multiplicity down to a multiple of $g$ by deleting entire branches. If $g=1$ no edges are lost. Otherwise the loss is less than $Bpg\leq\eta d$, at most an $\eta$ fraction of the edges. The rounded degree is at least $q/2$, since at most $pg\leq\eta q/B$ branches are deleted when $g>1$. The rounded component has order at most $1+2Bq$.

Every quotient multiplicity is at most $4M_0$. If $q<2M_0$ then $g=1$ and $d<4M_0$. Otherwise $g\geq q/(2M_0)$. Hence at each scale it suffices to enumerate all vectors in $\{0,\ldots,4M_0\}^p$, with the corresponding multiplicities obtained by multiplication by $g$, discarding orders greater than $m$ and degrees outside the specified range. Set $P=(1+4M_0)^p$. The bounded rooted types themselves can be enumerated by exhaustive enumeration of graphs on at most $B$ vertices, retaining trees and rooted-isomorphism classes. This costs only a function of $1/\eta$. There are $O(\log(m+2))$ scales and each retained concrete tree has at most $m$ vertices, proving the time bound. The total loss, including multiplicity rounding, is at most $4\eta K$.
\end{proof}

For each template we must find every vertex of the rooted host at which it can be embedded. In a downward embedding, the only interaction between branches at a vertex is the requirement that they use different host children. This gives a standard bottom-up matching algorithm.

\begin{lemma}\label{lem:downward}
Given a rooted tree $T$ and a rooted forest $H$, all feasible roots for downward embeddings of $T$ in $H$, and a witnessing embedding at each, can be found in polynomial time.
\end{lemma}
\begin{proof}
For each pattern vertex $t$ and host vertex $h$, let $D(t,h)$ indicate whether the pattern subtree rooted at $t$ embeds downward at $h$. Compute the table with the children of $t$ processed before $t$. Join a pattern child $t'$ to a host child $h'$ when $D(t',h')$ is true. Then $D(t,h)$ is true if and only if this bipartite graph has a matching covering the pattern children. Necessity holds because different pattern children must use distinct host children. Sufficiency follows by combining the child embeddings, whose images lie in disjoint descendant subtrees. The leaf case is the empty matching. Storing the witnessing matchings permits reconstruction. This uses polynomially many polynomial-size matching computations. The same algorithm applies to a host truncated at a specified depth.
\end{proof}

\subsubsection{Storing embeddings at marked roots}

Two arbitrarily chosen embeddings at distinct feasible roots may intersect. We therefore reserve roots first and retain enough of their surroundings to avoid any prescribed subset of the other reserved roots.

Let $H$ be rooted, let $R\subseteq V(H)$ be the marked roots, and let $s_v\geq1$ be an order bound for each $v\in R$. Fix a branch bound $B\geq1$. We require the retained forest to preserve every downward embedding problem at $v$ for a tree of order at most $s_v$ with branches of order at most $B$. In such a problem a set $Q\subseteq R\setminus\{v\}$ of other marked roots may be forbidden. Neither the tree nor $Q$ is given to the pruning algorithm.

\begin{lemma}\label{lem:storage}
In time $f(B)(|H|+\sum_{v\in R}s_v)^{O(1)}$, one can construct a subforest $H'\subseteq H$ of order at most $D_B\sum_{v\in R}s_v$ preserving feasibility of all the above embedding problems. Here $D_B$ depends only on $B$.
\end{lemma}
\begin{proof}
Let $p$ be the number of rooted tree types on at most $B$ vertices. For each $v\in R$, let $M_v$ consist of $v$ and the paths from $v$ to all its marked descendants $w\in R$ at distance at most $B$. Work in the descendant subtree truncated at distance $B$ from $v$. For every vertex $x\in M_v$ and every rooted type $U$ of order at most $B$, retain up to $b_x$ children of $x$ outside $M_v$ that admit a downward embedding of $U$ within the truncated subtree, retaining all if there are fewer. Here $b_v=s_v$ and $b_x=B$ for $x\ne v$. For each retained child, retain one such embedding and the edge to $x$. Let $H_v$ be the union of $M_v$ and these stored subtrees, and set $H'=\bigcup_{v\in R}H_v$. The construction is deterministic by Lemma~\ref{lem:downward}.

\begin{figure}[htbp]
\centering
\begin{tikzpicture}[x=1cm,y=1cm]
 \coordinate (v) at (3.1,1.25); \coordinate (a) at (1.25,.3); \coordinate (b) at (3.15,.3); \coordinate (c) at (5.05,.3);
 \coordinate (w) at (.6,-.85); \coordinate (z) at (3.75,-.85); \coordinate (a1) at (1.9,-.85); \coordinate (b1) at (2.55,-.85);
 \coordinate (c1) at (4.6,-.85); \coordinate (c2) at (5.5,-.85);
 \draw[selected] (v)--(a)--(w) (v)--(b)--(z);
 \draw[residual] (a)--(a1) (b)--(b1) (v)--(c)--(c1) (c)--(c2);
 \foreach \x in {a1,b1}{\draw[residual] (\x)--++(0,-.64);\node[vertex] at ($(\x)+(0,-.64)$){};}
 \foreach \x in {a,b,c,a1,b1,c1,c2}{\node[vertex] at (\x){};}
 \foreach \x in {v,w,z}{\node[marked] at (\x){};}
 \node[above=3pt,font=\small] at (v){$v$}; \node[below=4pt,font=\small] at (w){$w\in Q$};\node[below=4pt,font=\small] at (z){$z\in R$};
 \node[annotation,anchor=west,text=coreblue] (l1) at (6.7,.75){skeleton $M_v$};
 \draw[arrow,coreblue] (l1.west)--(3.12,.8);
 \node[annotation,anchor=west,text=branchgreen] (l2) at (6.7,-.35){stored off-skeleton copies};
 \draw[arrow,branchgreen] (l2.west)--(5.22,-.1);
 \draw[black!30,densely dashed] (.15,-1.77)--(6.1,-1.77) node[right,font=\footnotesize]{depth $B$};
\end{tikzpicture}
\caption{The storage lemma. Blue edges join $v$ to marked descendants within distance $B$. Squares are marked roots, including the forbidden root $w\in Q$. Off-skeleton child subtrees (green) contain no marked vertices inside the depth truncation. Requests using these subtrees can be moved to other reserved child subtrees of the required type, without changing which marked vertices the embedding uses.}
\label{fig:storage}
\end{figure}
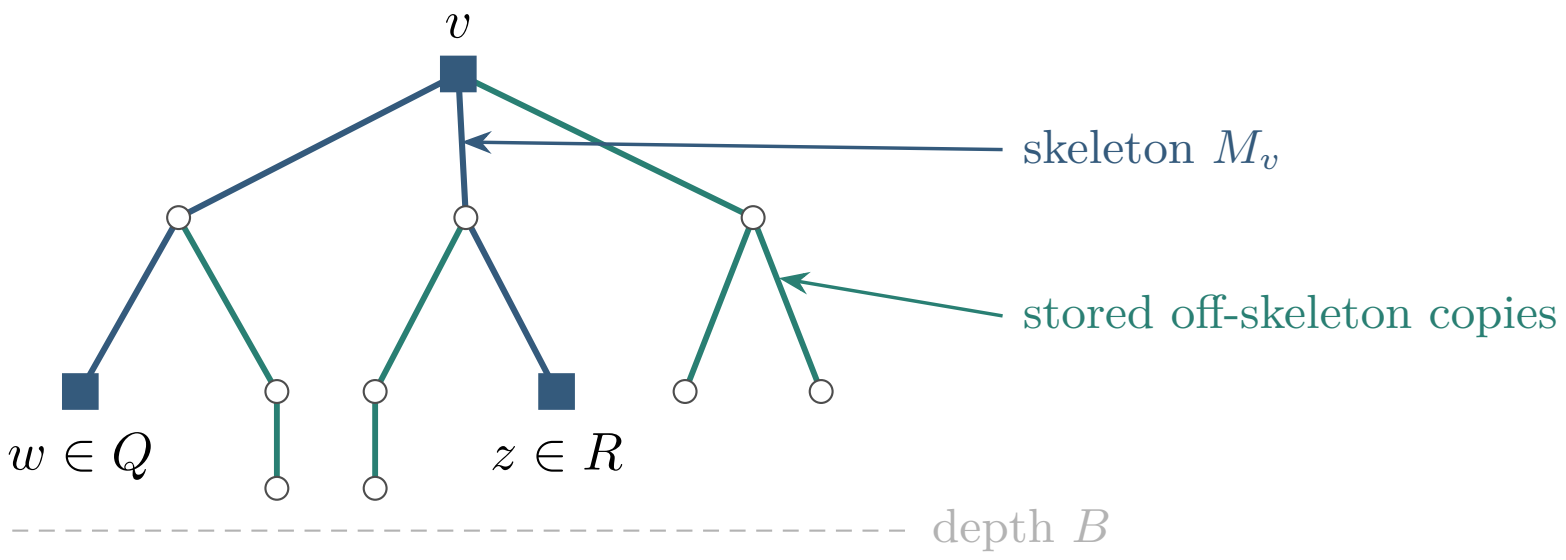
Consider an embedding as in the statement. Keep its part on $M_v$ fixed. At each used skeleton vertex $x$, the parts leaving $M_v$ are rooted trees of order at most $B$ mapped into distinct child subtrees outside $M_v$. There are at most $b_x$ such requests, since the root has fewer than $s_v$ children and each nonroot belongs to one branch of order at most $B$. If a request uses a child outside its retained pool, that pool has $b_x$ members. At most $b_x-1$ members are used by other requests. Reassign the request to an unused child in its pool, using the stored embedding. Repeating this operation assigns every request to its retained pool without changing any other already assigned request. Once all child choices lie in their respective pools, use the stored witness for every request, including those whose first child was unchanged. The off-skeleton subtrees at different skeleton vertices are disjoint. Moreover, they contain no marked vertex at distance at most $B$ from $v$, for otherwise the path to that marked vertex would have been included in $M_v$. The resulting embedding thus avoids $Q$. Forbidden marked vertices outside the truncation cannot occur in any of these embeddings.

For the size estimate, each stored embedding uses at most $B$ vertices. Hence
\[
 |H_v|\leq pB s_v+(1+pB^2)|M_v|.
\]
A marked vertex has at most $B$ proper marked ancestors within distance $B$, and its path to each adds at most $B$ vertices. Therefore $\sum_v|M_v|\leq (1+B^2)|R|$. Since $|R|\leq\sum_v s_v$, one may take
\[
 D_B=pB+(1+pB^2)(1+B^2).
\]
All operations use the bounded catalogue, traversal of the forest, and the algorithm of Lemma~\ref{lem:downward}. The number of retained children and the output size satisfy the stated bounds. This proves the lemma.
\end{proof}

\subsubsection{Pruning the second forest}
The preceding lemmas let us store a catalogue of trees at selected roots. To choose how many roots of each template to retain, we use the degree distribution of the already reduced forest $A$. A component with a root of degree $d$ requires a distinct vertex of degree at least $d$ in $A$, so the number of such demands is bounded even when $H$ is much larger. The remaining difficulty is to allocate roots and control collisions.

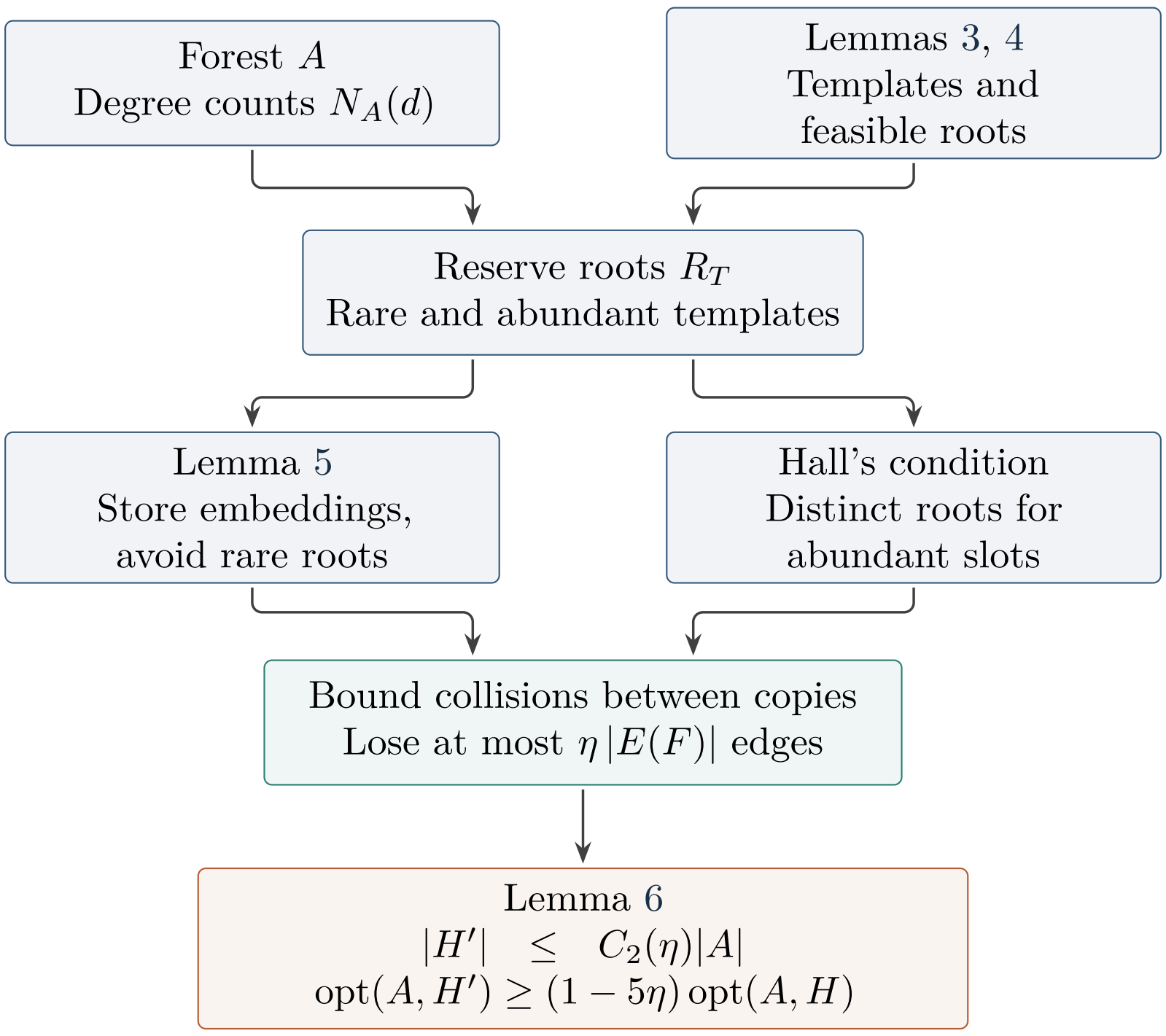
\begin{figure}[htbp]
\centering
\begin{tikzpicture}[
depbox/.style={draw=black!65,rounded corners=2pt,inner xsep=4pt,inner ysep=4pt,minimum height=1.13cm,text width=2.9cm,align=center,font=\small},
 compbox/.style={depbox,fill=coreblue!7,draw=coreblue},
 algbox/.style={depbox,fill=branchgreen!7,draw=branchgreen},
 resultbox/.style={depbox,fill=cutorange!7,draw=cutorange},
 depedge/.style={-{Stealth[length=2.0mm,width=1.5mm]},draw=black!75,line width=.65pt,rounded corners=2.5pt,shorten <=1pt,shorten >=1pt}
]
\node[compbox,text width=4.2cm] (A) at (0,0) {Forest $A$\\Degree counts $N_A(d)$};
\node[compbox,text width=4.2cm] (T) at (6.0,0) {Lemmas~\ref{lem:templates}, \ref{lem:downward}\\Templates and feasible roots};
\node[compbox,text width=4.8cm] (R) at (3.0,-1.9) {Reserve roots $R_T$\\Rare and abundant templates};
\node[compbox,text width=4.2cm] (S) at (0,-3.85) {Lemma~\ref{lem:storage}\\Store embeddings,\\avoid rare roots};
\node[compbox,text width=4.2cm] (H) at (6.0,-3.85) {Hall's condition\\Distinct roots for\\abundant slots};
\node[algbox,text width=5.5cm] (C) at (3.0,-5.8) {Bound collisions between copies\\Lose at most $\eta\,|E(F)|$ edges};
\node[resultbox,text width=6.7cm] (out) at (3.0,-7.85) {Lemma~\ref{lem:larger}\\$|H'|\le C_2(\eta)|A|$\\\mbox{$\opt(A,H')\ge(1-5\eta)\opt(A,H)$}};
\draw[depedge] (A.south) -- (0,-.95) -- (2.0,-.95) -- ([xshift=-1cm]R.north);
\draw[depedge] (T.south) -- (6,-.95) -- (4.0,-.95) -- ([xshift=1cm]R.north);
\draw[depedge] ([xshift=-1cm]R.south) -- (2,-2.85) -- (0,-2.85) -- (S.north);
\draw[depedge] ([xshift=1cm]R.south) -- (4,-2.85) -- (6,-2.85) -- (H.north);
\draw[depedge] (S.south) -- (0,-4.8) -- (2,-4.8) -- ([xshift=-1cm]C.north);
\draw[depedge] (H.south) -- (6,-4.8) -- (4,-4.8) -- ([xshift=1cm]C.north);
\draw[depedge] (C.south) -- (out.north);
\end{tikzpicture}
\caption{In Lemma~\ref{lem:larger}, root reservation bounds the total retained order, while the avoidance and slot arguments establish preservation of the common forest.}
\label{fig:larger-roadmap}
\end{figure}

The construction and the argument for preservation of the optimum have different roles. The former reserves a bounded set of roots and retains their surroundings. The latter embeds a fixed comparison forest into those retained subtrees. Figure~\ref{fig:larger-roadmap} separates these steps.

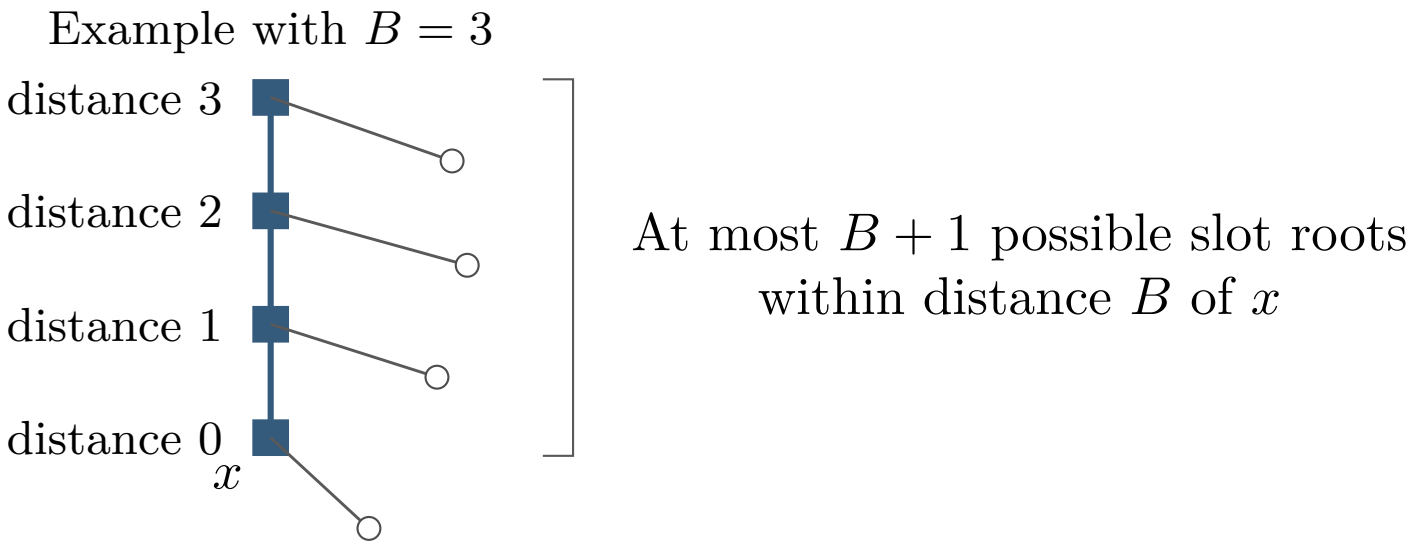
\begin{figure}[htbp]
\centering
\begin{tikzpicture}[x=1cm,y=1cm]
 \coordinate (v0) at (3.4,1.55);\coordinate (v1) at (3.4,.8);\coordinate (v2) at (3.4,.05);\coordinate (x) at (3.4,-.7);
 \draw[selected] (v0)--(v1)--(v2)--(x);
 \foreach \pos/\i in {v0/3,v1/2,v2/1,x/0}{\node[marked] at (\pos){};\node[anchor=east,font=\footnotesize] at ($(\pos)+(-.18,0)$){distance $\i$};}
 \draw[ordinary] (v0)--++(1.2,-.42) (v1)--++(1.3,-.36) (v2)--++(1.1,-.35) (x)--++(.65,-.6);
 \foreach \p/\a/\b in {v0/1.2/-.42,v1/1.3/-.36,v2/1.1/-.35,x/.65/-.6}{\node[vertex] at ($(\p)+(\a,\b)$){};}
 \node[below left=2pt,font=\small] at (x){$x$};
 \draw[black!65] (5.2,1.67)--(5.4,1.67)--(5.4,-.82)--(5.2,-.82);
 \node[figtext,anchor=west] at (5.65,.45){At most $B+1$ possible slot roots\\within distance $B$ of $x$};
 \node[annotation] at (3.4,1.98){Example with $B=3$};
\end{tikzpicture}
\caption{A host vertex $x$ lies in at most $B+1$ candidate slot embeddings because a downward embedding containing $x$ must be rooted at $x$ or an ancestor within distance $B$. Each candidate slot is assigned a distinct root. Each marked vertex is a possible root. Some may fail the embedding test.}
\label{fig:collision}
\end{figure}

\begin{lemma}\label{lem:larger}
For forests $A,H$ with $|A|=m$, one can find a subforest $H'\subseteq H$ in time $f_2(1/\eta)(m+|H|)^{O(1)}$ such that
\[
 |H'|\leq C_2(\eta)m,\qquad \opt(A,H')\geq(1-5\eta)\opt(A,H).
\]
\end{lemma}
\begin{proof}
Put $K=\opt(A,H)$. The case $m=0$ or either forest edgeless is immediate. Root $H$ and construct the catalogue $\mathcal{T}_m$ of Lemma~\ref{lem:templates}. For $T\in\mathcal{T}_m$ let $d_T$ denote its root degree and let $P_T$ denote its feasible downward roots in $H$, computed by Lemma~\ref{lem:downward}. Put
\[
 N_A(d)=|\{u\in V(A):\deg_A(u)\geq d\}|,\qquad
 J=\lceil2(B+1)/\eta\rceil.
\]
Reserve an arbitrary set $R_T\subseteq P_T$ of size $\min\{|P_T|,JN_A(d_T)\}$. Omit templates with $N_A(d_T)=0$. Call a retained template rare when $R_T=P_T$ and abundant otherwise. Let $R=\bigcup_T R_T$ and $s_v=\max\{|T|:v\in R_T\}$. Apply Lemma~\ref{lem:storage} to obtain $H'$. This completes the construction.

For a template of scale $q$, we have $|T|\leq(2B+1)q$ and $d_T\geq\lceil q/2\rceil$. Therefore, using the bounds $\sum_{q\leq 2d}q\leq4d$ (over dyadic $q$) and $\sum_{u\in V(A)}\deg_A(u)\leq2m$, we obtain
\begin{align*}
 \sum_{v\in R}s_v
 &\leq \sum_T|T|\,|R_T|\\
 &\leq JP(2B+1)\sum_q q N_A(\lceil q/2\rceil)\\
 &\leq 4JP(2B+1)\sum_{u\in V(A)}\deg_A(u)\\
 &\leq 8JP(2B+1)m.
\end{align*}
Thus $|H'|\leq C_2(\eta)m$ for $C_2(\eta)=8D_BJP(2B+1)$. All template and storage computations have the required running time.

It remains to show that $H'$ preserves the optimum up to the stated loss. Fix an optimum common forest and apply Lemma~\ref{lem:templates} to obtain a comparison forest $F$ with at least $(1-4\eta)K$ edges and disjoint downward component embeddings in $H$.

For every rare component of $F$, keep its original root $v\in R_T$ and use Lemma~\ref{lem:storage} to re-embed it in $H'$ avoiding all the other rare roots. The original embedding is a witness that this is possible. The resulting rare copies are disjoint. Indeed, if two downward connected subtrees intersect, their roots are ancestor-comparable, and the subtree with the higher root contains the lower root. This would contradict the avoidance property.

For each abundant component of template $T$, create $J$ slots, each with candidate set $R_T$. We claim that all slots can be assigned distinct candidate roots. For a nonempty subset of slots, let $d$ be the smallest degree of a represented component root. The number of represented components is at most $N_A(d)$, since their roots are mapped to distinct vertices of $A$ of degree at least $d$. The subset contains at most $JN_A(d)$ slots. Its neighborhood contains the entire reserved set of one represented template with degree $d$, which has exactly $JN_A(d)$ members by abundance. Hall's condition follows, proving the claim.

For each slot choose one embedding in $H'$ at its assigned root, possible by Lemma~\ref{lem:storage} with no forbidden roots. Independently choose one slot uniformly at random for each abundant component. Each slot embedding has height at most $B$, and all slot roots are distinct. Thus a fixed host vertex $x$ belongs to at most $B+1$ slot embeddings because their roots must be ancestors of $x$ within distance $B$. See Figure~\ref{fig:collision}. In particular, the probability that any chosen abundant copy contains $x$ is at most $(B+1)/J$. Delete from each rare copy the vertices occupied by abundant copies, and delete from each chosen abundant copy any vertex shared by another chosen abundant copy. The surviving copies are disjoint. A rare edge is lost with probability at most $2(B+1)/J\leq\eta$. For an abundant edge, condition on the slot chosen for its own component. The other components' choices are unchanged, and the same bound applies to the probability that either endpoint meets another abundant copy. There is no deletion from an abundant copy due solely to rare copies. The expected number of surviving edges is at least
\[
 (1-\eta)\sz{F}\geq(1-\eta)(1-4\eta)K\geq(1-5\eta)K.
\]
For some choice at least this many edges survive. Restricting the corresponding embeddings of $F$ into $A$ gives a common subgraph of $A,H'$. Randomness was used only to prove existence inside the deterministically constructed $H'$. No random selection is part of the preprocessing algorithm.
\end{proof}

We can now apply the two pruning steps in succession. In the first step the bound is in terms of the optimum. In the second it is in terms of the order of the first reduced forest. Thus both orders are bounded by a function of the original optimum.

\begingroup\begin{theorem}\label{thm:compression}
Given two forests $G,H$, one can find subforests $G',H'$ in time $f(1/\eta)n^{O(1)}$ such that
\[
 \max\{|G'|,|H'|\}\leq C_\eta K,\qquad
 \opt(G',H')\geq(1-8\eta)K,
\]
where $K=\opt(G,H)$ and $C_\eta$ depends only on $\eta$.
\end{theorem}\endgroup
\begin{proof}
Interchange the forests if necessary so that $\nu(G)\leq\nu(H)$. Apply Lemma~\ref{lem:smaller} to obtain $G'=A$ of order at most $C_1(\eta)K$. Apply Lemma~\ref{lem:larger} to $A,H$. Take $C_\eta=C_1(\eta)\max\{1,C_2(\eta)\}$. The two inequalities follow from the respective size bounds and $(1-3\eta)(1-5\eta)\geq1-8\eta$. The polynomial exponent remains absolute.
\end{proof}

\subsection{Additive approximation by configuration rounding}\label{sec:additive}
Theorem~\ref{thm:compression} and the additive PTAS of Rautenbach and Werner~\cite{rw} already imply a relative PTAS. To obtain the stronger running time in Theorem~\ref{thm:main}, we establish an additive algorithm with a fixed polynomial exponent. We first isolate the rounding step for a matching with additional linear equations.

\subsubsection{Rounding a fractional matching}

Suppose that edges of a bipartite multigraph $D=(U,V;E)$ carry resource vectors $r_e\in\RR^q_{\geq0}$, with rational coordinates. We want a matching whose total resource vector is close to that of a fractional perfect matching. A small number of balance equations can prevent the fractional solution from being integral, but at an extreme point they also bound the cycle rank of its support. Cutting the few branching points and long paths will let us round independently on short paths.

Give each vertex a nonnegative weight $w_u\leq W$, with $\sum_u w_u\leq2n$, and assume $\|r_{uv}\|_1\leq w_u+w_v$. Let $x$ be an extreme point of the nonnegative polytope given by the perfect matching degree equations and $p$ additional linear equations. Fix rational $\rho>0$ with $W\leq\rho n/4$.

\begin{lemma}\label{lem:round}
For $x$ as above, a matching $M$ using only positive-$x$ edges and containing every edge with $x_e=1$ can be found in time polynomial in the explicit rational input, with
\[
 \left\|\sum_{e\in M}r_e-\sum_e x_er_e\right\|_1
 \leq 2(3p+8/\rho)W+\sqrt{q\rho}\,n.
\]
\end{lemma}
\begin{proof}
Fix the edges with $x_e=1$ and remove their endpoints. These edges are pairwise disjoint. In the graph of remaining positive edges, every vertex has degree at least two because the incident $x$-values sum to one and each value is strictly less than one. Write $E_0,V_0$ for its edge and vertex sets and $c$ for its number of connected components. The degree-equation matrix on this support has rank $|V_0|-c$ because changing the signs of the rows for one side gives the oriented incidence matrix, whose rank on each connected component is one less than its order (the columns of a spanning tree are independent). If $|E_0|-|V_0|+c>p$, then there exists a nonzero direction supported on $E_0$ annihilating all degree and additional equations. A sufficiently small displacement in either sign preserves nonnegativity, contrary to extremality. Thus
\[
 |E_0|-|V_0|+c\leq p.
\]
Since the minimum support degree is two, $c\leq p$ and $\sum_{u\in V_0}(\deg(u)-2)\leq2p$. Delete all vertices of degree at least three (at most $2p$), and one vertex of each surviving cycle (at most $p$, since any such cycle was a component of the original support). Parallel edges are counted as distinct. Two parallel edges form a cycle of length two. The remaining nontrivial components are paths. Write $m_e=\|r_e\|_1$. Deleting any support vertex removes a contribution of $\ell_1$ norm at most $\sum_{e\ni u}x_em_e\leq2W$, using the original degree equation. The initial deletion costs at most $6pW$.

The total mass $\sum_e m_e$ of the path edges is at most $4n$, since each remaining vertex has degree at most two. Partition each path edge sequence greedily into consecutive blocks of mass at most $\rho n$. This is possible because $m_e\leq2W\leq\rho n/2$. Each block other than the last on its path has mass greater than or equal to $\rho n/2$. Otherwise its next edge would fit. There are at most $8/\rho$ block boundaries in total. Delete the vertex common to consecutive blocks at each boundary. The remaining path pieces are vertex-disjoint, each of mass at most $\rho n$, and the extra deletion costs at most $16W/\rho$ in fractional resource mass. Writing $D_0$ for the sum of all removed fractional resource vectors, we have
\begin{equation}\label{eq:removed}
 \|D_0\|_1\leq 2(3p+8/\rho)W.
\end{equation}

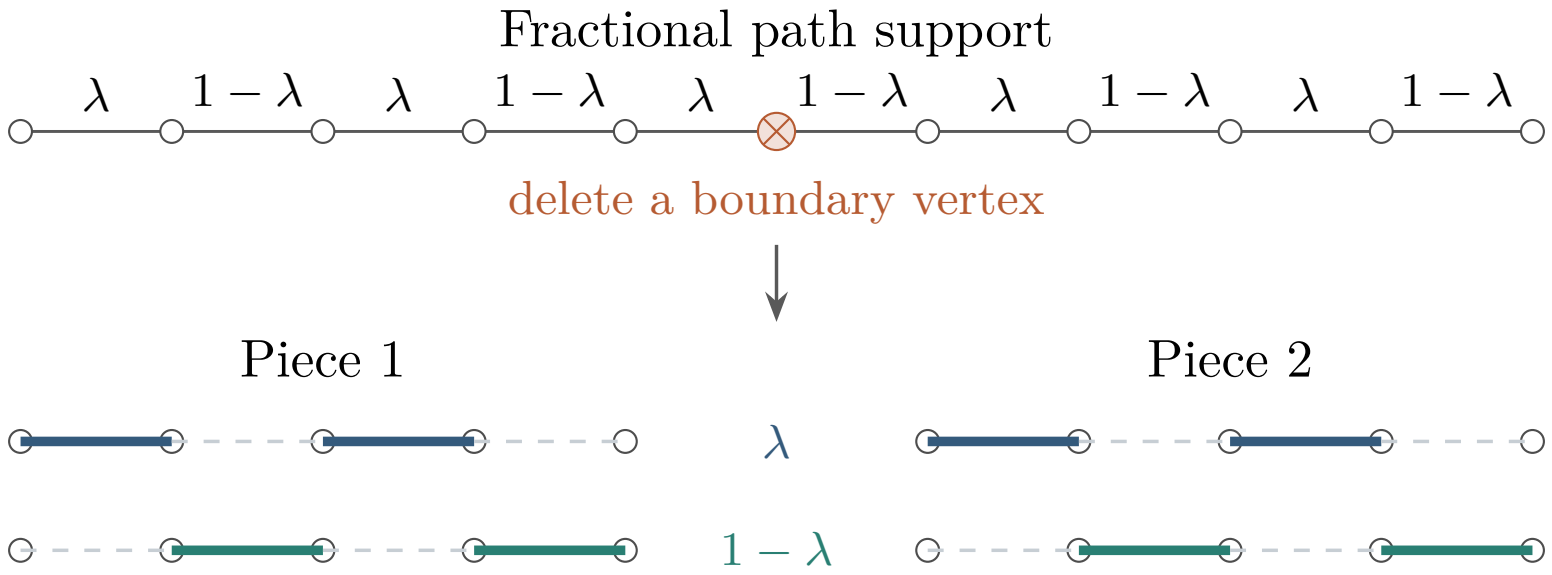
\begin{figure}[htbp]
\centering
\begin{tikzpicture}[x=1cm,y=1cm]
 \node[figtext] at (5.65,1.15){Fractional path support};
 \foreach \i in {0,...,10}{\coordinate (p\i) at ({.65+\i*1.0},.5);}
 \foreach \i in {0,...,9}{\pgfmathtruncatemacro{\j}{\i+1}
   \ifodd\i \def\lab{$1-\lambda$}\else\def\lab{$\lambda$}\fi
   \draw[ordinary] (p\i)--(p\j) node[midway,above,font=\footnotesize]{\lab};
 }
 \foreach \i in {0,...,10}{\ifnum\i=5 \node[vertex,draw=cutorange,fill=cutorange!18,minimum size=7pt] at (p\i){};\draw[cutorange] ($(p\i)+(-.085,-.085)$)--($(p\i)+(.085,.085)$) ($(p\i)+(-.085,.085)$)--($(p\i)+(.085,-.085)$);\else\node[vertex] at (p\i){};\fi}
 \node[annotation,text=cutorange] at (5.65,.03){delete a boundary vertex};
 \draw[arrow] (5.65,-.25)--(5.65,-.76);
 \foreach \start/\stop/\title in {0/4/{Piece 1},6/10/{Piece 2}}{
  \pgfmathsetmacro{\mid}{.65+(\start+\stop)/2}
  \node[figtext] at (\mid,-1){\title};
  \foreach \row/\y/\col in {0/-1.55/coreblue,1/-2.27/branchgreen}{
   \foreach \i in {\start,...,\stop}{\coordinate (n\i) at ({.65+\i},\y);\node[vertex] at (n\i){};}
   \pgfmathtruncatemacro{\last}{\stop-1}
   \foreach \i in {\start,...,\last}{\pgfmathtruncatemacro{\j}{\i+1}\pgfmathtruncatemacro{\parity}{mod(\i,2)}
     \ifnum\parity=\row \draw[draw=\col,line width=1.8pt] (n\i)--(n\j);\else\draw[fade] (n\i)--(n\j);\fi
   }
  }
 }
 \node[annotation,text=coreblue] at (5.65,-1.55){$\lambda$};
 \node[annotation,text=branchgreen] at (5.65,-2.27){$1-\lambda$};
\end{tikzpicture}
\caption{Cutting a fractional support path and rounding the resulting pieces. Each piece has two alternating matchings. The top and bottom choices have probabilities $\lambda$ and $1-\lambda$. The proof uses these probabilities to bound the deviation and then makes the choices deterministically by conditional expectation.}
\label{fig:round}
\end{figure}
On a remaining path piece, the values on successive edges alternate $\lambda,1-\lambda$ because at any internal vertex both original support edges remain and their values sum to one. Select the odd edges with probability $\lambda$ and the even edges with probability $1-\lambda$, independently for the path pieces. A single edge has the singleton and the empty set as its two choices. Every selected set is a matching and each surviving edge has marginal $x_e$. Let $X_j$ be the resource vector of the choice for piece $j$, and $M_j$ the total mass of its edges. The difference between the two possible vectors has $\ell_1$ norm at most $M_j$. By independence and $\lambda(1-\lambda)\leq1/4$,
\begin{align*}
 \mathbb{E}\Big\|\sum_j(X_j-\mathbb{E}X_j)\Big\|_2^2
 &=\sum_j\mathbb{E}\|X_j-\mathbb{E}X_j\|_2^2\\
 &\leq\tfrac14\sum_j M_j^2
 \leq\tfrac14\rho n\sum_jM_j\leq\rho n^2.
\end{align*}
The choices can be made deterministically by conditional expectation. Specifically, let $\mu$ be the sum of the initial means, $a$ the sum of vectors already selected, $b$ the sum of the means of undecided pieces and $v$ the sum of their variance traces. The conditional squared-deviation expectation is $\|a+b-\mu\|_2^2+v$. Compute this rational number for both possible choices of the next piece and take the smaller one. This does not increase the conditional expectation, since the two values average to the current expectation under the indicated probabilities. The final deviation has Euclidean norm at most $\sqrt{\rho}n$ and $\ell_1$ norm at most $\sqrt{q\rho}n$. Combining this with~\eqref{eq:removed} and adding the fixed integral edges proves the result. The rational calculations involve polynomially many additions, products and comparisons of vectors from the input. In particular, the denominators of sums can be bounded by products of the polynomially many input denominators, with polynomial bit length.
\end{proof}

\subsubsection{Local configurations for bounded branches}
We now describe the local configurations to which Lemma~\ref{lem:round} will be applied. A forest has \emph{branch bound $B$} if a root is designated in every component and every branch at that root has order at most $B$. The root itself may have arbitrary degree.

The root of a component may have large degree, but all other vertices have bounded degree. Consequently a sufficiently large connected common subgraph must align the roots of its two host components. Such alignments form a partial matching of host components. The rest of the common forest consists of small pieces which can be matched by their isomorphism types.

For forests of branch bound $B$, put $C=1+B^2$, let $U_1,\ldots,U_p$ be the nontrivial unrooted tree types on at most $C$ vertices, and let $e_i=\sz{U_i}$. For a paired component pair, a local configuration consists of a distinguished common connected piece aligning the roots and disjoint residual pieces of types $U_i$. An unpaired component has only residual pieces. Write its resource vector as
\[
 r=(g,e_1a_1,\ldots,e_pa_p,e_1b_1,\ldots,e_pb_p),
\]
where $g$ counts distinguished common edges and $a_i,b_i$ count residual pieces on the two sides. This uses edge-weighted counts so that rounding errors directly measure lost edges. An action is a choice made within one branch or a pair of branches, together with its corresponding resource vector. The following lemma gives the local representation used in the LP.

\Needspace{10\baselineskip}
\begin{lemma}\label{lem:config}
For forests of branch bound $B$, the following hold.
\begin{enumerate}
\item Every common forest has the configuration representation described above. Matching equal residual types suffices to realize a common subgraph.
\item A paired option, or an unpaired option with isolated root, is represented by integral counts of finitely many actions depending only on $B$, subject to branch supplies. Fractional counts give resource vectors, and flooring loses at most $F_B$ in $\ell_1$ mass, for a constant $F_B$ depending only on $B$.
\item Options whose real components all have order at most $S$ can be enumerated exactly in time depending only on $B,S$, including unpaired options using the root.
\end{enumerate}
In all cases the resource mass is at most the total order of the participating host components.
\end{lemma}
\begin{proof}
Consider a connected component of a common forest that has more than $C$ vertices. It must contain both host roots in its embeddings, since avoiding a root confines it to a branch of order at most $B$. Suppose the roots do not correspond. The vertex mapped to the root on the first side maps to a nonroot of degree at most $B$ on the second side. Its degree in the common component is therefore at most $B$. In the first embedding its removal leaves at most $B$ subtrees of order at most $B$, giving at most $1+B^2=C$ vertices, a contradiction. Consequently every common component of order greater than $C$ aligns two roots. Pair host components whenever their roots correspond in a common connected piece, irrespective of its size. The pairs form a partial matching because the embeddings are injective. The aligned pieces are distinguished, and every other nontrivial piece has one of the types $U_i$. Conversely, given disjoint local pieces and aligned pairs, selecting equally many copies of every residual type on both sides yields a common forest by independently matching the copies. Isomorphisms of the pieces impose no constraints between different pieces.

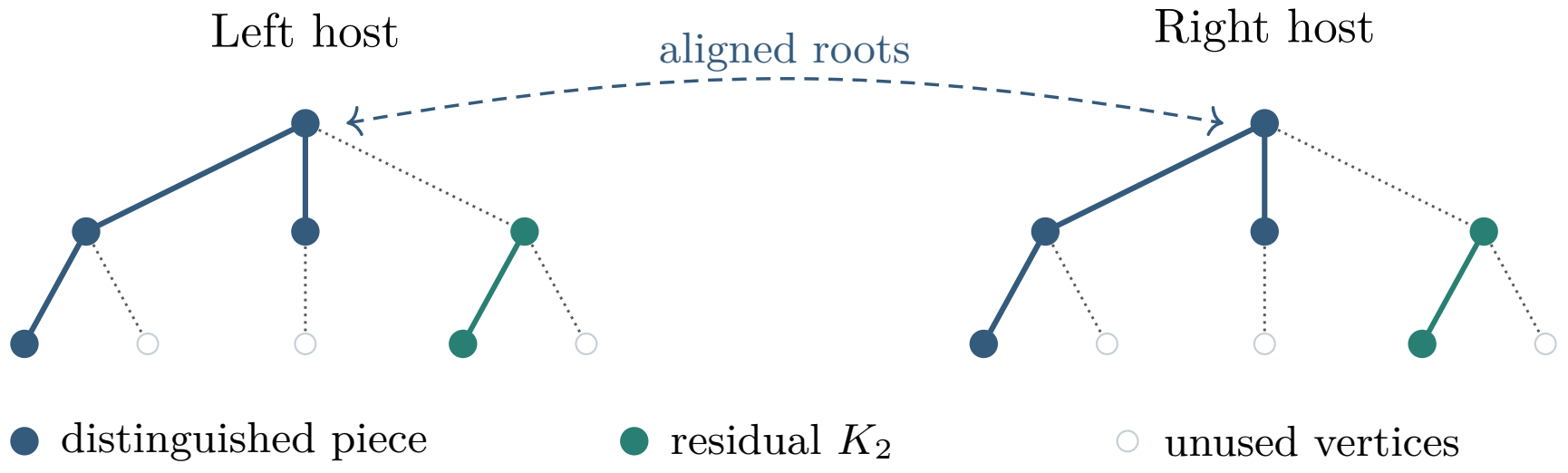
\begin{figure}[htbp]
\centering
\begin{tikzpicture}[x=1cm,y=1cm]
\foreach \shift/\label in {0/{Left host},7/{Right host}}{
 \begin{scope}[shift={(\shift,0)}]
 \node[figtext] at (2.5,1.35){\label};
 \coordinate (r) at (2.5,.67);
 \coordinate (a) at (.9,-.12);\coordinate (b) at (2.5,-.12);\coordinate (c) at (4.1,-.12);
 \coordinate (a1) at (.45,-.94);\coordinate (a2) at (1.35,-.94);
 \coordinate (b1) at (2.5,-.94);\coordinate (c1) at (3.65,-.94);\coordinate (c2) at (4.55,-.94);
 \draw[selected] (r)--(a)--(a1) (r)--(b);
 \draw[ordinary,densely dotted] (a)--(a2) (b)--(b1) (r)--(c) (c)--(c2);
 \draw[residual] (c)--(c1);
 \foreach \v in {r,a,a1,b}{\node[core] at (\v){};}
 \foreach \v in {c,c1}{\node[extra] at (\v){};}
 \foreach \v in {a2,b1,c2}{\node[ghost] at (\v){};}
 \end{scope}
}
 \draw[<->,coreblue,densely dashed,line width=.65pt] (2.8,.67) to[bend left=10] (9.2,.67);
 \node[font=\footnotesize,text=coreblue] at (6,1.19){aligned roots};
 \node[core] at (.45,-1.65){};\node[anchor=west,font=\footnotesize] at (.58,-1.65){distinguished piece};
 \node[extra] at (4.9,-1.65){};\node[anchor=west,font=\footnotesize] at (5.03,-1.65){residual $K_2$};
 \node[ghost] at (8.5,-1.65){};\node[anchor=west,font=\footnotesize] at (8.63,-1.65){unused vertices};
\end{tikzpicture}
\caption{One paired configuration. The blue pieces are rooted-isomorphic and contribute $g=3$ distinguished edges. A residual edge on each side can be counted as a copy of $K_2$ and matched later. Dotted edges are not selected. The two-sided actions operate on corresponding blue branches, while one-sided actions handle unused branches.}
\label{fig:config}
\end{figure}
To formalize the local configurations, let $\mathcal{B}$ be the finite set of rooted tree types of order at most $B$. For a pair of host components, enumerate the following actions. A two-sided action uses one branch of each side, selects a rooted-isomorphic connected subtree containing the branch root on each side, attaches these to the two host roots, and independently selects residual subforests on the unused branch vertices. A one-sided action uses one branch of either side and selects an arbitrary subforest in that branch, possibly empty. For unpaired components with isolated root, use only one-sided actions. To enumerate these finite sets, enumerate the rooted branch types, edge and vertex subsets and rooted isomorphisms on the bounded orders. All residual pieces in the actions have at most $B$ vertices. The distinguished edge count of a two-sided action is the order of the selected rooted branch piece, counting the edge attaching it to the host root. The resource vector of an action records that count and the residual counts weighted by $e_i$. It has $\ell_1$ norm at most $2B$ because each distinguished edge is counted only once, and residual pieces use vertices disjoint from the attachment.

For each action $j$, write $r_j$ for its resource vector and $b^L_{\tau j},b^R_{\tau j}\in\{0,1\}$ for its consumption of branches of type $\tau\in\mathcal B$. Let $m^L_\tau,m^R_\tau$ be the actual branch counts. The local action polytope consists of $z_j\geq0$ satisfying
\begin{equation}\label{eq:supply}
 \sum_j b^L_{\tau j}z_j=m^L_\tau,\qquad
 \sum_j b^R_{\tau j}z_j=m^R_\tau\qquad(\tau\in\mathcal B),
\end{equation}
where the missing side is omitted in an unpaired option. Each action consumes at least one branch. Unused branches may be represented by empty one-sided actions. Integral counts can be realized by assigning each action slot to a distinct branch of its specified type, and transporting the stored action via a rooted isomorphism. Joining all attachments at the designated roots produces one distinguished piece. The residual pieces are disjoint from it and from one another. The description is complete. Indeed, in an aligned common piece each attachment through a branch root uses exactly one branch on each side, and distinct attachments use distinct branches. All other selected pieces lie within branches not used by the attachment or on the unused vertices of its branches. If no attachment is used, the two roots may simply be discarded as isolated vertices. This also proves realizability for integer counts satisfying inequalities in place of~\eqref{eq:supply}, by leaving the unallocated branches unused.

The resource vector is $\sum_j z_jr_j$. The sum of masses of the actions, weighted by their counts, is at most the sum of the orders of the branches consumed on both sides, even for fractional counts. This follows by charging each action its actual consumed branch orders and summing~\eqref{eq:supply}. Thus it is at most the total order of its host component or pair. If there are at most $a_B$ action types in each catalogue, flooring the coordinates of $z$ preserves the supply inequalities and decreases the resource vector coordinatewise by mass at most $F_B=2Ba_B$.

Finally, if both components of a pair have order at most $S$, enumerate their subforests, allowing their roots to be present as singleton pieces, and retain exactly those choices for which the two root pieces are rooted-isomorphic. Record the remaining pieces by type. For a single unpaired component of order at most $S$, enumerate its subforests subject to every nontrivial piece having order at most $C$, including the piece containing the root if present. The numbers of choices and their enumeration times are bounded by functions of $B,S$. The resource bound follows from disjointness in the exact configurations. This establishes all the assertions.
\end{proof}

\subsubsection{An additive scheme for bounded branches}
We combine the local configurations with a partial matching of host components. The component matching has one global balance equation per residual type. Large components require special treatment because rounding away even one such component could cost too many edges. We guess their alignments first, leaving only small resource vectors in the fractional matching to which Lemma~\ref{lem:round} is applied.

\begin{lemma}\label{lem:bounded-additive}
For forests $G,H$ of branch bound $B$ and $0<\beta<1$, one can find a common subgraph with at least $\opt(G,H)-\beta n$ edges in time $f(B,1/\beta)n^{O(1)}$.
\end{lemma}
\begin{proof}
Assume $n\geq1$ and both forests have edges, since otherwise the result is immediate. Let $K=\opt(G,H)$, and use the notation $C,p,e_i,F_B$ of Lemma~\ref{lem:config}. Put $q=2p+1$. We will use positive integer parameters $S,T,R$ with $R\geq T$, and a positive rational $\rho$, chosen at the end. Components of order at most $S$ are called small. Mark the $T$ largest components in each host as heavy (or all if there are fewer). The first $R$ components in nonincreasing order of size on each side are called candidates.

\emph{Restriction of the comparison solution.}
Fix an optimum common forest and its aligned pairs as in Lemma~\ref{lem:config}. Delete every distinguished common piece that aligns a heavy component with an opposite component outside the candidate list. There are at most $2T$ such pairs and each opposite component has order at most $n/(R+1)$. The loss is at most $2Tn/R$. In the resulting common forest, declare each former partner of a deleted alignment unpaired unless it still has an aligned piece. Each host has only one designated root, so an existing pairing cannot conflict with this declaration. All remaining paired root pieces are untouched. Next, isolate the root of every large unpaired component by deleting all incident comparison edges, with the same deletions in both embeddings. Before these deletions every unaligned piece has at most $C$ vertices, so at most $C$ edges are lost per such root. There are at most $2n/(S+1)$ large host components over both hosts. No aligned piece is harmed, since a common piece uses disjoint vertices in each host. Every remaining unpaired large component has only residual pieces in individual branches, so it is represented by the unpaired raw action catalogue of Lemma~\ref{lem:config}. All other configurations are allowed by that lemma. The comparison value is at least
\begin{equation}\label{eq:comparison}
 K_0=K-2Tn/R-2Cn/S.
\end{equation}

The algorithm enumerates the partner of each heavy component among the first $R$ opposite components or declares it unpaired. There are at most $(R+1)^{2T}$ guesses. Reject guesses that do not describe a consistent partial matching, including reciprocal consistency for two heavy partners. For every forced option (an aligned pair or unpaired component involving a heavy component) that is small on all real endpoints, guess its exact configuration from Lemma~\ref{lem:config}. The number of these guesses is a function only of $B,S,T,R$. For forced options with a large real endpoint, keep the raw fractional action polytope. Every remaining real component has order at most $W=n/(T+1)$. There exists a guess compatible with the comparison in~\eqref{eq:comparison}. We describe how to solve one guess and will keep the largest realized common forest over all feasible guesses.

\emph{The configuration linear program.}
Form a bipartite multigraph with a real vertex for every component and private dummy vertices on the opposite side for each real vertex. For every real pair, use one edge per exact configuration if both components are small, and a single raw edge otherwise. Each real vertex has edges to its private dummy representing its unpaired configurations, exact if small and raw otherwise. Add all dummy--dummy edges, with zero resource vectors. A partial matching of real pairs extends to a perfect matching of this multigraph. To extend it, match each unpaired real vertex to its private dummy and pair the unused dummy vertices arbitrarily. Conversely every perfect matching gives such a partial matching and one option for each component. Each forced option is constrained to have its chosen edge in the matching. The exact option has already been guessed if necessary.

Let $\mathcal E$ be the set of option edges. Each $e\in\mathcal E$ has a variable $x_e\geq0$. For a raw edge $e$, let $y_{ej}\geq0$ be the count variable of its local action $j$. Denote by $m^L_{e,\tau},m^R_{e,\tau}$ its real endpoints' branch supplies, using only the appropriate side on unpaired edges. For an exact edge (including dummy--dummy edges) write $r_e$ for the fixed resource vector, and for action $j$ write $r_j$ for the vector in Lemma~\ref{lem:config}. Define the aggregate vector
\[
 v=\sum_{e\text{ exact}}x_er_e+\sum_{e\text{ raw}}\sum_j y_{ej}r_j
   =(v_g,v_{A_1},\ldots,v_{A_p},v_{B_1},\ldots,v_{B_p}).
\]
The linear program is
\begin{alignat*}{2}
 \max\quad &v_g+\sum_{i=1}^p v_{A_i},\\
 &\sum_{e\ni u}x_e=1 &&\qquad\text{for every real or dummy vertex }u,\\
 &\sum_j b^L_{\tau j}y_{ej}=m^L_{e,\tau}x_e &&\qquad\text{for every raw edge }e\text{ and left type }\tau,\\
 &\sum_j b^R_{\tau j}y_{ej}=m^R_{e,\tau}x_e &&\qquad\text{for every raw edge }e\text{ and right type }\tau,\\
 &v_{A_i}=v_{B_i} &&\qquad(1\leq i\leq p),\\
 &x_e=1 &&\qquad\text{for every forced option edge }e,\\
 &x_e,y_{ej}\geq0.&&
\end{alignat*}
In the branch equations omit the missing side for unpaired edges. The balance equations ensure that the global residual counts agree (all $e_i>0$). A feasible integral common forest with the guessed structure defines a feasible point using its component matching and its local action counts or exact records. The residual copies balance by type. Thus for the good guess the optimal LP objective is at least $K_0$. The program has size $f(B,S)n^{O(1)}$, with coefficients of polynomial binary length. Its feasible set is bounded because $0\leq x_e\leq1$, each action consumes at least one branch, and the supplies are at most $n$. A rational optimum can be computed in polynomial time. Skip infeasible guesses.

\emph{Fixed records and rounding.}
Freeze every forced edge's local resource vector at the obtained optimum, and remove its endpoints from the matching graph. For a forced raw edge retain its local action vector for later flooring. All its other incident options have zero $x$ (and zero raw counts, since every action consumes a branch). For each positive remaining raw edge, set $z_{ej}=y_{ej}/x_e$. By the scaled branch equations $z_e$ is feasible for the unscaled local action polytope. Replace the edge's raw variables by the fixed record $r_e=\sum_jz_{ej}r_j$, saving $z_e$. Discard remaining raw edges with zero $x_e$. All their action counts are zero. Retain the exact edges. All fixed records have polynomial encoding length since each is formed from a polynomial-bit rational LP optimum, dividing only by positive coordinates. The previous optimal point gives a feasible point of the resulting fixed-record LP with the same objective, since every old resource contribution is reproduced. This LP has the perfect matching degree equations on the remaining endpoints and the $p$ balance equations, with the forced contribution subtracted. Conversely each new solution lifts by setting $y_{ej}=x_ez_{ej}$ on the retained raw edges and restoring the frozen contributions. Optimize the same objective, including the constant forced contribution, and take an extreme optimum. Such a point can be obtained by ordinary rational LP, for example by successively optimizing each coordinate on the optimal face and fixing its value. The resulting point is extreme since it is a singleton obtained by successive faces.

Give each real remaining vertex its host component order and each dummy weight zero. The sum of weights is at most $2n$ and each is at most $W=n/(T+1)$. Lemma~\ref{lem:config} shows that every exact or fixed raw record has mass at most the sum of its endpoint weights. Assuming $W\leq\rho n/4$, apply Lemma~\ref{lem:round} with the $p$ balance equations. Together with the forced edges, this gives a partial matching of options whose aggregate resource vector differs from the balanced optimum by at most
\begin{equation}\label{eq:global-loss}
 2(3p+8/\rho)\frac{n}{T+1}+\sqrt{q\rho}\,n
\end{equation}
in $\ell_1$ norm. The matching need not cover every host component. Uncovered components are unused.

For every selected raw edge (including forced edges), floor its stored local action counts and realize the resulting integral actions. Lemma~\ref{lem:config} ensures feasibility with unused branches discarded, and a mass loss of at most $F_B$ per edge. There are at most $2n/(S+1)$ selected raw edges since each uses a large real component, and the chosen options do not share endpoints. Exact records need no change. Hence this final local rounding loses at most $2F_Bn/S$ resource mass. Realize all distinguished aligned pieces and match residual copies by type, discarding surplus copies on either side. The output is a common forest, as each host component is used by at most one option and each local realization has disjoint pieces.

For a nonnegative resource vector $v$, define $\Phi(v)=v_g+\sum_{i=1}^p\min\{v_{A_i},v_{B_i}\}$. For the balanced LP point this is the objective, and for a realized integral configuration collection it is exactly the number of common edges obtained by the above matching of residual types. Moreover, for any $v,v'$, $|\Phi(v)-\Phi(v')|\leq\|v-v'\|_1$ by the elementary Lipschitz inequality for the minimum of two numbers. Combining~\eqref{eq:comparison},~\eqref{eq:global-loss} and the floor loss, the good guess gives value at least
\begin{equation}\label{eq:all-loss}
 K-\frac{2Tn}{R}-\frac{2(C+F_B)n}{S}
   -\frac{2(3p+8/\rho)n}{T+1}-\sqrt{q\rho}\,n.
\end{equation}

\emph{Parameters and running time.}
Choose
\begin{align*}
 \rho&=\frac{\beta^2}{64q},&
 \gamma&=\min\left\{\frac{\rho}{4},\frac{\beta}{16(3p+8/\rho+1)}\right\},\\
 T&=\lceil1/\gamma\rceil,&
 R&=\lceil16T/\beta\rceil,&
 S&=\lceil16(C+F_B)/\beta\rceil.
\end{align*}
Then $W\leq\rho n/4$, and each of the four error terms in~\eqref{eq:all-loss} is at most $\beta n/8$. In particular, the output value is at least $K-\beta n$.

All parameters and the number of heavy guesses depend only on $B,1/\beta$. The algorithm enumerates complete configurations only on components of order at most $S$. Larger components use branch types and local action counts. The compact LP has a bounded number of variables per component pair apart from the polynomial number of matching edges. The coefficients have bit lengths bounded polynomially in the input and the accuracy-dependent constants. The conditional record $y_e/x_e$ has polynomial bit length since $x,y$ may be chosen rational basic solutions and division of two such numbers adds their numerator and denominator lengths. The second LP, the extraction of an extreme point, and the conditional expectation rounding are polynomial in these explicit encoding lengths. Realization uses the rooted isomorphisms of bounded branches and the stored exact configurations. The total running time is therefore $f(B,1/\beta)n^{O(1)}$ with an absolute exponent.
\end{proof}

\subsubsection{Removing the branch bound}
It remains to obtain bounded branches without assuming anything about the degrees of the original hosts. We first separate high-degree vertices and then cut at regularly spaced depths. The total number of deleted host edges bounds the damage to any common subgraph.

\begin{figure}[htbp]
\centering
\begin{tikzpicture}[
depbox/.style={draw=black!65,rounded corners=2pt,inner xsep=4pt,inner ysep=4pt,minimum height=1.13cm,text width=2.9cm,align=center,font=\small},
 compbox/.style={depbox,fill=coreblue!7,draw=coreblue},
 algbox/.style={depbox,fill=branchgreen!7,draw=branchgreen},
 resultbox/.style={depbox,fill=cutorange!7,draw=cutorange},
 depedge/.style={-{Stealth[length=2.0mm,width=1.5mm]},draw=black!75,line width=.65pt,rounded corners=2.5pt,shorten <=1pt,shorten >=1pt}
]
\node[algbox,text width=4.1cm] (r) at (0,0) {Lemma~\ref{lem:round}\\Fractional matching\\rounding};
\node[algbox,text width=4.1cm] (c) at (6,0) {Lemma~\ref{lem:config}\\Local configuration\\actions};
\node[algbox,text width=5.3cm] (b) at (3,-1.95) {Lemma~\ref{lem:bounded-additive}\\Additive EPTAS for\\bounded branches};
\node[resultbox,text width=5.3cm] (a) at (3,-4.15) {Theorem~\ref{thm:additive}\\Additive EPTAS for\\arbitrary forests};
\draw[depedge] (r.south) -- (0,-.95) -- (2.0,-.95) -- ([xshift=-1cm]b.north);
\draw[depedge] (c.south) -- (6,-.95) -- (4.0,-.95) -- ([xshift=1cm]b.north);
\draw[depedge] (b.south) -- (a.north) node[midway,right,font=\footnotesize,inner sep=3pt,align=left] {Apply after\\host pruning};
\end{tikzpicture}
\caption{The additive approximation scheme and its two supporting lemmas.}
\label{fig:additive-roadmap}
\end{figure}
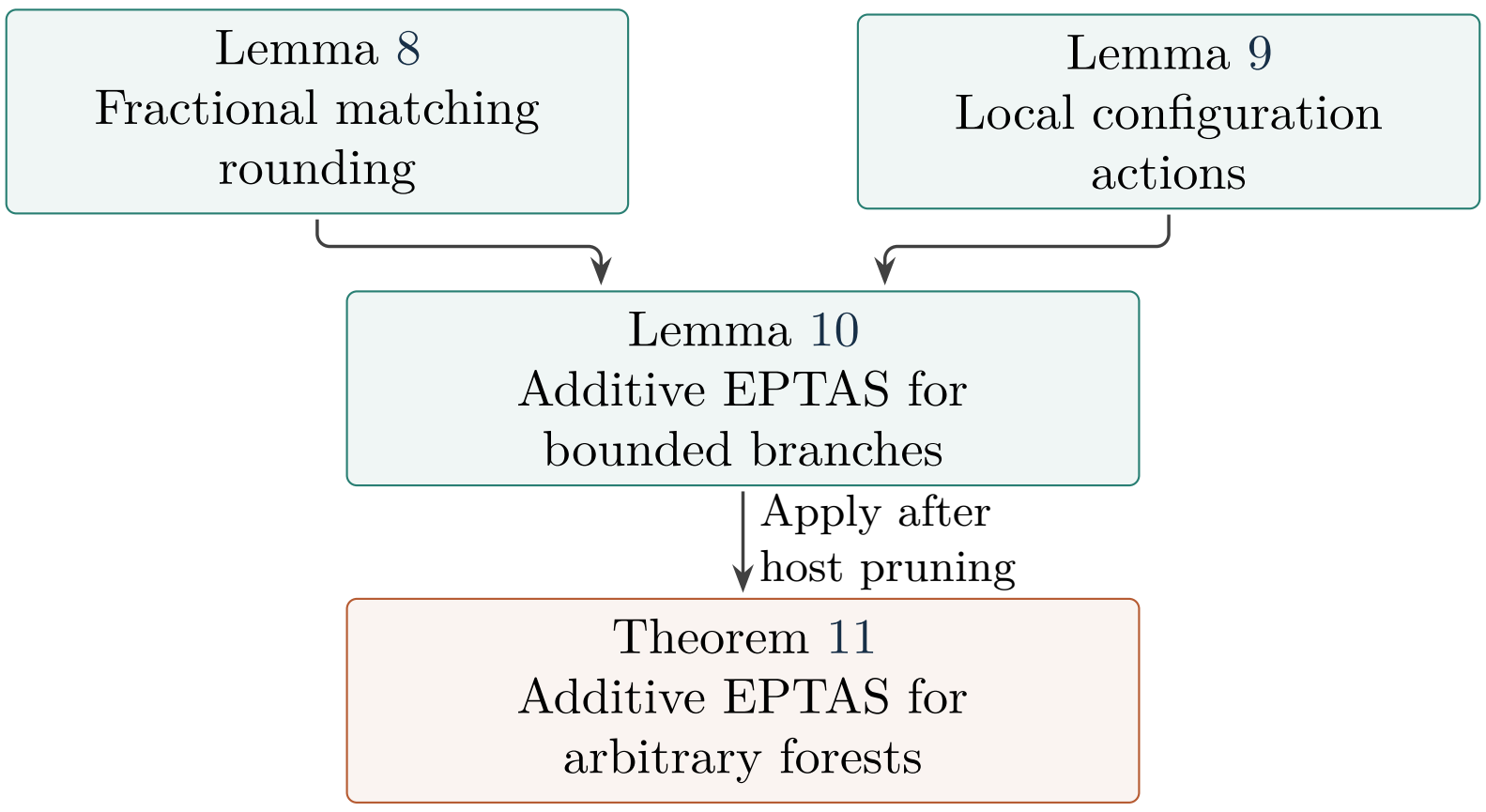

Figure~\ref{fig:additive-roadmap} shows how the rounding and configuration lemmas yield the bounded-branch scheme. The final pruning step removes its branch-size restriction.

\begin{theorem}\label{thm:additive}
For any $0<\alpha<1$, one can find a common subgraph of two forests with at least $\opt(G,H)-\alpha n$ edges in time $f(1/\alpha)n^{O(1)}$.
\end{theorem}
\begin{proof}
Let $\Delta=\lceil16/\alpha\rceil$ and $L=\lceil8/\alpha\rceil$. Root the components of each host. Delete the parent edge of each nonroot vertex of original degree at least $\Delta$. Since each forest has degree sum at most $2n$, at most $4n/\Delta$ edges are deleted over both hosts. Every surviving component contains at most one high-degree vertex. Reroot at that vertex if present, otherwise arbitrarily. In each host delete one sparsest residue class of edges according to child depth modulo $L$, losing at most $2n/L$ edges in total. Each surviving component has height at most $L$ in this rooting (root it at its highest surviving vertex), and each nonroot vertex has original degree below $\Delta$. Therefore its designated root has branches of order at most $B=(\Delta+1)^{L+2}$. The total host-edge loss is at most $\alpha n/2$. Restrict a fixed optimal common forest by deleting the edges whose image is deleted from either host. Each deleted host edge destroys at most one edge of the common forest in its embedding. Thus the new optimum is at least $\opt(G,H)-\alpha n/2$. Apply Lemma~\ref{lem:bounded-additive} with branch bound $B$ and accuracy $\beta=\alpha/2$. The result has at least $\opt(G,H)-\alpha n$ edges, and the running time has the required form since $B$ depends only on $1/\alpha$.
\end{proof}

\Needspace{16\baselineskip}
\subsection{Combining compression and additive approximation}
The only role of compression in the final algorithm is to turn the additive error of Theorem~\ref{thm:additive} into a relative one. Since the compression constant is computable from $\eta$, the additive accuracy can be fixed before the reduced optimum is known.

\begin{proof}[Proof of Theorem~\ref{thm:main}]
Let $K=\opt(G,H)$. If either forest has no edge, return the empty forest. Otherwise set $\eta=\varepsilon/10$ and apply Theorem~\ref{thm:compression} to obtain $G'\subseteq G,H'\subseteq H$. Let $n'=\max\{|G'|,|H'|\}$. We have $n'\leq C_\eta K$ and $\opt(G',H')\geq(1-8\eta)K$. Invoke Theorem~\ref{thm:additive} on $G',H'$ with accuracy $\alpha=\eta/C_\eta$ (increasing $C_\eta$ to at least one if necessary). The resulting common forest has at least
\[
 \opt(G',H')-\alpha n'\geq(1-8\eta)K-\alpha C_\eta K
 =(1-9\eta)K\geq(1-\varepsilon)K
\]
edges. Its embeddings into the subforests are also embeddings into the original forests. The construction and the additive algorithm are deterministic and neither requires $K$. Since $C_\eta$ is computable from $\eta$, every accuracy-dependent parameter is a function of $1/\varepsilon$ alone, and both algorithms have absolute polynomial exponents. This proves the theorem.
\end{proof}

\FloatBarrier
\section{Weighted forests and the role of degree}\label{weights}
\begin{figure}[!htbp]\centering
{\color{blueink}\bfseries Bounded degree and the obstruction at high degree\par}\smallskip
\begin{tikzpicture}[font=\small,>=Stealth]
\node[goalbox] (main) at (2.5,-5.16) {\textbf{Theorem~\stref{degree}}\\One bounded host};
\node[cell] (norm) at (0,-0.0) {\textbf{Lemma~\stref{norm}}\\Normalization};
\node[cell] (prefix) at (0,-1.72) {\textbf{Lemma~\stref{prefix}}\\Prefix rounding};
\node[cell] (rank) at (5,-0.0) {\textbf{Lemma~\stref{rank}}\\Partner ranks};
\node[cell] (blocks) at (0,-3.44) {\textbf{Theorem~\stref{blocks}}\\Bounded blocks};
\node[cell] (prune) at (5,-3.44) {\textbf{Lemma~\stref{prune}}\\Pruning};
\node[cell] (code) at (10,-0.0) {\textbf{Lemma~\stref{code}}\\Separated lists};
\node[cell] (alphabet) at (5,-1.72) {\textbf{Proposition~\stref{alphabet}}\\Alphabet size};
\node[cell] (clause) at (10,-1.72) {\textbf{Lemma~\stref{clause}}\\Clause paths};
\node[goalbox] (apx) at (10,-3.44) {\textbf{Theorem~\stref{apx}}\\Caterpillars};
\draw[link] ([xshift=8mm]blocks.south) -- ([xshift=-8mm]main.north);
\draw[link] ([xshift=-8mm]prune.south) -- ([xshift=8mm]main.north);
\draw[link] (norm.west) -- ++(-.45,0) |- (blocks.west);
\draw[link] (prefix) -- (blocks);
\draw[link] (rank.west) -- ++(-.45,0) |- ([yshift=2mm]blocks.east);
\draw[link] (code.east) -- ++(.42,0) |- (apx.east);
\draw[link] (clause) -- (apx);
\end{tikzpicture}
\par\bigskip
{\color{blueink}\bfseries Stars of unbounded degree\par}\smallskip
\begin{tikzpicture}[font=\small,>=Stealth]
\node[goalbox] (main) at (10,-1.72) {\textbf{Theorem~\stref{supply}}\\Supply bounds};
\node[cell] (port) at (0,-0.0) {\textbf{Lemma~\stref{port}}\\Sorted ports};
\node[cell] (unary) at (5,-0.0) {\textbf{Lemma~\stref{unary}}\\Profit labels};
\node[goalbox] (types) at (10,-3.44) {\textbf{Theorem~\stref{types}}\\Weight families};
\node[cell] (parity) at (10,-5.16) {\textbf{Corollary~\stref{parity}}\\One unit host};
\node[cell] (exact) at (0,-1.72) {\textbf{Theorem~\stref{exact}}\\Named vertices};
\node[cell] (balanced) at (0,-3.44) {\textbf{Theorem~\stref{balanced}}\\Rounded supplies};
\draw[link] ([xshift=8mm]unary.south) -- ([xshift=-8mm]main.north);
\draw[link] (port) -- (unary);
\draw[link] (main) -- (types);
\draw[link] (types) -- (parity);
\draw[link] (port) -- (exact);
\draw[link] (exact) -- (balanced);
\end{tikzpicture}
\caption{Proof dependencies. Each arrow leads from a result to a proof using it. Click a number to go to its statement.}\label{fig:map}
\end{figure}
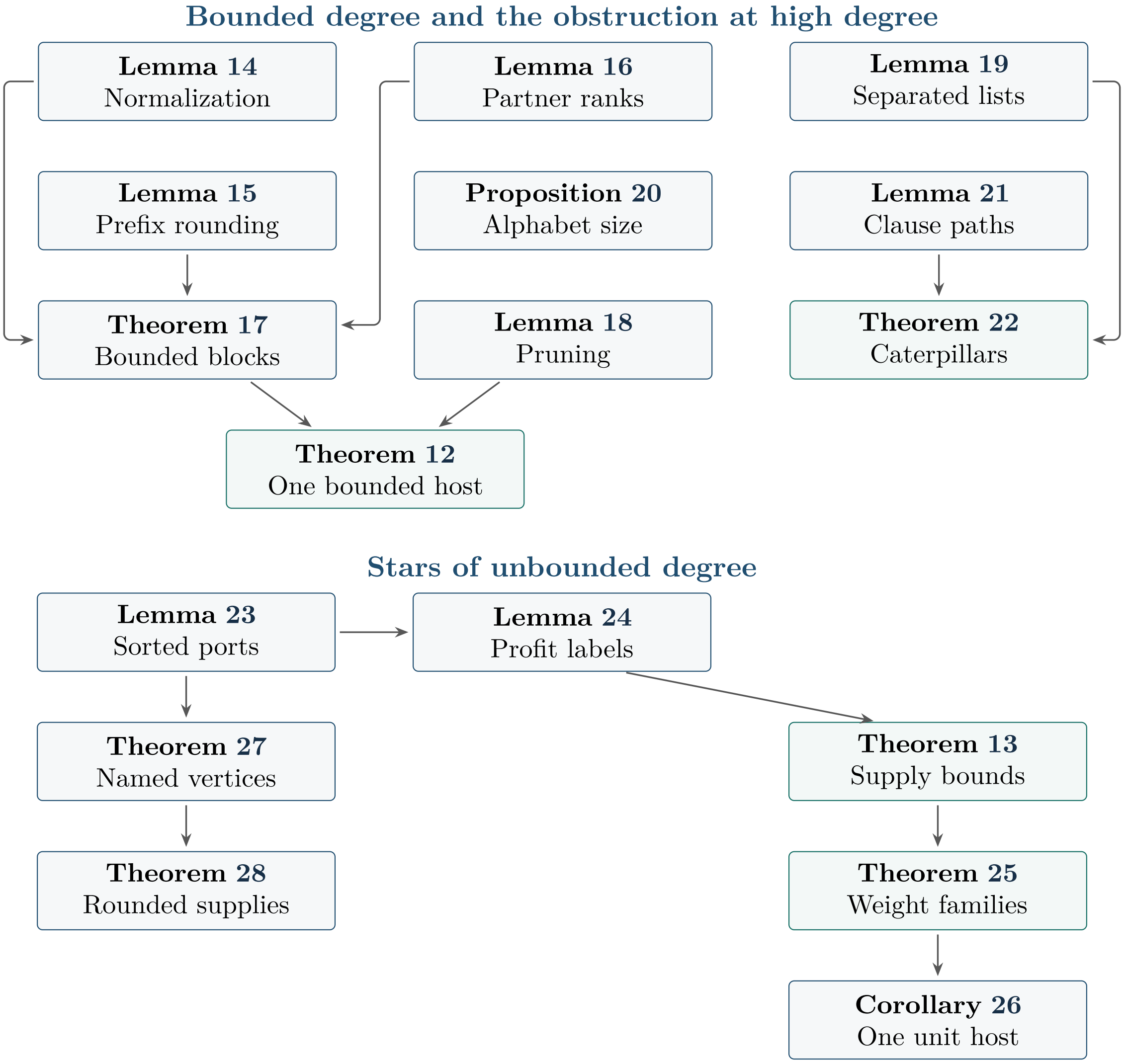

In the product objective a few high-value edges may carry almost all the profit. We first use bounded degree to control the sizes of the pieces that must be matched. We then study the choices at a single unbounded-degree center.
\Needspace{5\baselineskip}\begingroup\begin{theorem}\label{st:degree}
If $G,H$ are forests and $\Delta(G)\le\Delta$, a bijection of value at least $(1-\eps)K$ can be found deterministically in time $f(\Delta,1/\eps)\poly(n,L)$.
\end{theorem}\endgroup
At a vertex of large degree we have to choose both the number and the weights of the edges to use. In fact the problem is APX-hard even for a star forest against short caterpillars (Theorem~\stref{apx}). To isolate the role of weights, call the decreasing list of positive weights of a star its \emph{profile}. Fix either endpoint of a single edge as its center. Let $T$ count distinct profiles in the source.
\Needspace{5\baselineskip}\begingroup\begin{theorem}\label{st:supply}
For a star forest with $T$ profiles against an arbitrary weighted forest, a deterministic $(1-\eps)$-approximation runs in $(C/\eps)^{O(T)}(n/\eps)^{O(1/\eps)}\poly(L)$ time for an absolute $C$.
\end{theorem}\endgroup
By rounding multiplicities, a single weight needs only logarithmically many profiles. Theorem~\stref{types} gives a PTAS even for several fixed weights if each star is monochromatic. Both algorithms allow arbitrary weight ratios. Figure~\ref{fig:map} gives their proof dependencies.

Throughout $0<\eps<1$. For Theorem~\stref{supply} a recurrence computes expected rewards using small counters. A second traversal fixes every debit deterministically and bounds the reward lost to excess stars. Theorem~\stref{balanced} gives a different scheme with an absolute polynomial exponent for a fixed number of profiles. Theorem~\stref{exact} deals with a small matching number.

\subsection{Matching components of bounded order}
A block is a set of at most $B$ vertices in a partition with no positive edge between parts. Assume $B\ge2$, write $s=\binom B2$, ignore zero blocks and take an integer $M\ge1$. In each block divide by its largest weight, round down to multiples of $1/M$, and multiply back. The multiplier is its scale. Write $K'$ for the optimum after rounding and $\alpha_i,\beta_i$ for the scales in decreasing order, padded with zeros.
\Needspace{5\baselineskip}\begin{lemma}\label{st:norm}
The blockwise rounding above reduces the optimum by at most $2sK/M$.
\end{lemma}

\begin{proof}
Pairing one maximum edge per block in order gives a matching worth $\sum_i\alpha_i\beta_i\le K$. Under any bijection the positive contributions define a bipartite multigraph on the blocks of maximum degree $s$. Add dummy vertices and edges to make it $s$-regular and repeatedly extract perfect matchings by Hall's theorem. On each matching the sum of scale products is at most $\sum_i\alpha_i\beta_i$ by rearrangement. Each product is reduced by at most $2/M$ times its scale product. Summation proves the claim.
\end{proof}
\subsubsection{A linear program for sorted pairings}
Select any subset of positive edges in each rounded block. Its nontrivial connected components are called fragments. A fragment type records its graph and normalized edge weights. A category $r$ is an ordered pair of types with isomorphic supports, the first type belonging to the first host. Use the full catalogue for the grid and order bound, including possible induced remainders. Its coefficient $c_r$ is the maximum sum of products of normalized weights over these isomorphisms. A configuration chooses the subset and assigns each fragment a compatible partner type. It therefore gives a vector $v\in\{0,\ldots,B\}^q$ counting fragments in the $q$ categories. All types and configurations can be enumerated in time depending only on $B,M$ per block.

In one category pair available fragments in decreasing scale order, stopping when either side runs out. This maximizes the certified sum by rearrangement. The matched fragment maps use disjoint vertices, and conversely the positive edges of any bijection decompose into just such fragments. Thus integral configurations optimize the rounded instance exactly.

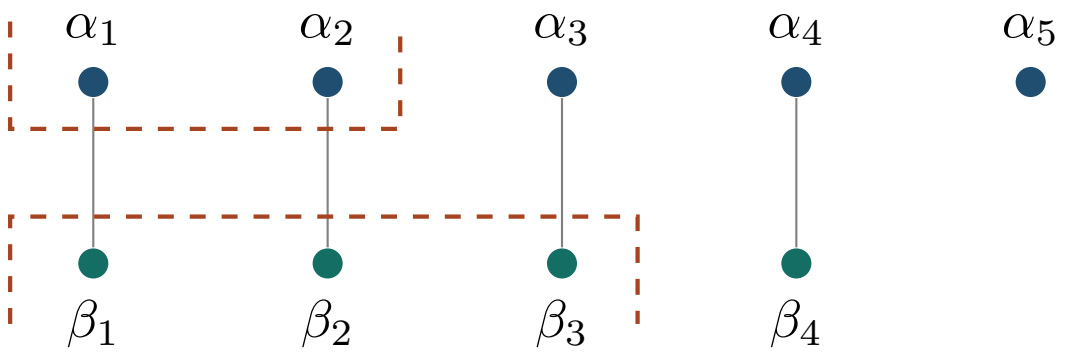
\begin{figure}[htbp]\centering
\begin{tikzpicture}[font=\small,>=Stealth]

\foreach \i in {1,...,5}{\node[pt,label=above:$\alpha_{\i}$] (a\i) at (1.55*\i,1.2){};}
\foreach \i in {1,...,4}{\node[dotg,label=below:$\beta_{\i}$] (b\i) at (1.55*\i,0){};\draw[black!50](a\i)--(b\i);}
\draw[cut] (1,1.6)--(1,.89)--(3.58,.89)--(3.58,1.6);
\draw[cut] (1,-.4)--(1,.31)--(5.15,.31)--(5.15,-.4);
\end{tikzpicture}
\caption{Sorted pairing in one category. The two marked prefixes contain two and three fragments. Exactly two pairs meet both prefixes, the coefficient recovered by the smaller prefix count.}\label{fig:prefix}\end{figure}

Let $x_{it}$ be a distribution over the configurations $t$ of block $i$ of the first graph and $y_{jt}$ the corresponding variables on the second. Let
\[
 A_{ir}=\sum_{u\le i,t}x_{ut}v_{ut,r},\qquad
 D_{jr}=\sum_{u\le j,t}y_{ut}v_{ut,r}.
\]
For each triple impose $0\le z_{ijr}\le A_{ir}$ and $z_{ijr}\le D_{jr}$, and maximize
\[
 \sum_{i,j,r}c_r(\alpha_i-\alpha_{i+1})(\beta_j-\beta_{j+1})z_{ijr}.
\]
Indeed the number paired within both prefixes equals the smaller prefix count. Expanding each matched scale as a telescoping sum proves the formula, as illustrated in Figure~\ref{fig:prefix}.

\Needspace{5\baselineskip}\begin{lemma}\label{st:prefix}
A fractional solution can be rounded deterministically with loss at most $C\alpha_1\beta_1$, where $C=qB\sum_r c_r$.
\end{lemma}

\begin{proof}
Process blocks on one side in order. Freeze every integral choice. Add the next distribution and replace the distributions of all unfrozen blocks by a vertex of their product of simplices intersected with the $q$ equations preserving the aggregate vector. At most $q$ remain fractional. Otherwise more than $q$ independent perturbations within simplices with at least two positive entries would have a nonzero combination annihilating the equations, contradicting extremality. At the end round remaining blocks arbitrarily.

At any prefix boundary the total still equals its original fractional vector. Only the at most $q$ then unfrozen blocks in that prefix can ever change it. Each coordinate therefore changes by at most $qB$. A polynomial-bit implementation writes the aggregate right side as the original fractional prefix minus the frozen integer choices. Each auxiliary LP has at most $q+1$ blocks and polynomial input length. Repeat on the other side. Every minimum of two prefix counts drops by at most $qB$. Telescoping the nonnegative coefficients yields the claimed loss.
\end{proof}

\subsubsection{Removing the additive error}
The additive estimate is useful only when the largest scales are moderate. We guess the assignments carrying large products. The challenge is to bound the number of possible partners independently of $n$.
\Needspace{5\baselineskip}\begin{lemma}\label{st:rank}
In some optimum of the rounded instance, on both sides, a block beyond rank $R$ within its normalized type contributes at most $K'/R$.
\end{lemma}

\begin{proof}
The load of a first-side block is its contribution divided by its scale. Exchanging the images of equal-type blocks of scales $a>a'$ and loads $l,l'$ changes the objective by $(a-a')(l'-l)$. Optimality forces $l\ge l'$. Break scale ties in decreasing load order by permuting equal-scale blocks to a fixed order. This preserves the contribution of every opposite block. The same operation on the other side therefore establishes both orders simultaneously. The first $R$ contributions of a type sum to at most the rounded optimum $K'$, proving the assertion.
\end{proof}

\Needspace{5\baselineskip}\begin{theorem}\label{st:blocks}
On blocks of order at most $B$ there is a deterministic relative EPTAS with time $f(B,1/\eps)\poly(n,L)$.
\end{theorem}

\begin{proof}
Call the $T$ largest scales on each side heavy, or all if fewer exist. In the optimum from Lemma~\stref{rank}, discard heavy incident terms whose opposite block is beyond rank $R\ge T$ in its type. At most $2Ts$ terms are lost, of total value at most $2TsK'/R$. Break ties in the global scale order consistently with each type order. Enumerate every partial injection between the vertices of the first $R$ blocks of each type on both sides. This includes the restriction to endpoints of the remaining heavy terms.

Remove all heavy vertices and all used vertices, preserving the induced remainders of other blocks with their original scales. Every term with neither block heavy survives for the correct guess, since an assigned vertex in a light block was paired to a heavy block. Apply Lemma~\stref{prefix} to the residual blocks. Pad by dummy isolates if necessary, discard dummy assignments, unite the partial maps and complete. The loss beyond normalization is at most
\[
 2TsK'/R+C\alpha_{T+1}\beta_{T+1}\le(2Ts/R+C/T)K'
\]
by the maximum-edge matching. Use $M\ge6s/\eps$, then $T\ge\max(1,3C/\eps)$ and $R\ge\max(T,6Ts/\eps)$. Lemma~\stref{norm} and the two losses yield $1-\eps$. The number of types, guesses and configurations depends only on $B,\eps$. All arithmetic, matching and linear programming have absolute polynomial exponents.
\end{proof}

For two bounded-degree forests we can now cut one edge-depth residue modulo $l=\lceil4/\eps\rceil$ in each host. Root each tree arbitrarily and index an edge by the depth of its child. Some pair of residues destroys at most $2K/l$ by averaging. Try all pairs, solve the bounded blocks to accuracy $\eps/2$, and evaluate in the original instance. Every block has order at most $\sum_{i=0}^l\Delta^i$ for maximum degree $\Delta$.

The same conclusion holds for two bounded-degree hosts excluding a fixed minor. Choose fixed $s$ so both exclude $K_{s,s}$ as a minor. The breadth-first decomposition in \cite[Theorems 3.1--3.2]{krs} uses at most $s$ rounds with a residue modulo $l>s$ and yields weak diameter at most $4ls^2$ for every offset sequence. In each round leave components of diameter at most $l$ intact and share the offset across the remaining components. Every remaining edge is cut with probability at most $1/l$ conditional on earlier offsets. Thus $l\ge4s/\eps$ suffices, enumerating both sequences. Bounded degree bounds every weak-diameter block by the size of a ball in the original graph.

\subsection{Pruning one host}
For a selected common forest $F$ of order at most $B$ per component, the larger degrees in the host $H$ arise from many alternatives for embedding the same small branch. We keep the best alternatives for finitely many integer-labelled patterns. Rounding is done on the opposite side for analysis only.
\Needspace{5\baselineskip}\begin{lemma}\label{st:prune}
For integers $Q\ge1$, $M>2B$, $p=2B^2/(M-2B)\le1$, a deterministic algorithm produces $H'\subseteq H$ of degree bounded in $B,Q,M$. Any comparison of value $V$ with components of order at most $B$ has a replacement worth at least $(1-p)(V-BK/Q)$.
\end{lemma}

\begin{figure}[htbp]\centering
\begin{tikzpicture}[font=\small,>=Stealth]

\foreach \i in {0,6}{\node[pt,label=below:$x$] (x\i) at (\i,0){};\draw[cut] (x\i)--++(1.45,1) node[pt,label=above:{\ifnum\i=0 old\else new\fi}]{};}
\draw[keep] (x0)--++(-1.45,1) node[dotg,label=above:new]{};
\draw[cut] (x6)--++(-1.45,1) node[dotg,label=above:new]{};
\end{tikzpicture}
\caption{At a shared vertex $x$, a newly routed branch takes priority over an old occurrence (left). When two new occurrences meet, both are discarded (right). Dashed segments represent deleted edges.}\label{fig:weightedcollision}\end{figure}
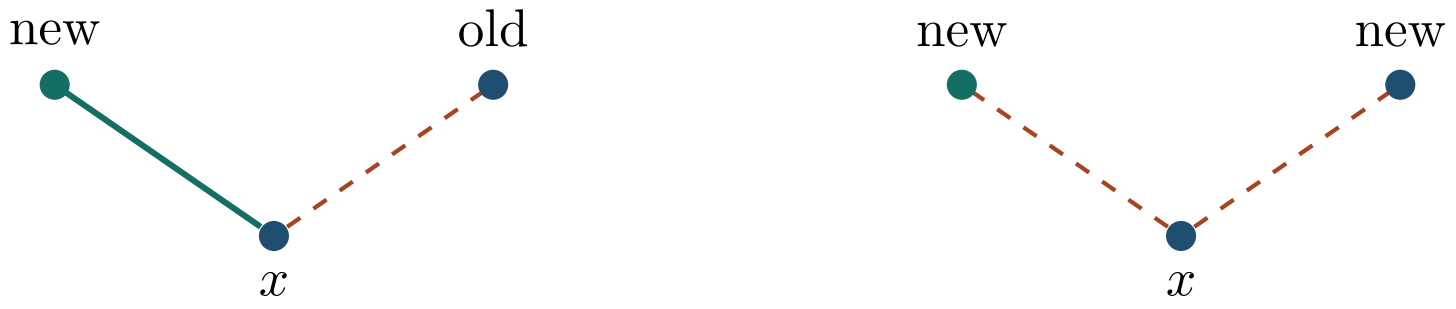

\begin{proof}
Let $a_T,b_T$ be the maximum selected weights on the two sides of component $T$. Drop zero-profit components. Temporarily round the first-side weights down to multiples of $a_T/Q$. Total loss is at most $(B/Q)\sum_T a_T b_T\le BK/Q$, since re-pairing one maximum edge on either side of each component gives a feasible matching, even if the two maxima did not originally correspond.

Root $H$ and enumerate rooted trees on at most $B$ vertices whose root has one child and whose edges have labels in $\{0,\ldots,Q\}$. For each pattern, root image $v$ and possible first child image $w$ compute the best downward embedding, with score equal to the sum of integer labels times corresponding host weights. Even label zero must use an edge. At a pattern vertex $i$ mapped to $x$, match all children $j$ injectively to children $y$ of $x$ with scores $j_{ij} b_{xy}+D(j,y)$, where $j_{ij}$ is the edge label and $D(j,y)$ the descendant optimum. Forbid infeasible pairs. Child subtrees are disjoint, so induction proves exactness.

Retain the best $M$ distinct first children, or all if fewer, with one maximizing witness each. Let $H'$ be the union of these witnesses, including unused vertices as isolates. An edge incident to $x$ can occur only in witnesses rooted at $x$ or one of at most $B$ ancestors. Thus the degree is at most $(B+1)M B$ times the catalogue size. All computations are deterministic and polynomial per pattern with a fixed exponent.

\smallskip\noindent\emph{Rerouting.}
Root each comparison component at its highest image in $H$. At an original vertex, keep the original first child if retained for its branch pattern, and recurse. Otherwise choose uniformly from the $M$ retained children, excluding those originally used there by this component and those chosen for earlier replacements there. At least $M-2B$ remain. Replace the entire branch by the stored witness, without recursing inside it. The rounded profit cannot decrease. Each replacement enters a child subtree disjoint from the original component. Two such replacement subtrees are disjoint, since their departure vertices are original and choices at a common departure use distinct children. Thus each component remains injective.

\smallskip\noindent\emph{Collisions between components.}
Make choices independently across comparison components. At a fixed $x$ a new occurrence can arise only from an original departure at distance at most $B$ above $x$. There are at most $B$ such vertices over all components by disjointness. Each has at most $B$ attempts. Conditional on earlier choices within that component, entering the relevant child subtree has probability at most $1/(M-2B)$. Thus a new occurrence has probability at most $B^2/(M-2B)$. The same bound for other components holds after conditioning on the entire rerouting of one component.

Keep a unique new occurrence over an old one. At two or more new occurrences delete all occurrences there. Otherwise leave vertices unchanged. Delete corresponding vertices and incident selected edges on the other side. As Figure~\ref{fig:weightedcollision} illustrates, an old or new endpoint of the conditioned component can now be lost only through another component's new occurrence. Each edge survives with probability at least $1-p$. Its rerouted profit is fixed under the conditioning. Taking expectations proves existence of disjoint fragments worth at least the stated bound, also for the true weights.
\end{proof}

\begin{proof}[Proof of Theorem~\stref{degree}]
Assume $K>0$ and $\Delta\ge1$. Root an optimal common forest for analysis only. Delete one residue of selected edge depths modulo $l=\lceil4/\eps\rceil$ to keep at least $(1-\eps/4)K$ in components of order at most $B=\max(2,\sum_{i=0}^l\Delta^i)$. Choose $Q\ge4B/\eps$ and $M$ with $p\le\eps/4$. Lemma~\stref{prune} gives a bounded-degree host retaining at least $(1-\eps/4)(1-\eps/2)K$. Both hosts now have bounded degree. Apply the forest consequence of Theorem~\stref{blocks} with error $\eps/4$ and evaluate the result on the original weights. The three factors give at least $(1-\eps)K$. Only the proof selected a comparison and made random choices. The algorithm constructs the witness union and optimizes on it deterministically. If the bounded-degree host excludes a fixed minor instead, the selected graph is still a forest and the minor-free consequence applies.
\end{proof}

\subsection{Hardness on caterpillars}
We next encode an identity by a decreasing list of small positive weights. A center sent to a wrong identity loses more than it can earn from its two structural edges. This makes the reduction work without lists of permitted partners.
\Needspace{5\baselineskip}\begin{lemma}\label{st:code}
There are $q$ decreasing rational profiles of polynomial length with entries at most $3/(1024q)$, squared norms in $[9(1-64^{-2}),9]$, and distinct-profile inner products below $71/28$.
\end{lemma}

\begin{proof}
Choose a square integer $h$ divisible by four between $\lceil\log_2(2q)\rceil$ and $O(\log(q+1))$, set $d=256h$, and partition $[d]$ into $h$ blocks of 256 positions. Choose $q$ words $C_i$ containing one position per block and agreeing pairwise in fewer than $h/4$ positions. Against each earlier word a random word has failure probability at most $\binom{h}{h/4}256^{-h/4}\le2^{-h}$. The union bound ensures existence at each step and exhaustive search over $256^h$ choices is polynomial.

Put $T=1024q$, $R=64$, $L_j=T^2R^{2j}$. Let $e_j$ equal $1/(TR^j)$ on its first $L_j$ coordinates and zero elsewhere. Its norm is one, and $\langle e_j,e_l\rangle=R^{-|j-l|}$. Use the coordinatewise maximum
\[
 p_i=\frac3{\sqrt h}\max_{j\in C_i}e_j .
\]
The sum of squares is at most nine. The disjoint annuli $(L_{j-1},L_j]$ for selected $j$ give at least $9(1-R^{-2})$. Replacing both maxima by sums gives cross product at most $9(|C_i\cap C_j|/h+2/63)<71/28$, since the off-diagonal geometric series on either side sums to $1/63$. Every positive entry has denominator dividing $\sqrt h TR^d$. The longest list has $T^2R^{2d}=q^{O(1)}$ entries. These are explicit lists.
\end{proof}
The logarithmic alphabet arises from the separation required of the lists themselves.
\Needspace{5\baselineskip}\begin{proposition}\label{st:alphabet}
If $q$ decreasing nonnegative profiles use $c$ common positive values, have squared norms in $[L_0,U]$ and pairwise inner products at most $C<L_0$, then $q\le(1+U/(L_0-C))^c$.
\end{proposition}

\begin{proof}
Write the alphabet as $a_1>\cdots>a_c>0$, $a_{c+1}=0$. A decreasing list has multiplicities $n_j$ and prefix lengths $N_j=\sum_{i\le j}n_i$. Its coordinatewise square is $\sum_j(a_j^2-a_{j+1}^2){\bf1}_{[1,N_j]}$. Thus for two lists, padding with zeros,
\[
 \|p-p'\|_2^2\le\|p^2-(p')^2\|_1
 \le\sum_j(a_j^2-a_{j+1}^2)|N_j-N'_j|
 \le\sum_j a_j^2|n_j-n'_j|.
\]
The energy vectors $(a_j^2n_j)_j$ have $\ell_1$ norm at most $U$ and separation at least $2(L_0-C)$. Disjoint open balls of radius $L_0-C$ around them lie in the ball of radius $U+L_0-C$. Compare volumes.
\end{proof}
\subsubsection{Encoding a cut}
Let $J$ be a simple graph of maximum degree three with $m>0$ edges and maximum cut $C^*$. We use APX-hardness of Max Cut on this class~\cite{alimonti}. For each edge $uv$ use the two clauses of weight one $(x_u\lor x_v)$ and $(\neg x_u\lor\neg x_v)$. Replace each occurrence by a separate variable and interleave these copies cyclically with one new dummy per occurrence of the original variable. Direct an implication of weight three around each consecutive pair on that cycle. There are $q=8m$ variables including dummies.
\Needspace{5\baselineskip}\begin{lemma}\label{st:clause}
The maximum satisfied weight is $3q+m+C^*$. Every assignment of weight $S$ gives a cut of value at least $S-3q-m$. The clauses have an incidence representation on paths of length at most six.
\end{lemma}

\begin{proof}
A nonconstant cycle violates an implication. Setting all its variables to zero gains at least three and can lose only the positive clauses at that variable, at most three. Repair successively. A consistent assignment satisfies all $q$ implications and earns $m+C$ on original clauses for its cut $C$. This proves both directions.

For each variable use two literal vertices, one per value. Join the satisfying literals of each clause by an edge of that weight. The implications form a matching of literals, each containing a dummy endpoint. The original edges also form a matching, avoiding dummies. Each component is therefore a path of one or three edges. Subdivide each edge by a clause vertex, copying the weight to both halves. A choice of one literal per variable permits a distinct incident assignment of all satisfied clause vertices to chosen literals, with at most two per literal. Conversely no unsatisfied clause can contribute by this rule.
\end{proof}

\Needspace{5\baselineskip}\begingroup\begin{theorem}\label{st:apx}
Weighted overlap is APX-hard for a star forest against caterpillars of diameter at most eight, and for two connected caterpillars, with polynomially bounded integer weights from $O(\log n)$ distinct values.
\end{theorem}\endgroup

\begin{proof}
Write $K^*$ for the optimum before scaling the weights. Use $h,d,T=1024q,R=64$ and the lists $p_i$ from the construction in Lemma~\stref{code}. For each variable use a source star with two unit structural edges and one leaf per positive entry of $p_i$. Attach the same list to each of its two literal vertices in Lemma~\stref{clause}. Figure~\ref{fig:clause} shows the core. Pad by isolates. Put $B_0=\sum_i\|p_i\|_2^2$. An assignment maps each star center to its selected literal, pairs corresponding profile leaves and maps structural leaves to the assigned clauses. Thus $K^*\ge B_0+3q+m+C^*$.

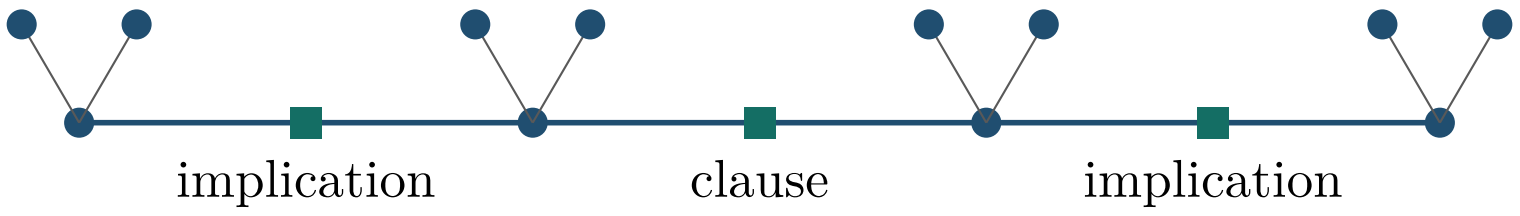
\begin{figure}[htbp]\centering
\begin{tikzpicture}[font=\small,>=Stealth]

\draw[inkline] (0,0)--(9,0);
\foreach \i in {0,3,6,9}{\node[pt] at (\i,0){};\foreach \d in {-.38,.38}\draw[black!65] (\i,0)--++(\d,.65) node[pt]{};}
\foreach \i/\l in {1.5/implication,4.5/clause,7.5/implication}{\node[fill=greenink,inner sep=3pt,label=below:\l] at (\i,0){};}
\end{tikzpicture}
\caption{A component after subdivision. The middle clause is an original one, with one implication on either side. Green squares are clause vertices. The two pendant strokes at a literal stand for its whole weight profile.}\label{fig:clause}\end{figure}

For any partial injection call a center bad if it misses both its own literals. Decode all other centers, assigning bad ones arbitrarily. Let $b$ count bad centers and $S$ be satisfied clause weight. Rearrangement bounds profile-to-profile contributions by $B_0-gb$, where $g=9(1-64^{-2})-71/28>6$. At a wrong literal use the cross bound. At a leaf at most one profile edge can contribute, worth at most $(3/T)^2$, and at a clause vertex none can. Structural-to-structural terms are worth at most $S+6b$ since each good center reaches only satisfied clauses, each used at most once. Mixed terms contribute at most $2q(3/T)+2q(9/T)=3/128$ because every image has structural degree at most two. The repaired cut $C$ therefore satisfies
\[
 \operatorname{val}(\pi)\le B_0+3q+m+C+3/128.
\]

For connected caterpillars join the source centers into a path and concatenate the target core paths at literal endpoints before padding. Equalize orders by new leaves on a spine vertex. At common order $N$ give each new edge weight $1/(1024N)$. Fewer than $2N$ terms involve new edges, each at most $3/(1024N)$. The old terms still form a partial injection. Total slack is below $1/32$. Thus $K^*\le12q+2m+1/32\le197C^*$ and by integrality of cut values,
\[
 C^*-C\le(32/31)(K^*-\operatorname{val}(\pi)).
\]
Scale both hosts by $\sqrt h TR^d\cdot1024N$. All positive weights become polynomially bounded integers with $O(\log N)$ distinct values. The ratio is unchanged. Explicitly a relative deficit $\xi$ gives cut deficit at most $(197\cdot32/31)\xi C^*$. Taking the better of this cut and a half-cut by conditional expectations also gives a constant-factor bound for large deficits. This proves approximation-preserving hardness in both cases.
\end{proof}

\FloatBarrier
\section{Stars, weights and supplies}\label{supplies}
\subsection{What the weights at a center encode}
The preceding hardness proof uses many distinguishable lists. Proposition~\stref{alphabet} limits how many such lists a small alphabet can support. We now exploit repeated lists algorithmically. Write $A$ for the source star forest, and write $a_{t,1},\ldots,a_{t,d_t}$ for the profile of type $t$, with $s_t$ copies. Ignore isolated vertices until completion.

A star of degree $d$ may contribute just three edges. Tree covering and spanning containment~\cite{baumbach,youstars,liuforest} address related questions with prescribed coverage. Here the number of leaves at each center and the subset of covered target vertices are variable. We use an ordering to compute local profits, cut the target by depth and enforce the supplies by a deterministic variant of probabilistic counting.

\subsection{Representing a selected star}
A certificate is a collection of vertex-disjoint oriented stars in $H$, each with one outward center, at least one edge, a type $t$ and at most $d_t$ leaves. At most $s_t$ members have type $t$. Its reward pairs the $j$th heaviest selected edge at each center with $a_{t,j}$. Fix an order for ties. Temporarily forgetting supplies allows many occurrences of one type.
\Needspace{5\baselineskip}\begin{lemma}\label{st:port}
The best certificate earns $K$. Local states on a forest of maximum degree three encode all certificates, subject only to the $T$ supply bounds.
\end{lemma}

\begin{figure}[htbp]\centering
\begin{tikzpicture}[font=\small,>=Stealth]

\foreach \x/\p/\t/\b in {0/0/1/9,3/1/1/7,6/1/2/4,9/2/2/1}{
\node[draw=blueink,rounded corners=2pt,minimum width=1.55cm] (p\x) at (\x,0){$\p\to\t$};
\ifnum\p=\t\draw[cut](p\x.north)--++(0,.82)node[above]{$\b$};\else\draw[keep](p\x.north)--++(0,.82)node[above]{$\b$};\fi}
\foreach \i/\j in {0/3,3/6,6/9}\draw[link](p\i.east)--(p\j.west);
\draw[link](p9.east)--++(1,0) node[right]{$t$};
\end{tikzpicture}
\caption{The four ports of one center in descending edge order. Selected edges of weights $9$ and $4$ use slots one and two. Skipping weight $7$ leaves the count unchanged. Only the terminal port emits the type.}\label{fig:ports}\end{figure}
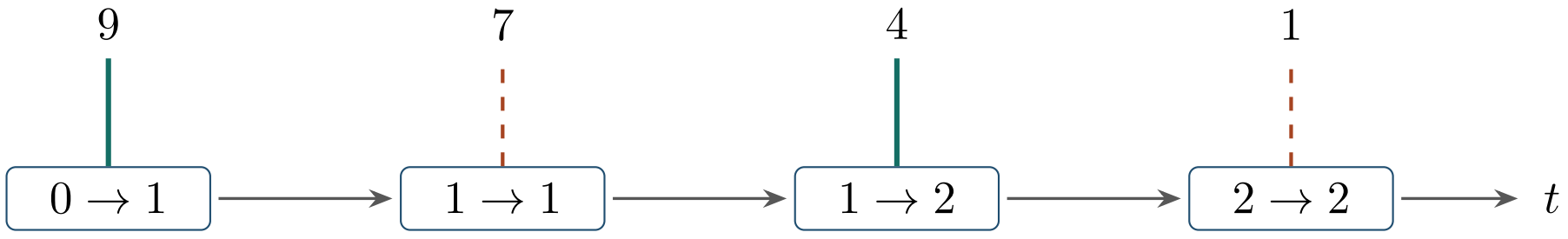

\begin{proof}
Under a bijection, retain just the positive products. The edges of each contributing component still form a star. Distinct components have disjoint images. Replacing the used source edges by the heaviest ones and then sorting both lists can only increase the sum. Indeed swapping an inversion gains $(a-a')(b-b')\ge0$ for $a\ge a'$ and $b\ge b'$. Conversely, assign distinct actual copies within each profile and map their chosen leaves in order. Extend the resulting injection arbitrarily. Every extra product is nonnegative. These two operations prove equality.

For each nonisolated target vertex $v$ replace $v$ by a path with one vertex, called a port, for each incident edge in decreasing order of weight. Connect the two ports for each original edge by a link. Contracting the paths recovers the forest, and the new graph is a forest of maximum degree three on at most $2n$ vertices. Figure~\ref{fig:ports} illustrates the following states.

Use one role along a path, either unused, leaf, or center of type $t$. A port records whether its link is selected and its count before and after this decision. Start at zero, increment by the selection bit, and identify each outgoing count with the next incoming count. An unused path ends at zero, a leaf at one and a center at a number in $[1,d_t]$. Across a link both decisions agree, and a selected link has exactly one center and one leaf. A selected center port with outgoing count $j$ earns $a_{t,j}b_e$. Only its path's last port charges one unit of type $t$. Thus every assignment gives precisely the stated objects, and conversely listing the selected links realizes every certificate. The checks are unary or between adjacent ports. The state domains have polynomial size.
\end{proof}

\subsection{A single transition for each completed center}
A tree computation usually combines several child entries. We need a scan in which each transition has one predecessor and emits at most one star. Cutting by depth bounds the number of unfinished paths in such a scan.

Put $\eta=\eps/16$ and $h=\lceil1/\eta\rceil$. Root each tree, give an edge the depth of its child, and delete all edges in one residue class modulo $h$. Try all $h$ choices. Each remaining tree has height less than $h$. Let $Q=\max_e a_e\max_f b_f$, taking empty maxima to be zero. If $Q=0$ any bijection is optimal. Otherwise $Q\le K$ by matching the two maximizing edges. Put $\kappa=\eta Q/n$. At a selected port of rank $j$ on edge $e$ use the integer profit
\[
 w(t,j,e)=\left\lfloor a_{t,j} b_e/\kappa\right\rfloor .
\]
Retain the ordering already fixed. We make no exchange claim about the floors.
\Needspace{5\baselineskip}\begin{lemma}\label{st:unary}
With supplies removed, each trial admits an exact unary packing program of size $(n/\eta)^{O(h)}$ for integer star labels. In some trial the best supply-feasible labels have total profit at least $(1-2\eta)K/\kappa$.
\end{lemma}

\begin{proof}
The deleted edges partition the contributions of an optimal certificate across the $h$ trials. Some trial loses at most $K/h$. Removing edges leaves each surviving star connected. Pair its remaining leaves anew in sorted order. This cannot reduce their rational reward. Flooring costs less than $n\kappa$ in total. A single star has rounded sum at most $P=\lceil n^2/\eta\rceil$.

Create an item $(v,t,p)$ for each possible center, type and integer $1\le p\le P$. A set is feasible if disjoint target stars realize exactly these labels with their indicated integer totals, ignoring supplies. Deleting whole stars proves downward closure. Zero-profit stars can always be omitted. To realize an item, augment the center counters of Lemma~\stref{port} with an accumulated integer score, initially zero, updated by the local integer profit, and passed along the path. Require a positive final score. The terminal port emits the item. Its reward in the base problem is an \emph{arbitrary} supplied item profit $q(v,t,p)$, independent of the increments used to define $p$.

Scan each vertex path in its prescribed order. On reaching a link to a child, hold the current port and scan the child's entire path recursively, checking the parent link when its position is reached. A link going to the parent causes no recursive call. Keep the predecessor on a path only until the next port is introduced. Thus at most one port per suspended path and two on the current path are needed. Process components successively. Each introduction guesses a state, checks constraints to already present neighbors and emits at most one item. Forget a port when its last incident constraint has been checked. Each link and each consecutive pair is tested while both ends are present.

At each step store for each assignment on the retained ports the best sum of $q$ so far. Initialize and finish with the empty assignment. Every transition has one predecessor. No item can occur twice because its terminal port is introduced once. Feasibility of a transition is independent of $q$. An accepting path and a realizing assignment determine each other up to discarded information recovered by backtracking. There are $O(n)$ steps and $(n/\eta)^{O(h)}$ states and choices per step. This proves the required exact optimization property for every $q$.
\end{proof}

\begin{figure}[htbp]\centering
\begin{tikzpicture}[font=\small,>=Stealth]

\foreach \i in {0,...,8}{\node[pt,label=above:\i](a\i) at (1.23*\i,0){};}
\foreach \i/\j in {0/1,1/2,3/4,4/5,6/7,7/8}\draw[keep](a\i)--(a\j);
\foreach \i/\j in {2/3,5/6}\draw[cut](a\i)--(a\j);
\end{tikzpicture}
\caption{One depth shift on a path, with $h=3$. Cutting the edges at depths $3$ and $6$ leaves paths of height at most two. Each contribution is cut in exactly one of the three trials.}\label{fig:shift}\end{figure}
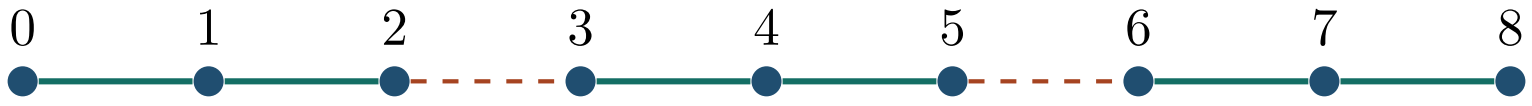

\subsubsection{Keeping the best stars under each supply bound}
Armbruster et al.~\cite[Theorem 1.2]{agtw} give a randomized approximation for unary packing programs with disjoint cardinality constraints. We give a direct deterministic argument for this program. It uses probabilistic counters in a recurrence. The important point is that the choices later in a path may depend on earlier counter outcomes. To control the profit lost on trimming, we bound the discrepancy separately at each profit threshold.

\begin{proof}[Proof of Theorem~\stref{supply}]
Fix a trial of Lemma~\stref{unary}. View its scan as a layered acyclic graph. A complete path specifies disjoint stars, ignoring supplies. Each transition emits at most one star and its integer profit $w\in[1,P]$. We may ignore an emission while continuing on the same path. At the end we delete ignored stars and excess stars in their entirety. This preserves every other star, including its ranks. Let $Z$ be the best total integer profit of a certificate obeying all supplies in this trial.

\smallskip\noindent\emph{A recurrence with small counters.}
Put $b=\lceil\eta^{-3}\rceil$. Give each type $t$ with $s_t\le b$ its exact counter, initially $s_t$. A larger type starts with $b$ tokens and has debit probability
\[
 \pi_t=(1-\eta)b/s_t.
\]
The program may credit an emission only with a positive counter. A credit earns $w$ and removes one token, always for a small type and with probability $\pi_t$ for a large one. Use a fresh independent trial for each probabilistic debit. Ignoring an emission consumes nothing.

Let $V$ be the maximum expected future credit from a scan state and its counters. Delete states unable to reach the end in the original graph. This suffices because all emissions may be ignored. Set terminal values to zero. At every other state maximize over continuations, including the option of ignoring. A credit of large type $t$ gives
\[
 w+(1-\pi_t)V_0+\pi_t V_1,
\]
where $V_j$ is the next value after a debit of $j$. Use $w+V_1$ for a small type. The recurrence allows a different continuation after each outcome.

Follow a fixed path realizing $Z$, attempting to credit each of its stars while possible. For a large type expose $s_t$ independent coins in advance, padding unused attempts. Failure to credit any given star of this type requires at least $b$ successes in this list. Its success count has mean $(1-\eta)b$ and variance at most $b$. Chebyshev's inequality bounds that probability by $1/(\eta^2 b)\le\eta$. Small types lose nothing. Summing the loss for each individual star, with its own weight, gives $V_{\rm start}\ge(1-\eta)Z$.

\smallskip\noindent\emph{Charging discarded profit.}
For each large type $t$ and integer $i\in[1,P]$, let $X_{ti}$ count credits of profit at least $i$ so far, and let $Y_{ti}$ count their actual debits. Write
\[
 \Phi=\sum_{t:s_t>b}\sum_{i=1}^P
 \frac{(\pi_t X_{ti}-Y_{ti})^2}{4\eta b\pi_t}.
\]
On a completed path keep the $s_t$ highest credited profits of each type, or all of them if fewer. At level $i$ this retains exactly $\min(X_{ti},s_t)$ units. For a single large type and level, suppress subscripts. We have
\[
 \min(X,s)\ \ge\ (1-3\eta)X-
 \frac{(\pi X-Y)^2}{4\eta b\pi}.
\]
Indeed, for $X\le(1+3\eta)s$ the first term alone suffices. Otherwise put $u=X-(1+3\eta)s>0$. Since $Y\le b$ and $(1-\eta)(1+3\eta)\ge1+\eta$, we have $\pi X-Y\ge\eta b+\pi u$. Squaring gives a penalty of at least $u$, and $(1-3\eta)X-u\le s$. Summing over levels and types, with no excess for small types, gives retained profit at least $(1-3\eta)A-\Phi$, where $A$ is the total credited profit.

\smallskip\noindent\emph{Choosing the debits.}
Maintain
\[
 (1-3\eta)A+(1-4\eta)V-\Phi .
\]
Choose a maximizing transition of the recurrence. Conditional on the entire history, a credit of large type $t$ adds $\pi_t-J$ to each affected discrepancy, where $J$ is the debit bit. This increment has mean zero and second moment $\pi_t(1-\pi_t)$. Hence the expected increase of $\Phi$ is $w(1-\pi_t)/(4\eta b)\le\eta w$. The same bit acts on all $w$ levels. Linearity suffices. The expected decrease of $V$ is $w$, so the displayed quantity does not decrease in expectation. Small types and ignored emissions satisfy the same bound directly. Compute both successor quantities and choose a supported outcome with the larger one. The threshold counts are needed only on this one path and never index the recurrence.

At the end $V=0$. Trimming therefore gives at least $(1-4\eta)V_{\rm start}$ in integer profit. Restore actual copies, pair the leaves in rank order and complete the injection. Evaluate all trials on the original weights. By Lemma~\stref{unary} the best bijection earns at least
\[
 (1-4\eta)(1-\eta)(1-2\eta)K\ \ge\ (1-\eps)K .
\]
There are at most $(b+1)^T$ counter vectors per scan state. For a layer with $l$ steps left, the denominator of each value divides the $l$th power of the product of the debit denominators, by induction in the recurrence. Values are at most $nP$. Thus arithmetic has polynomial bit length. Maintaining the $TP$ threshold counts and comparing the two rational potentials incurs only polynomial overhead. Together with Lemma~\stref{unary} this proves the running time.
\end{proof}

\subsection{Which source weights allow a polynomial scheme?}
The dependence on the number of profiles pays off if rounding leaves only logarithmically many. We first round lengths, then show how to round magnitudes without paying for the ratio of the largest weight to the smallest.
\Needspace{5\baselineskip}\begingroup\begin{theorem}\label{st:types}
A deterministic PTAS exists for a fixed number of monochromatic weights or proportional families. For a fixed mixed alphabet of size $c$ the time is $\exp(O_{c,\eps}((\log(n+2))^c))\poly(L)$.
\end{theorem}\endgroup

\begin{proof}
Put $\delta=\eps/6$. Use a grid with initial values $0,1$ and next value $g+\max\{1,\lfloor\delta g\rfloor\}$ after each positive $g$. The predecessor of an integer $d$ retains at least $(1-\delta)d$. Unit steps lose nothing, and every larger step has ratio at most $1+\delta$. After $2/\delta$ the ratio is at least $1+\delta/2$. Thus up to $n$ there are $O(\delta^{-1}\log(n+2))$ grid points.

Round down each multiplicity of each source weight in each star. If an optimum uses more copies of a weight than remain, keep the best contributions of that weight up to the new limit. Their sum is at least $1-\delta$ times the old sum for this weight by averaging. Sorting again can only help. There are $O(c\delta^{-1}\log(n+2))$ possible nonempty monochromatic profiles for $c$ weights. With mixtures there are at most $O(\delta^{-1}\log(n+2))^c$. Applying Theorem~\stref{supply} with error $\delta$ gives the stated bounds. The retained edges can be assigned to real leaves of each source star.

For proportional families divide each list by its largest entry and group equal resulting vectors. Write $S$ for the largest source entry, assuming both forests have positive edges. Delete entire stars of scale below $\delta S/n$. Their total contribution is at most $\delta S\max_e b_e\le\delta K$. Round remaining scales down to the next $S/(1+\delta)^j$, $j\ge0$. Each product retains at least $1/(1+\delta)$. The number of profiles for $r$ families is $O(r\delta^{-1}\log(n/\delta))$. Exact rational divisions suffice, with polynomial bit length for fixed $\delta$. Solve as above and restore the larger original scales. The three losses together are at most $3\delta K$.
\end{proof}
There is a consequence for forests with no degree or diameter restriction.
\Needspace{5\baselineskip}\begin{corollary}\label{st:parity}
For one unweighted forest against any nonnegatively weighted forest there is a deterministic polynomial-time $(2+\eps)$-approximation for every fixed $\eps>0$.
\end{corollary}

\begin{proof}
Root each tree of the unweighted forest. Edges with parent at even depth form a star forest, as do those with parent at odd depth. Some parity contributes at least $K/2$ to a fixed optimum. Apply Theorem~\stref{types} to both, with accuracy $\eps/(2+\eps)$, and retain the better bijection evaluated on the full instance. Already the profitable parity gives the desired bound, since all other terms are nonnegative.
\end{proof}

\subsection{A small core and separate stars}
We next retain exact counts of the copies used. This also allows some source vertices to have arbitrary neighbors. A pseudoforest has at most one cycle per component. A source with a specified core of size $b$ may have arbitrary edges inside the core, but every other vertex is isolated or a leaf adjacent to the core. We also allow separate ordinary stars of $T$ profiles disjoint from this part.
\Needspace{5\baselineskip}\begin{theorem}\label{st:exact}
Against a pseudoforest the core and stars model is solvable exactly in $2^{O(b)}\prod_t(s_t+1)^{O(1)}\poly(n,L)$ time. For two forests the bound is $2^{O(\mu)}\poly(n,L)$ for the smaller matching number $\mu$.
\end{theorem}

\begin{proof}
Use the paths of Lemma~\stref{port}. In addition to ordinary roles, allow a target vertex to represent a named core vertex $i$ or a private leaf of $i$. Keep these roles constant along the path. A named center counts only its selected private leaves, with capacity the number available at $i$, allowing zero. A private leaf accepts exactly one selected link to its owner. Score such links in sorted order as before. When two named centers meet on a link, earn the corresponding core product once, at the endpoint of smaller name, if their names are adjacent in the source. The port can guess the opposite name and check it at that link. These links do not use private ranks. Forbid all other selected combinations between the two parts.

Every last named port emits its name, and every last ordinary center port emits its type. Record a subset of names already emitted and the $T$ ordinary counts. On a rooted port tree, condition on a port state. Combine compatible child entries by disjoint union of name sets and addition of counts, rejecting excesses. Add the local emissions and reward, keeping the maximum reward for each resulting entry. Initialization at a leaf uses just the local choices. At the root maximize over all allowed entries. Merge components by the same rule. For a unicyclic component fix a cycle port state and delete that port, checking its incident constraints as unary restrictions on the remaining neighbors. Add its emissions and reward once and maximize over all fixed states for this component before merging. Isolated target vertices may be left unused. The number of local states is polynomial. A binary merge has at most $3^b$ disjoint pairs of masks and $\prod_t(s_t+1)^2$ pairs of count vectors. Store predecessors to recover all choices.

A bijection gives such an assignment by keeping its useful links and sorting the private leaves at each center. Conversely the mask prevents repeated use of a name and the counters ensure that private leaves and ordinary copies are available. Unassigned vertices are paired arbitrarily. Both comparisons use nonnegativity. This proves exactness.

To see the matching-number consequence, take the forest with smaller maximum matching number $\mu$. A minimum vertex cover has size $\mu$ by bipartiteness. Outside the cover, $j$ vertices of degree at least two would give at least $2j$ edges on $\mu+j$ vertices. If $\mu>0$, acyclicity implies $j\le\mu-1$. Add these vertices to the cover and apply the algorithm with $T=0$. For $\mu=0$ the value is zero.
\end{proof}

The same algorithm can restrict a certificate to at most $k$ contributing source stars. Color the source identities with $k$ colors and use one mask bit per color in place of the individual name bits. At a center guess its actual identity, score its list by rank, and emit its color once. A repeated identity necessarily repeats a color. The deterministic perfect hash families of color coding~\cite{ayz,nss}, of size $2^{O(k)}\poly(n)$, include a coloring injective on each possible set of at most $k$ identities. Taking the best solution therefore gives the exact best such certificate within the same bound times $\poly(L)$. Completion may incidentally match additional edges.

For large supplies we can reduce the table size by rounding counts upwards. This direction of rounding guarantees feasibility. To limit accumulated error, we first balance the computation.
\Needspace{5\baselineskip}\begin{theorem}\label{st:balanced}
The core and stars model against a pseudoforest admits a deterministic $(1-\eps)$-approximation in $f(b,T,1/\eps)\poly(n,L)$ time.
\end{theorem}

\begin{proof}
After conditioning on a cycle port when necessary, work in the subcubic forest of ports. In a connected region with at most two external neighbors choose a centroid $y$. If the two neighbors attach at $a,b$, also take the median $z$ of $a,b,y$, the common point of the three pairwise paths. Delete these one or two separator vertices. Every remaining component has size at most half and at most two external neighbors. Indeed $z$ separates the attachments, and any component meeting both distinct separators lies between them and contains neither attachment. There are at most six children. Enumerate the separator states given the external states. Check incident constraints when both end states are known and count a port's emissions and reward exactly when it is removed. The tables of Theorem~\stref{exact} then combine with a constant number of children. Merge trees by a balanced binary computation. Its total height $H$ is $O(\log(n+2))$ including the cycle choices.

Set $\theta=\eps/(10H)$, taking $H\ge1$. For every ordinary type use the integer grid above with parameter $\theta$. At each node add the local counts and rounded child counts, and round upwards to the next grid point, keeping an exact grid point unchanged. Reject a value above $s_t$. Keep the exact best reward and exact exceptional mask for each entry. A rounded count dominates its true count. At height $j$ it is at most $(1+\theta)^j$ times that count by induction, since every nontrivial upward step multiplies by at most $1+\theta$.

For $s_t\le1/\theta$ counts are exact. For each larger supply retain in an optimum only the heaviest $\lfloor s_t/(1+\theta)^H\rfloor$ ordinary stars of this type, or all if fewer are used. Averaging bounds the loss fraction by $1-(1+\theta)^{-H}+1/s_t\le H\theta+\theta$. No exceptional contribution is deleted. Root counts for this comparison fit after rounding, so all its intermediate counts fit by monotonicity. The table optimum is at least its reward. Backtracking gives a feasible solution with the claimed accuracy.

There are $O(\eps^{-1}\log^2(n+2))$ grid values per type. The time is
\[
 2^{O(b)}(C\eps^{-1}\log^2(n+2))^{O(T)}\poly(n,L)
\]
for an absolute $C$. The logarithmic power is absorbed into a function of $T$ times $n+2$ using $x^p e^{-x}\le(p/e)^p$. This is an EPTAS for fixed $b,T$. Applying the multiplicity rounding above first gives a deterministic quasi-polynomial alternative for a fixed mixed alphabet.
\end{proof}

\FloatBarrier
\section{Approximating a vector of scores}\label{vectors}
Suppose a packing produces components of several types. After packing each host separately, we may use only the smaller number of copies of each type. An optimal score in one host alone can therefore be misleading. We shall keep a short list of feasible vectors. Each attainable vector must have a representative in the list, with error measured across all types together.

\subsection{Sampling a path without storing its history}
Let $n$ denote the instance scale. In the next three statements, graphs have polynomial size, the dimension is $1\le d\le C\log(n+2)$ for a fixed constant $C$, and labels belong to $\ZZ_{\ge0}^{d}$ with polynomially bounded mass. The mass of $z$ is $\|z\|_1$. All accuracies in $(0,1]$ are fixed rational numbers. We measure error against each particular comparison.

\begin{lemma}[Path lists]\label{p}
Given a directed acyclic graph with a source and sink, one can deterministically list polynomially many source--sink paths in polynomial time so that each attainable sum $z$ is within $\alpha\|z\|_1$ of a listed sum in $\el$.
\end{lemma}
\begin{proof}
Subdivide each arc into unit emissions, retaining zero arcs. Guess the total $m$ and include the counter of past emissions in the state. Discard states that cannot finish with mass $m$. All totals are polynomially bounded. Put
\[
 b=\lceil4/\alpha\rceil,\qquad R=db^2.
\]
For $m\le R$ track histograms exactly. A mass-zero path, when available, is therefore included. For $m>R$ put $p=R/m$. Enumerate all integral nonnegative $u$ of mass at most $R$. Fix an attainable $z$ for the analysis. The guess $u=\lfloor pz\rfloor$ satisfies $\|pz-u\|_1\le d$ and $\|pz-u\|_2^2\le d$.

\textit{A squared-error recurrence.} After an arc is chosen, sample its unit, if any, with probability $p$, independently. Track just the sample histogram $Y$ in addition to the graph state. At the sink charge $\|Y-u\|_2^2$. On first exceeding $2R$ samples stop and charge $R^2/d$. Work backwards. The value $V$ is the minimum over allowed arcs of the expected value of the successor. For an arc emitting $e_j$ to state $v$ the candidate is
\[
 (1-p)V(v,Y)+pV(v,Y+e_j),
\]
where the second term uses the stopping charge on overflow. A zero arc simply copies the next value. Future choices may depend on past samples.

Compare with a fixed path of sum $z$. On an overflow sample sequence the final unrestricted histogram has $\el$ distance at least $R$ from $u$, so its squared Euclidean error is at least $R^2/d$. Stopping therefore cannot hurt this upper bound. On the unrestricted path the sum of coordinate variances is $mp(1-p)$. Consequently
\[
 V_{\rm start}\le mp(1-p)+\|pz-u\|_2^2\le R+d .
\]

\textit{Deterministic recovery.} During one traversal keep the true histogram $X$ after $i$ units and use the potential
\[
 V+\|Y-pX\|_2^2+(m-i)p(1-p).
\]
Take a minimizing arc. The expected increase of the squared discrepancy is $p(1-p)$ per unit, conditional on the entire history. The last term pays exactly that amount. At a zero arc neither changes. Choose a supported successor of no larger potential, retaining the proposed histogram also when testing an overflow outcome.
The initial potential is at most $2R+d<R^2/d$, so the chosen path never overflows. At its sink the sum of the two squared errors is at most $2R+d$. By Cauchy--Schwarz,
\[
 \|X-z\|_1\le\frac{\sqrt{2d(2R+d)}+d}{p}
 =m\left(\frac{\sqrt{4+2/b^2}}b+\frac1{b^2}\right)<\alpha m .
\]
Only recovery uses $X$. Both the histogram state count and the guess count are bounded by $\binom{2R+d}{d}=2^{O_\alpha(d)}$. Each terminal cost has denominator dividing $d$. A common denominator $dm^m$ suffices for all stored expectations because every path has at most $m$ trials. The powers and all potential comparisons have polynomial bit length. During enumeration abandon a guess if its recovery overflows. This cannot happen for the good guess associated with any attainable $z$. Record only traversals that reach the sink.
\end{proof}

\subsection{Rounding a matching of light edges}
\begin{figure}[!htbp]\centering
\begin{tikzpicture}[scale=.88]
\foreach \x/\tag in {0/{half on every edge},5.35/{one perfect choice},10.7/{a partial choice}}{
 \begin{scope}[shift={(\x,0)}]
 \foreach \i in {0,...,7}{\coordinate (n\i) at ({45*\i+22.5}:1.02);}
 \foreach \i in {0,...,7}{
 \pgfmathtruncatemacro{\j}{mod(\i+1,8)}
 \draw[gray!55,thin] (n\i)--(n\j);
 \pgfmathtruncatemacro{\on}{(\x==0)||((\x<10)&&mod(\i,2)==0)||((\x>10)&&((\i==0)||(\i==3)||(\i==5)))}
 \ifnum\on=1
 \ifodd\i \draw[brick,very thick,densely dashed] (n\i)--(n\j);
 \else \draw[teal,very thick] (n\i)--(n\j);\fi\fi}
 \foreach \i in {0,...,7}{\node[v] at (n\i){};}
 \node[below,font=\footnotesize\sffamily] at (0,-1.09){\tag};
 \end{scope}}
\end{tikzpicture}

\caption{Two label types alternate around the cycle. Their fractional sum is $(2,2)$. The perfect sum shown is $(4,0)$. Allowing two exposed vertices gives $(1,2)$.}\label{fig:alternate}
\end{figure}
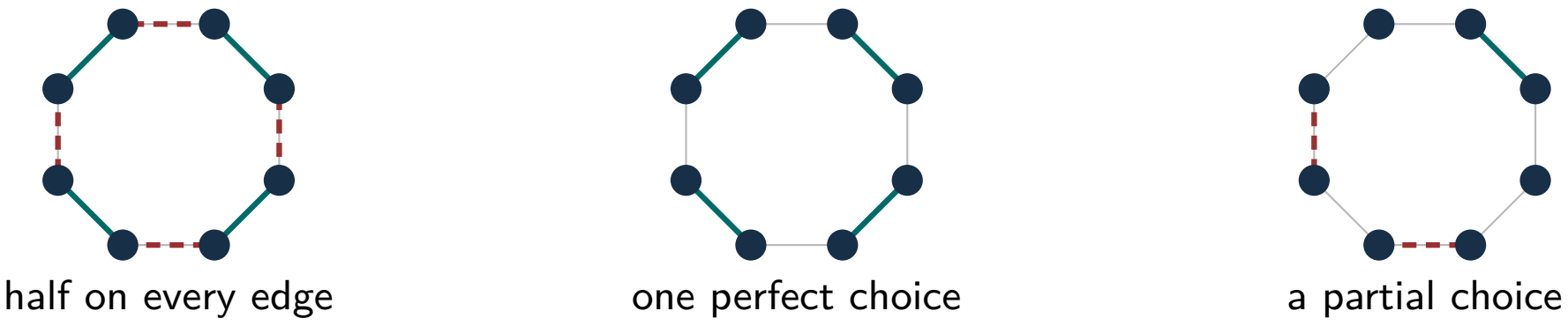

Figure~\ref{fig:alternate} illustrates a limitation of exact coverage. A perfect matching is a convenient way to express fractional constraints. Requiring the final matching to remain perfect would be a different problem. On an even cycle with alternate dashed and solid edges the only perfect matchings are monochromatic. The point with all edge values $1/2$ has equal red and blue counts. Its distance to either perfect sum is its entire mass.

\begin{lemma}[Light-edge rounding]\label{l}
Let $x$ be a rational fractional perfect matching of a bipartite multigraph. Let $w=\sum_e x_e v_e$, where $\|w\|_1\le m$ and each $\|v_e\|_1\le L$. For each fixed positive integer $J$ one can deterministically construct in polynomial time a partial matching with vector $y$ satisfying
\[
 \|y-w\|_1\le 3dL+2m/J+\sqrt{dJLm}.
\]
\end{lemma}
The proof first compresses the support while keeping every coordinate exact. It charges the deletions to fractional mass. The last term measures the deviation on the surviving paths.
\begin{proof}[Proof of Lemma~\ref{l}]
Let $A$ be the unsigned vertex--edge incidence matrix and $B$ the matrix with columns $v_e$. Restrict both to the positive support. Whenever a nonzero $h$ satisfies $Ah=Bh=0$, clear its denominators. Since $Ah=0$ it has both signs. Make the update
\[
 x\ \longleftarrow\ x+\lambda h,\qquad
 \lambda=\min_{h_e<0}x_e/(-h_e).
\]
Every entry stays nonnegative, all degree sums stay one, $Bx=w$ is unchanged, and at least one positive edge disappears. There are at most as many pivots as edges. A column basis and a dependent column give a relation by rational elimination. Clearing by a nonsingular minor of the basis gives integer coefficients bounded by minors of the original stacked matrix. These have polynomial bit length by Hadamard's bound. From a common denominator $D$ the next step needs at most $D|h_e|$ for a minimizing edge. Thus the denominator bit lengths grow only additively.

\textit{How much must be deleted?} Keep all unit edges and remove their ends. Every vertex remaining in the positive support has degree at least two. Write $v,e,c$ for its numbers of vertices, edges and components. Signing one bipartition turns the incidence matrix into an oriented one of rank $v-c$, by a spanning forest. The remaining columns are independent in the stacked matrix since removed rows are zero on them. Hence $e-v+c\le d$. Since
\[
 \sum_u(\deg(u)-2)=2(e-v)\le2d,
\]
at most $2d$ vertices have degree at least three. Delete them, then delete one vertex of each remaining cycle. There are at most $d$ such cycles, including parallel pairs, by the cycle rank bound. The fractional mass deleted at each vertex is at most $L$ since its original incident fractions sum to one.

Number the vertices along each path and delete a residue class modulo $J$ minimizing the sum of incident fractional masses. The classes together count each edge twice, so this costs at most $2m/J$ over all paths. The remaining paths have fewer than $J$ edges. Ignore isolated vertices. Every internal vertex still has its two original support edges, so successive fractions alternate $\lambda,1-\lambda$.

\textit{Deterministic choices.} On each path choose the odd edges with probability equal to the first fraction and the even edges otherwise, independently between paths. On a single edge the second alternative is empty. The contribution $Z_i$ of path $i$ has mass at most $JL$ and its mean is the surviving fractional contribution. For $D_i=Z_i-\mathbb E Z_i$,
\[
 \mathbb E\Big\|\sum_i D_i\Big\|_2^2
 =\sum_i\mathbb E\|D_i\|_2^2
 \le\sum_i\mathbb E\|Z_i\|_1^2\le JL\sum_i\mathbb E\|Z_i\|_1\le JLm .
\]
Fix one path at a time by minimizing the squared length of the accumulated deviations. The unfixed paths add the same sum of variances to either choice. This implements conditional expectation by rational comparisons. Convert to $\el$ by $\sqrt d$, restore the unit edges and add both deletion costs.
\end{proof}

\subsection{One list for every matching}
The algorithm has no access to the comparison matching. Each time the proof singles out a favorable choice, the construction tries every choice of that kind.

\begin{theorem}[Vector approximation for matchings]\label{m}
For bipartite multigraphs with the labels and bounds of Section~\ref{vectors}, a deterministic polynomial-time algorithm lists polynomially many partial matchings. For every matching of sum $z$ the list contains a matching of sum $x$ satisfying $\|x-z\|_1\le\alpha\|z\|_1$.
\end{theorem}
\begin{proof}
Include the empty matching. Try all positive masses $m$ up to the product of the number of edges and the maximum label mass. Fix a comparison of mass $m$ and put
\[
 \theta=\alpha/20,\quad J=\lceil1/\theta\rceil,\quad
 \mu=\theta^2/J,\quad L=\mu m/d,\quad k=\lceil2d/\mu\rceil.
\]
An edge is heavy when its label mass exceeds $L$, and light otherwise. The endpoints $S$ of the heavy comparison edges number at most $k$.

\textit{Separate the two parts.} Let $R=2^\ell$ be the smallest power of two at least $2k/\theta$. Give the $N$ vertices distinct binary columns of length $b=\lceil\log_2(N+1)\rceil$. Enumerate all binary $\ell$-by-$b$ Toeplitz matrices $T$ and color $v$ by $Tv$ over $\mathbb F_2$. There are $2^{b+\ell-1}=O(NR)$ matrices. For a nonzero difference $a$, let $j$ be its first nonzero position. In row $i$ of $Ta$ the diagonal bit indexed by $i-j$ is fresh, since all other contributing indices are smaller. Thus $Ta$ is uniform. Distinct vertices collide with probability $1/R$.

For each matrix enumerate all subsets of colors as the black set. Consider the subset of colors on $S$. Drop a heavy comparison edge if either endpoint collides with another member of $S$. Drop a light comparison edge if either end is black. The light endpoints lie outside $S$ by the matching property. Each edge is lost with probability at most $2k/R\le\theta$. Some matrix therefore loses at most $\theta m$ in total mass. Every retained heavy endpoint has a distinct black color. The retained light edges lie entirely on white vertices. Even when a heavy edge is discarded, all light edges lost to its colors have already been charged.

\textit{List the heavy matchings.} Use the set of used black colors as a state. Start empty. Add any heavy edge whose two colors are black, distinct and unused, marking both colors and emitting the edge vector. Permit a zero exit to the sink at every state. Increasing cardinality gives an acyclic graph. No vertex can be reused. The retained heavy comparison occurs as a path in any order. Lemma~\ref{p} with accuracy $\theta$ gives a heavy list with error at most $\theta m$ on this comparison.

\textit{Allow partial light matchings.} Use only light edges with both endpoints white. Add to each side as many dummy vertices as real vertices on the other side, and include all bipartite edges incident with a dummy, with label zero. A partial matching extends to a perfect one by using one dummy per unmatched real vertex and pairing the equally many leftover dummies.
Let $z_L$ be the surviving light comparison vector and put $\Delta=\theta m/d$. Enumerate every $u\in\ZZ_{\ge0}^d$ of mass at most $\lfloor d/\theta\rfloor$. For each guess solve for a fractional perfect matching by rational linear programming, skipping infeasible systems. The constraints are
\[
 x_e\ge0,\qquad \sum_{e\ni v}x_e=1\ \ (\text{every vertex }v),\qquad
 w=\sum_e x_e v_e,\qquad \sum_i w_i\le m ,
\]
\[
 \Delta u_i\le w_i\le\Delta(u_i+1)\qquad (1\le i\le d).
\]
The correct box is $u=\lfloor z_L/\Delta\rfloor$, feasible by the dummy extension. Every point it returns has $\|w-z_L\|_1\le d\Delta=\theta m$. Apply Lemma~\ref{l} and discard dummy edges. Since $L=\mu m/d$, the additional cost is at most
\[
 (3\mu+2/J+\sqrt{J\mu})m\le (3\mu+3\theta)m.
\]
Take all unions of a heavy and a light output for the same matrix and black subset. Their actual endpoints are disjoint. One union has total error at most
\[
 \underbrace{\theta m}_{\text{separation}}+
 \underbrace{\theta m}_{\text{heavy list}}+
 \underbrace{\theta m}_{\text{box}}+
 \underbrace{(3\mu+3\theta)m}_{\text{light rounding}}
 \le 9\theta m<\alpha m .
\]
The feasibility program keeps all label coordinates. Bounding the total mass alone would not control the absolute error.

There are $\binom{\lfloor d/\theta\rfloor+d}{d}=2^{O_\alpha(d)}$ boxes. Both the number of color subsets and the number of heavy states are at most $2^R=2^{O_\alpha(d)}$. These are polynomial for the stated dimension. Subdivision, rational feasibility, support reduction and witness reconstruction take polynomial time. The zero-dimensional case, if allowed, needs only the empty matching.
\end{proof}

\paragraph{Which restrictions matter?}
The exponent may depend on the accuracy and the constant in the dimension bound. No accuracy-independent exponent is claimed here. A coordinate of tiny mass can disappear completely. The applications tolerate this because their objectives are Lipschitz in total absolute error. An equality constraint on the final integer vector would require a different argument.

\FloatBarrier
\section{Packing components and pairing roots}\label{packing}
A connected graph has \emph{core bound} $k$ if we can set aside at most $k$ vertices so that every remaining component has at most $k$ vertices. We call the designated vertices its core and the remaining components its pieces. Different choices of core are allowed. We can also prescribe edges to vertices outside this graph. Each such vertex has a name, and the marks at a vertex list the names to which its embedding must be adjacent. Several components may share a named neighbor.

\subsection{A common catalogue}
In a region of one host a packing consists of vertex-disjoint copies of connected components, together with their prescribed marks. Only selected edges and marks earn score. Each name has a fixed vertex outside the region. A pair of host colors on each selected edge specifies the weight class required in the respective host. In particular one color suffices in the unweighted case. A component can be a singleton supported by a mark.

Assume a common residual component admits at most $k$ ordered core vertices whose deletion leaves pieces of order at most $k$. Take $k$ and the number of names fixed. The two sides use the same descriptions. A weighted edge records the ordered pair of its host colors. Each host checks its own coordinate, and every color pair has a prescribed positive integral score at most $n^{O(1)}$. There are constantly many colors per side.

\begin{lemma}[Packing lists]\label{catalogue}
For fixed core bound, pathwidth, numbers of names and colors, and $0<\xi<1$, a common catalogue of $O(\log(n+2))$ descriptions retains at least $1-\xi$ of each packing by deletions. In a host with a given path decomposition one can list actual rounded packings in polynomial time, approximating every attainable catalogue score vector within $\xi$ times its mass in $\ell_1$.
\end{lemma}
\begin{proof}
Record the edges and marks on the core. Each remaining piece records its connected graph, marks and attachments to the core. A nonempty core requires an attachment from each piece. An empty core permits just one piece. Discard zero-score components. There are constantly many piece types, say at most $p$, each used type $i$ having a positive score $c_i$. For a component of score $w$ choose a power of two $a\le w<2a$. For each positive multiplicity $l_i$ keep
\[
 g_i=\max\{1,\lfloor\xi a/(pc_i)\rfloor\},\qquad
 l'_i=\max\{1,g_i\lfloor l_i/g_i\rfloor\}.
\]
A zero count stays zero. At least one copy of each type remains, so connectedness and the presence of the local name are preserved. Loss is zero when $g_i=1$ and at most $\xi a/p$ otherwise. For $\xi a/(pc_i)<2$ there are fewer than $4p/\xi$ possible positive $l_i$, since $l_i<2a/c_i$. Otherwise $g_i\ge\xi a/(2pc_i)$ and $l_i/g_i<4p/\xi$. Hence only constantly many rounded descriptions occur per scale and logarithmically many in all.

\textit{A path program.}
Introduce and forget one vertex at a time along a path decomposition with empty ends. At introduction skip the vertex or assign it to an unused slot of an open or new occurrence. For a piece use an open or new piece copy. Check required marks immediately. Retain the assigned core identities until occurrence closure, even after a core vertex leaves the bag. Retain piece identities until its last live vertex leaves. At that time check all slots, internal edges and required core neighbors, then increment the completed count. A missing required core neighbor cannot appear later since the forgotten endpoint has no future neighbor. On closing the occurrence check the core and final counts, and emit one description score.

Connectedness gives a contiguous union of bag intervals for a piece and for its occurrence. Each open object has a live vertex. Thus a bounded number of records suffice, each containing constantly many polynomial-range indices and counts. This is a polynomial acyclic program. Lemma~\ref{p} yields actual packings and an $\el$ approximation for each vector. Use one coordinate per description, counting copies times the description score.

To enforce disjointness, no vertex is assigned after its introduction. During a transition the program needs at most one additional record before a closing operation. The templates themselves are enumerated by trying constant-size graphs, core attachments, color choices and marks, and all permitted rounded counts at each scale, discarding disconnected descriptions. It is harmless to have two descriptions representing the same component. For a comparison one fixes the same description on its two sides.
\end{proof}

\subsection{Packing with a bounded set of prescribed vertices}
A \emph{pin} is a vertex of the common graph whose two images have been fixed. Once the pins are removed, a common edge to a pin is represented by a mark. A pin may have unbounded degree.

\begin{lemma}[Packing with pins]\label{pack}
For fixed bounds on the two pathwidths, the number of pins and the residual core bound, the best such common graph admits a deterministic relative PTAS.
\end{lemma}
\begin{proof}
Try all numbers of pins up to the bound and all ordered pairs of injective placements, respecting any specified pins. Credit every common pin--pin edge once. Remove the pins from the decompositions. In each entire remaining host, use Lemma~\ref{catalogue} with $\xi=\varepsilon/4$ and the pins as names. For each pair of list vectors $x,y$ take $\sum_i\min(x_i,y_i)$, and use a maximizing pair. The coordinates are multiples of the description scores, so one can pair the indicated numbers of actual occurrences. Matching vertices in their common descriptions gives both embeddings.

For the good pin guess let $P$ be the residual score in an optimum, including marks. Use the same rounding on both sides. The first loss is at most $\xi P$, and the two lists induce total absolute error at most $2\xi P$. The minimum of two numbers changes by at most the sum of the absolute changes. The recovered value is at least $(1-3\xi)P$ plus all fixed pin credits, as required. The case with no pins includes packing ordinary bounded-core components.
\end{proof}

\subsection{Allowing a region to supply several partners}
\begin{figure}[!htbp]\centering
\begin{tikzpicture}[x=1cm,y=1cm]
\foreach \x/\y/\n in {-5/0/5,-2.55/0/4,2.55/0/5,5/0/4}{
 \begin{scope}[shift={(\x,\y)}]
  \foreach \i in {1,...,\n}{
  \pgfmathsetmacro{\ang}{360*(\i-.5)/\n}
  \draw[seg] (0,0)--(\ang:.78) node[mid]{};
  }
  \node[v] at (0,0) {};
 \end{scope}
}
\draw[conn,dashed,shorten <=3pt,shorten >=3pt] (-5,0)--(-2.55,0) node[above,midway,font=\sffamily\scriptsize]{cut};
\node[font=\sffamily\footnotesize,text=teal] at (0,.18){redistribute};
\draw[arr] (-1.1,-.14)--(1.1,-.14);
\end{tikzpicture}

\caption{One connected region on the left can supply both components on the right. The five-leaf and four-leaf stars retain all nine of their edges.}\label{fig:split}
\end{figure}
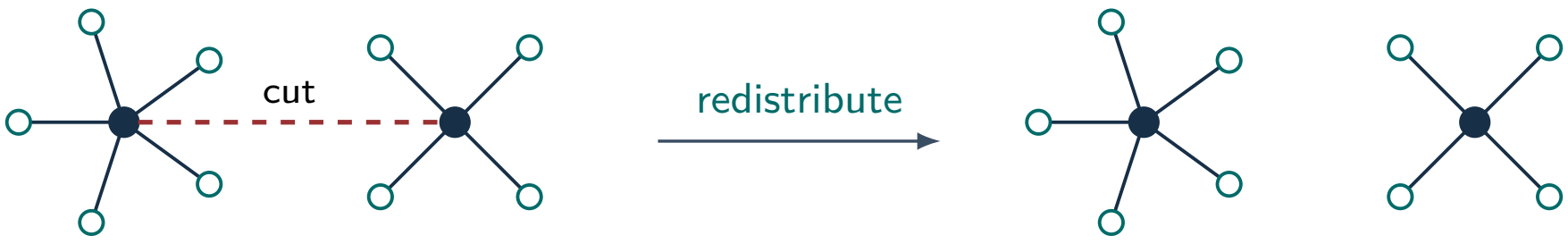

One component may need to supply several partners. Joining the centers of a five-leaf star and a four-leaf star by an edge gives a connected graph. Against the disjoint union of those stars, assigning the whole component to a single partner earns at most five. Deleting the join gives all nine.
 See Figure~\ref{fig:split}.

In each host take disjoint regions of bounded pathwidth with one root per region. Remove a fixed number of already paired vertices, called pins, first. A residual vertex can carry the names of pins to which it must be adjacent. A paired root can serve as one additional name, valid only in that pair of regions. A mark earns the score of the corresponding incident edge. A singleton may have positive score through its marks.

A representation chooses a partial matching between the roots of the two hosts. The chosen roots are removed and each such pair supplies one additional \emph{local} name in the two regions. Residual components carrying that name must be paired inside these two regions. Other components are free to match across regions, even if they have global marks. The only edges between different regions in a host considered here are through global pins.

\begin{proposition}[Assembly by root pairs]\label{assemble}
For fixed bounds as in Lemma~\ref{catalogue}, one can approximate the best represented score, including pin credits, within a factor $1-\varepsilon$ in deterministic polynomial time.
\end{proposition}
\begin{proof}
Set $\xi=\varepsilon/10$. For each region apply Lemma~\ref{catalogue} to make two lists at accuracy $\xi$. The first uses the whole region with only global names. The second omits its root and permits its local name. Split the second vector into a local subvector, consisting of descriptions using that name, and a free subvector. A description with global names alone is free.

For a possible root pair choose any two second-list entries. Take the sum of the coordinatewise minima of their local parts. Add the score of all available common root--pin edges. Call the total $g$ and carry the free subvectors $u,v$ unchanged. Every such option is a parallel edge of the bipartite graph of regions with vector $(g,u,v)$. For a first-list entry use the edge to a private dummy on the opposite side, recording only that region's free subvector. A region can also remain unused.

Apply Theorem~\ref{m} at accuracy $\xi$. Maximize over its list the score
\[
 \Phi(g,u,v)=g+\sum_i\min\{u_i,v_i\}.
\]
Each component coordinate is a multiple of the common score of a description. Match the required number of actual copies by the recorded isomorphisms. Local copies use only their designated named vertices, and free copies may go anywhere. A shared global name is the same fixed pair in every option. The matching prevents reuse of any region. Only global pin--pin edges remain to be added, once. This constructs both injections.

First include all available root--pin edges of the paired roots in the comparison. This can only help, since their endpoints are already fixed. Let $P$ exclude the fixed pin--pin credit. Round a comparison identically in its two embeddings at cost $\xi P$. The regional vectors have combined mass at most $2P$. Replacing them by list entries changes them by at most $2\xi P$ in total. Local minima are 1-Lipschitz in joint $\el$, and free parts are copied once. The ideal outer mass is at most $2P$ since root--pin edges are scored just once. The perturbed mass is at most $2(1+\xi)P$. The last list and the 1-Lipschitz function $\Phi$ lose at most $2\xi(1+\xi)P$ more. Total loss is at most
\[
 (5\xi+2\xi^2)P\le\varepsilon P .
\]
The case $P=0$ requires only the fixed credits. There are polynomially many pair options, and their dimension is logarithmic. This argument uses no coordinatewise relative guarantee.
\end{proof}

\FloatBarrier
\section{From treewidth to small cores}\label{width}
The path decompositions in Lemma~\ref{pack} are decompositions of the inputs. The core bound concerns the common subgraph that we hope to recover. We first reduce the width of each input without paying much for the loss of any particular vertex. We can then use the narrower of the original inputs to bound the structure of a common graph.

\subsection{Deleting layers in the two hosts}
We need a list of manageable subgraphs of each host. Deleting few vertices by count would be dangerous. One vertex may be incident with every edge of an optimum. Instead we bound the fraction of list entries in which \emph{each fixed vertex} is missing.

A rooted forest of height $d$, counting vertices, \emph{represents} a graph on the same vertices if the two ends of every edge are comparable in the ancestor order. Its closure contains every such pair as an edge. The least possible height is the treedepth. Restriction links each retained vertex to its nearest retained strict ancestor, when present.
For fixed height $b$, a representing forest can be found in polynomial time. For a connected graph try each vertex as root and test the remaining components recursively with height bound $b-1$. The empty graph is the only graph of height zero. Correctness follows by restricting a representation and linking each retained vertex to its nearest retained ancestor. The search takes $n^{O(b)}$ time. A preorder traversal with one bag for each root-to-current path gives a path decomposition of width at most $b-1$, since the visits to the descendants of a vertex are consecutive.

\begin{lemma}[Shared layer choices]\label{layers}
For fixed integers $b\ge1$ and $r\ge2$, a graph of treewidth at most $b$ admits a polynomial-time list of $r^b$ induced subgraphs, counting repeats. Each vertex is omitted in at most a $b/r$ fraction. Each entry comes with a representation of height at most $r^b$, and hence a path decomposition of width at most $r^b-1$.
\end{lemma}
\begin{proof}
Find a width-$b$ decomposition~\cite{bk}. We follow the chordal layering argument of \cite[Thm.~28]{ds}. Complete each bag to a clique. The completion is chordal of clique number at most $b+1$. Indeed, root the decomposition and order vertices by decreasing depth of their highest bag. Every later neighbor belongs to that bag, so later neighbors form a clique of size at most $b$. An induced cycle of length at least four is impossible at its earliest vertex.

\textit{One level.} In each connected component form breadth-first layers from a root. For a connected component of layers $i,i+1,\ldots$, its neighbors in layer $i-1$ form a clique. Otherwise join two nonadjacent neighbors by a shortest path through that component and another with interior in layers up to $i-2$, via the root. The interiors have no cross edge, giving an induced cycle. For $i=1$ the previous layer is a singleton. Moreover, the preceding-layer neighborhoods of vertices in a clique in layer $i\ge1$ are nested. Incomparable sets yield an induced four-cycle with two witnesses. Thus the clique has a common preceding neighbor and has size at most $b$. This bound also holds in layer zero.

\textit{Recursion.} Delete one residue of layers modulo $r$. Recurse on each surviving layer, sharing the next residue across all recursive calls at that level. After $b$ levels the remaining subproblems are edgeless. Over all $r^b$ tuples a vertex disappears in at most a $b/r$ fraction, by conditioning on survival up to each level.

The resulting height is at most $r^b$. To see this inductively, assemble each run of at most $r-1$ layers from the last layer upwards. The neighbors of each connected deeper component in the current layer form a clique, hence a chain in the layer representation. Attach the deeper representation below the deepest neighbor, keeping it separate if there is none. Restrict to connected components as necessary. The height increases by at most $r^{b-1}$ per layer, starting from height one for edgeless graphs.

Use the completion only to find the layers and the representations. In the output graph retain only original edges.
\end{proof}

A fixed excluded minor suffices in place of an a priori width bound. We state the reduction explicitly because the target in Section~\ref{obstructions} may be any planar graph.
\begin{lemma}\label{thin}
For a fixed proper minor-closed class and fixed $0<\gamma<1$, one can list in deterministic polynomial time induced subgraphs with representations of bounded height. Each vertex occurs in at least a $1-\gamma$ fraction of the list, counting repeats.
\end{lemma}
\begin{proof}

For a graph in the class use the vertex partition of Demaine, Hajiaghayi and Kawarabayashi~\cite[Theorem~3.1]{dhk} with $k=\lceil 2/\gamma\rceil$ parts. After omitting one part, the remaining graph has treewidth at most a common constant $b\ge1$. This is also a consequence of efficient fractional treewidth fragility~\cite[p.~4]{dl}. Use Lemma~\ref{layers} with $r=\lceil2b/\gamma\rceil$ for each of the $k$ remainders. The frequency of omission is at most $1/k+b/r\le\gamma$.
\end{proof}
\paragraph{Effect on an optimum.} Try every pair of list entries independently. An edge of a fixed optimum has two images of each endpoint, hence is lost with probability at most $4\gamma$. Some pair retains at least $(1-4\gamma)K$ edges. A preorder traversal using the root-to-current path as a bag gives a path decomposition of width at most $d-1$ for a height-$d$ representation.

\subsection{Choosing the best attachment of a piece}
Consider a common graph $F$ in which some vertices have very high degree. We shall bound the number of such vertices that a connected piece can see. After making each piece small, it suffices to keep all its internal edges and its best group of edges to one high vertex.

\begin{lemma}\label{onecore}
Fix $a\ge1$ and $0<\delta<1/4$. In a graph of treewidth at most $a$ with $M$ edges one can retain at least $(1-2\delta)M/a$ edges so that each component has a vertex whose removal leaves components of order at most a constant $s=s(a,\delta)$.
\end{lemma}
\begin{proof}
Discard isolated vertices and assume $M>0$. There are at most $2M$ vertices. For $J=\lceil8a/\delta\rceil$, consider $h=2^j$ with $0\le j<J$. The sum of all thresholds reached by a vertex is at most twice its degree. For one such $h$ the set $X$ of vertices of degree at least $h$ therefore satisfies $2ah|X|\le\delta M$. Call $X$ high and the remaining vertices low.

In a rooted width-$a$ decomposition, mark the highest bag of each high vertex. Erase all high--high edges and all low vertices in marked bags. Degeneracy bounds the former by $a|X|$. At most $a|X|$ low vertices are erased, each of degree below $h$, so these operations together cost at most $\delta M$.

The bags meeting a surviving connected low component form a connected subtree avoiding all marks. Let $t$ be its highest bag. Every high neighbor occurs somewhere in this subtree. Its own highest bag is marked and is an ancestor of that occurrence. It must lie strictly above $t$, since otherwise it would be on the path from $t$ to the occurrence. The neighbor therefore occurs in $t$. One position of $t$ is already occupied by a low vertex, so there are at most $a$ high neighbors.

Set $s=\lceil2(a+1)2^J/\delta\rceil$. Assign every surviving low vertex to one bag containing it. Process the decomposition from the leaves upwards. At a bag, add its assigned count to the remainders passed up by the children. If the sum reaches $s$, designate the bag for deletion and pass zero upwards. Otherwise pass the sum. At most $2M/s$ bags are designated since their charges are disjoint. Delete the low vertices in them, losing at most $2M(a+1)h/s\le\delta M$ edges. Each remaining region in the decomposition tree has fewer than $s$ assigned vertices. A surviving low component avoids the designated bags and hence lies within one region.

For each such piece keep all internal edges and all attachments to a high neighbor maximizing the number of attachments, if any. At least a $1/a$ fraction remains. No two high vertices are now connected. In a component without one, choose any vertex.
\end{proof}

\begin{theorem}\label{twapprox}
For fixed $1\le a\le b$ and $\varepsilon>0$ there is a deterministic $(a+\varepsilon)$-approximation on two unweighted hosts with treewidth bounds $a$ and $b$. If either host has fixed maximum degree there is a relative PTAS.
\end{theorem}
\begin{proof}
Take $\delta=\varepsilon/(8(a+\varepsilon))$ and $r=\lceil4b/\delta\rceil$. Use Lemma~\ref{layers} with the same bound $b$ on both hosts and try all pairs of entries. Four endpoint images per edge imply that some pair retains optimum $K'\ge(1-\delta)K$. Its optimal common graph still has treewidth at most $a$ by restriction. Lemma~\ref{onecore} applies to this unknown graph. Use Lemma~\ref{pack} on the two known decompositions with no pins, core size at most one, piece bound $s$, and accuracy $\delta$. The catalogue construction permits different bounds on core size and piece order. The best output has at least
\[
 (1-\delta)(1-2\delta)K'/a\ \ge\ (1-4\delta)K/a\ \ge\ K/(a+\varepsilon)
\]
edges. The exponents depend only on $a,b,\varepsilon$.

If one degree is bounded by $\Delta$, the comparison has the same degree bound. Use the bag-cut step of Lemma~\ref{onecore} directly on all its nonisolated vertices with $s=\lceil2(a+1)\max\{1,\Delta\}/\delta\rceil$. At most $2K'/s$ cuts cost at most $\delta K'$ edges. All surviving components have order at most $s$. Packing with empty cores gives at least $(1-\delta)^3K$, which suffices for $\delta\le\varepsilon/3$.
\end{proof}

In particular one forest against any fixed treewidth bound admits a relative PTAS, as one can take $a=1$. The factor $a$ is intrinsic to the preceding restriction on components. Take two identical copies of $K_{a,N}$ with $N$ arbitrarily large. Their pathwidth is at most $a$, and the identity gives $aN$ edges. In a solution with one core vertex per component, the $N$-side sends at most $N$ edges to designated cores on the $a$-side. Every noncore vertex of the latter side has at most $s-1$ neighbors in its own residual piece and at most one at the core. Thus the total is at most $N+as$. This example motivates allowing several core vertices at pathwidth two.

\FloatBarrier
\section{A minor-closed restriction on one input}\label{obstructions}
A single repeated pair of vertices can support arbitrarily many paths of length two. Hardness arises when many such pairs share a center and one can repeat that construction in disjoint components. The number of paths, the number of partners and the number of components all matter.

\begin{figure}[!htbp]\centering
\begin{tikzpicture}[scale=.9]
\foreach \x in {0,5.5,11}{
\begin{scope}[shift={(\x,0)}]
\foreach \a in {90,210,330}{
\begin{scope}[rotate=\a]
\foreach \y in {-.39,0,.39}{\draw[seg] (0,0)--(.89,\y)--(1.78,0);\node[mid] at (.89,\y){};}
\node[v] at (1.78,0){};
\end{scope}}
\node[pin] at (0,0){};
\end{scope}}
\end{tikzpicture}

\caption{$D_3$ consists of three disjoint copies of $A_3$. Each red center has three partners, each reached through three distinct white middle vertices.}\label{fig:family}
\end{figure}
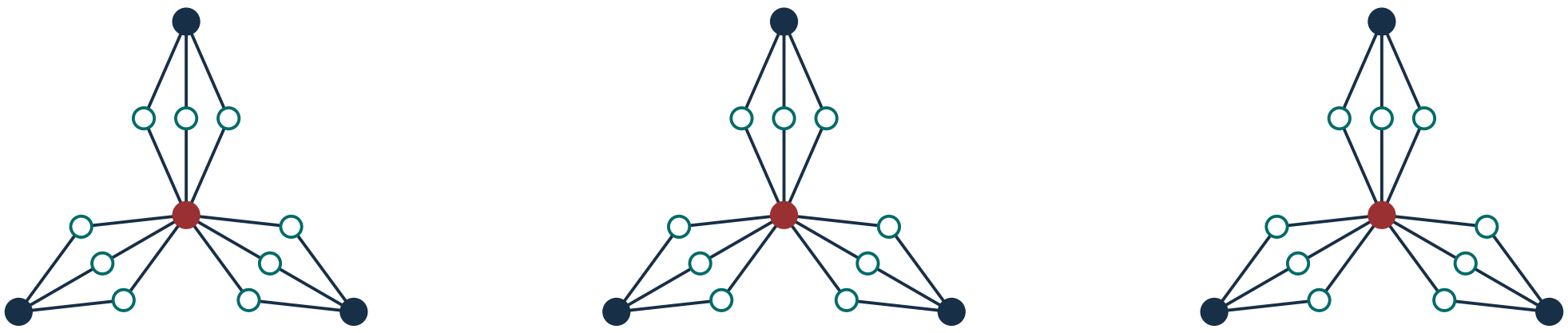

A bundle of size $s$ joins two endpoints by $s$ two-edge paths with private middle vertices. An arm is a bundle to a fresh secondary endpoint. For $t\ge2$ replace each edge of $K_{1,t}$ by a size-$t$ bundle to obtain $A_t$, and let $D_t$ be the disjoint union of $t$ copies of $A_t$. Figure~\ref{fig:family} illustrates the construction. The graph $D_t$ has pathwidth two. Keep the center in every bag of its component and visit each partner with its middle vertices one at a time. Four-cycles rule out width one.

\begin{theorem}[Minor-closed dichotomy]\label{omain}
Fix a proper minor-closed class $\cC$. For $G\in\cC$ and planar $H$, MCES admits a deterministic relative PTAS if $D_t\notin\cC$ for some $t\ge2$. If every $D_t$ belongs to $\cC$, MCES is APX-complete under PTAS-reductions, with hardness already on bipartite hosts of pathwidth two. The positive result allows $H$ in any fixed proper minor-closed class.
\end{theorem}

The same dichotomy holds against the class of all graphs of treewidth at most $b$, or pathwidth at most $b$, for any fixed $b\ge2$. It also holds for a subgraph-closed first class of pathwidth at most two, with membership given as a promise.

\paragraph{Proof strategy.}Lemma~\ref{thin} reduces both hosts to bounded treedepth. In the unknown common graph, a pair of high-degree vertices is relevant if many small connected pieces touch both vertices. Excluding $D_t$ leaves only bounded groups of relevant pairs once a few vertices are set aside. In the reverse direction, the multiplicities of paths distinguish the variables in a cut instance. A common edge can be earned by matching a middle vertex to a private leaf. Earning both edges requires matching the other endpoint as well. Counting just these second edges lets us bound the profit of an arbitrary correspondence without assuming it respects the two bipartitions.

\subsection{Bounding the cores after fixing a few vertices}\label{subsec:8.1}
A pin is a common vertex whose images in both hosts are guessed. Recall from Section~\ref{packing} that a connected graph has core bound $k$ if deleting at most $k$ vertices leaves components of order at most $k$.

\begin{lemma}[Bounded cores after pinning]\label{struct}
Fix $d,t\ge2$ and $0<\delta<1$. If $\td(F)\le d$ and $F$ contains no subdivision of $D_t$, one can retain at least $(1-\delta)|E(F)|$ edges so that after removing at most $(t-1)(t+1)$ pins each component has core bound depending only on $d,t,\delta$. If $F$ excludes every subdivision of $A_t$, no pins are needed.
\end{lemma}
\begin{proof}
Fix a height-$d$ representation of $F$. Ignore isolates and assume $M=|E(F)|>0$. Set
\[
 B=t^3+2,\quad c=\lceil8d/\delta\rceil,\quad L=2d+2d^2Bc,\quad J=\lceil8L/\delta\rceil.
\]
For thresholds $h=2^j$, $0\le j<J$, let $X_h$ contain vertices of degree at least $h$. Summing the geometric series at each vertex gives $\sum_h h|X_h|\le4M$. Choose $h$ with $Lh|X_h|\le\delta M/2$. Call $X=X_h$ high and the others low.

Delete high--high edges and low ancestors of high vertices. Each category has at most $d|X|$ objects, costing at most $2dh|X|$ edges together. In the restricted low forest process vertices upwards. When a vertex and its uncharged descendants total at least $s=ch$, delete it, charge the group and pass zero upward. There are at most $2M/s$ deletions costing at most $\delta M/4$. Incomparable subtrees have no connecting edge, so every low component now has order below $s$.

Each connected low piece has a unique shallowest vertex above all its other vertices. Every high neighbor lies above the piece, since no surviving low vertex is an ancestor of a high vertex. Thus at most $d|X|$ distinct high pairs occur together, counting by deeper endpoint. Form a graph $J_X$ on $X$ joining pairs sharing at least $B$ pieces. Delete each piece touching a nonadjacent pair. At most $Bd|X|$ pieces are removed, each with at most $ds$ internal edges and $ds$ attachments. The total loss is at most $Lh|X|+2M/c\le\delta M$.

If $J_X$ had $t$ disjoint $t$-leaf stars, greedily give each of their $t^2$ edges $t$ distinct pieces from before the last deletion, never reusing one. Each pair has at least $t^3$ choices. Paths through those pieces give a subdivision of $D_t$. Pin the vertices of a maximal disjoint family of these stars. The remaining maximum degree is at most $t-1$. Under exclusion of $A_t$ even one such star is impossible. Edges of $J_X$ are ancestor-comparable, so its remaining components have at most $\sum_{i=0}^{2^d-1}(t-1)^i$ vertices by the path bound. Each surviving low piece sees a clique of high vertices. Hence the high vertices in a residual connected component lie in one bounded group and serve as its core. Remaining pieces have order below $c2^{J-1}$.

\end{proof}

\paragraph{Variant for pathwidth two.}When $\pw(F)\le2$, excluding $D_t$ as a subgraph suffices. Indeed, at most two internally disjoint paths between $x,y$ can have length at least three. If their bag intervals are disjoint, every such path uses an internal vertex in the last bag of the earlier interval. Otherwise let their intersection be $[a,b]$. The union of the internal vertices' intervals is connected and meets both endpoint intervals, hence meets $[a,b]$. It must contain $a$ or $b$, since strictly inside the intersection no bag can hold two adjacent internal vertices. Only one slot is free at either boundary. Thus among $B$ pieces at least $t^3$ give paths of length two. The same greedy choice gives an actual $D_t$.

\subsection{Encoding identities by bundles}\label{bundles}
We separate the Boolean constraints from the graph construction. System I below proves the one-sided hardness result. System II will shorten the incidence paths for both treedepth reductions in Section~\ref{depths}. The graph of a formula has a vertex for each literal and a vertex for each clause, joined to the literals occurring in that clause.

\begin{addlemma}[Two clause systems]\label{clause-systems}
From a simple Max-Cut instance of maximum degree three with $m>0$ edges and optimum $C^*$, one can construct either row of the following table. A clause has weight one or three. Each literal occurs at most once per weight. The incidence graph has literal and clause vertices, with paths of the indicated lengths.
\[
\begin{array}{lccc}
\toprule
 \text{System}&\text{Variables }q&\text{Offset }D&\text{Path lengths}\\
\midrule
 \text{I}&8m&25m&2,6\\
 \text{II}&10m&27m&2,4\\
\bottomrule
\end{array}
\]
Each cut of size $C$ gives an assignment of satisfied weight $D+C$. Each assignment of score $S$ decodes in polynomial time to a cut with $S\le D+C$.
\end{addlemma}
\begin{proof}
Discard isolates. For each $uv$ take unit clauses $(x_u\vee x_v)$ and $(\neg x_u\vee\neg x_v)$. Make one variable per occurrence. For each vertex cycle its copies by directed implications $(\neg a\vee b)$ of weight three. In I insert one dummy between each successive pair, including the wraparound. In II use no dummies, so a degree-one vertex gives opposite implications. There are $4m$ occurrence copies. A nonconstant cycle violates at least one implication. Resetting it to zero gains at least three and loses at most three unit clauses, since only positive occurrences can lose satisfaction. After repair the unit clauses score $m+C$. The implication contribution is $24m$ in I and $12m$ before splitting in II.
In I the implication edges before clause subdivision match occurrence literals to dummy literals. Unit edges form a matching on occurrence literals. Thus paths have one or three edges before subdivision.  

In II split each of the $6m$ clauses $(a\vee b)$ of weight $w$ using a private variable $y$ into $(a\vee y),(b\vee\neg y)$ of weight $w$ each. The maximum over $y$ is $w+w\mathbf1[a\vee b]$, adding $14m$ in total. Ignore auxiliary bits before repairing, and optimize them independently in the forward construction. Each auxiliary literal occurs once. Each copy literal meets one implication and at most one unit clause. Thus each incidence path has one central copy literal with one or two branches of length two.
\end{proof}
\begin{figure}[!htbp]\centering
\begin{tikzpicture}[x=1.72cm]
\draw[seg] (0,0)--(6,0);
\foreach \a/\b in {0/dummy,2/copy,4/copy,6/dummy}{\node[v,label=below:{\scriptsize\sffamily \b}] at (\a,0){};}
\foreach \a/\b in {1/3,3/1,5/3}{\node[mid,rectangle,inner sep=2.6pt,label=above:{\scriptsize $\b$}] at (\a,0){};}
\end{tikzpicture}

\vspace{-4pt}
\caption{A long path of system I. Dots denote literals and squares denote clauses. The labels are clause weights before each incidence is replaced by a bundle.}\label{fig:clausesold}
\end{figure}
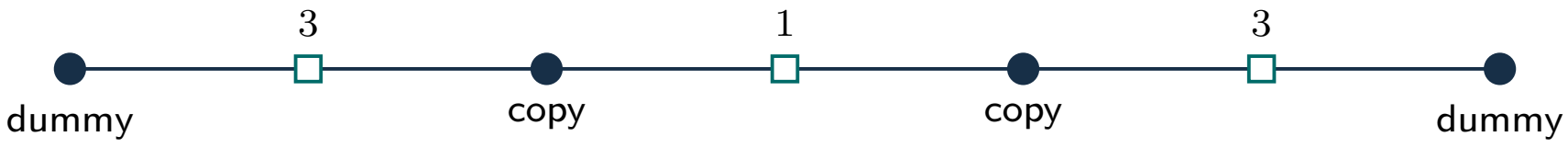

\begin{addlemma}[Separated identities]\label{separated-ids}
For $q\ge2$ one can construct in polynomial time $q$ words of square length $h=O(\log q)$ over 16 symbols with fewer than $h/2$ agreements between distinct words. Each word selects one index in each successive block of 16 positions of $[16h]$. There are lists $P_i$ of positive integers summing to $24W$ each, $W=h16^{16h}$, such that any partial one-to-one pairing between different lists has sum of pairwise minima at most $15W$.
\end{addlemma}
\begin{proof}
Take $h$ the least even square at least $2\lceil\log_2(2q)\rceil$. Each selected word forbids a fraction at most $\binom{h}{h/2}16^{-h/2}\le2^{-h}$, so greedy enumeration of $16^h$ words suffices. For each selected $j$ put $24W/(h16^j)$ copies of $16^j$ into $P_i$. Equal sizes contribute at most $12W$. For unlike pairs charge the smaller to the larger, at most $1/16$ of that entry, giving at most $48W/16$ more. All lengths and sizes are polynomial.
\end{proof}

\begin{proposition}[Bundle reduction]\label{ohard}
For each system of Lemma~\ref{clause-systems} there are bipartite hosts of pathwidth two and order $n=O(mW)$ with
\[
 K=W(52q+D+C^*),\qquad v\le W(52q+D+C-b)
\]
for every returned value $v$, where $C$ is a decoded cut size and $b$ counts incorrectly placed centers. The source is a subgraph of some $D_t$ and the target is planar. In II the treedepths are exactly three and four.
\end{proposition}
\begin{proof}
For variable $i$ make a source center $g_i$ with one arm per entry of $P_i$ and extra arms of sizes $3W,W$. In the target make two literal vertices $L_{i,0},L_{i,1}$ indexed by the value making each literal true. At each attach $P_i$ as arms and $4W$ private leaves. Replace each incidence of weight $w$ by a bundle of size $wW$ to its clause vertex. All graph edges are unweighted.

Send centers to chosen literals and match profiles exactly. Assign each satisfied clause to one true literal. Use the extra arm of the corresponding weight to match that clause bundle and its endpoint. Map unused extra middles to private leaves and complete after padding. All $28qW$ middles give one edge, and $24qW+WS$ give a second. This proves the lower bound.

Call a middle double if both edges survive. A center is correct if mapped to either of its own literals. Read the correct bits and fill the other $b$ arbitrarily. At a literal, doubles from an arm must use the bundle fixed by its secondary endpoint image. Distinct arms have distinct such images. Correct centers can supply at most $24W(q-b)$ doubles into target profiles. Each clause used by a correct center is true and has just one preimage of its clause vertex, so these clause doubles total at most $WS$. At a wrong literal, profile pairs give at most $15W$, source extras at most $4W$ and target incidences at most $4W$. A nonliteral has degree at most $6W$. Hence incorrect centers give at most $23Wb$ doubles. Adding the first-edge budget and applying Lemma~\ref{clause-systems} proves both inequalities.

Endpoints form one bipartition class, middles and leaves the other. Walk the incidence paths, inserting attachments at each literal between its incoming and outgoing links. Use bags $\{u,v,x\}$ for successive middles $x$ of bundle $uv$, and two-vertex bags for leaves. Source arms are processed in order. Vertex intervals are consecutive, and four-cycles force width two. The paths with pendant attachments are planar after replacing links by parallel subdivided edges. 

Choose $t$ at least the maximum of the number of centers, arms per center and bundle sizes to embed the source in $D_t$. The sum of sizes bounds all middle and endpoint counts by $O(mW)$. Source levels are center, secondary endpoints, middles. A four-cycle precludes height two. In II put the central copy literal first, auxiliary literals second, clauses third and incidence middles fourth. Hang each profile endpoint below its literal with middles below the endpoint, and leaves below their literals. Two disjoint profile cycles in a single target component ensure that deleting any one vertex leaves a cycle. Thus height three cannot suffice.
\end{proof}

\begin{addcorollary}[Relative and additive gaps]\label{cutgap}
Both families in Proposition~\ref{ohard} are APX-hard under PTAS-reductions. For each family some absolute $\eta_0>0$ makes a guarantee $K-\eta_0n$ NP-hard.
\end{addcorollary}
\begin{proof}
Subcubic Max-Cut is APX-hard~\cite[Theorem~4.2]{alimonti}, and $C^*\ge m/2$ by averaging cuts. Write $52q+D=Am$, where $A=441$ or $547$. Then
\[
 \frac{C^*-C}{C^*}\le\frac{K-v}{WC^*}\le(2A+1)(1-v/K).
\]
If $n\le c mW$, additive loss $\eta n$ gives cut loss at most $2c\eta$ in relative terms. Take $\eta$ sufficiently small for the fixed Max-Cut gap.
\end{proof}
\begin{proof}[Proof of Theorem~\ref{omain}]
If $D_t$ is excluded, contracting paths shows that no subdivision of $D_t$ occurs in $G$. Use Lemma~\ref{thin} on both hosts with $\gamma=\varepsilon/12$. The union bound over four endpoint images leaves a pair retaining at least $(1-\varepsilon/3)K$. Apply Lemma~\ref{struct} with $\delta=\varepsilon/3$ to an optimum in that pair for analysis. Lemma~\ref{pack} guesses the pins and recovers the bounded-core solution at accuracy $\varepsilon/3$. The best lifted solution has value at least $(1-\varepsilon/3)^3K\ge(1-\varepsilon)K$. For a subgraph-closed class of pathwidth two use the variant above and the ambient treewidth-two class for deletion.

Otherwise every source of Proposition~\ref{ohard} belongs to the first class. System I gives planar targets of pathwidth two, so Corollary~\ref{cutgap} gives hardness for each stated second class. For APX membership take $\gamma=1/8$ and use the constant-factor algorithm of Lemma~\ref{starforest-depth} on the resulting bounded-height pairs. One pair retains at least $K/2$.
\end{proof}

\subsection{Preserving hardness without cut vertices}\label{subsec:8.3}
The next construction need not preserve membership in an arbitrary first class. It addresses connectivity separately.

\begin{theorem}[Two-vertex-connected hosts]\label{two}
MCES is APX-complete under PTAS-reductions when both graphs are 2-vertex-connected, bipartite and of pathwidth exactly two. For some constant $\eta_0>0$, a polynomial-time guarantee of $K-\eta_0n$ would imply $\mathrm P=\mathrm{NP}$.
\end{theorem}
\begin{proof}
Start with system I. Let $P\ge2q$ be the source arm count. Multiply all bundle sizes and leaf counts by $18P$, giving unit $U=18PW$. At each literal, pair the $4U$ leaves, adding one common neighbor per pair to form size-two arms. Use the bundle orders of Proposition~\ref{ohard}. Join successive components by a size-two bundle between an endpoint of the last bundle and an endpoint of the next first bundle, retaining consecutive endpoint intervals. For each transition $uv,vw$ add a fresh $y$ adjacent to $u,w$ and insert bags $\{u,v,y\},\{v,w,y\}$. This preserves width and bipartiteness.
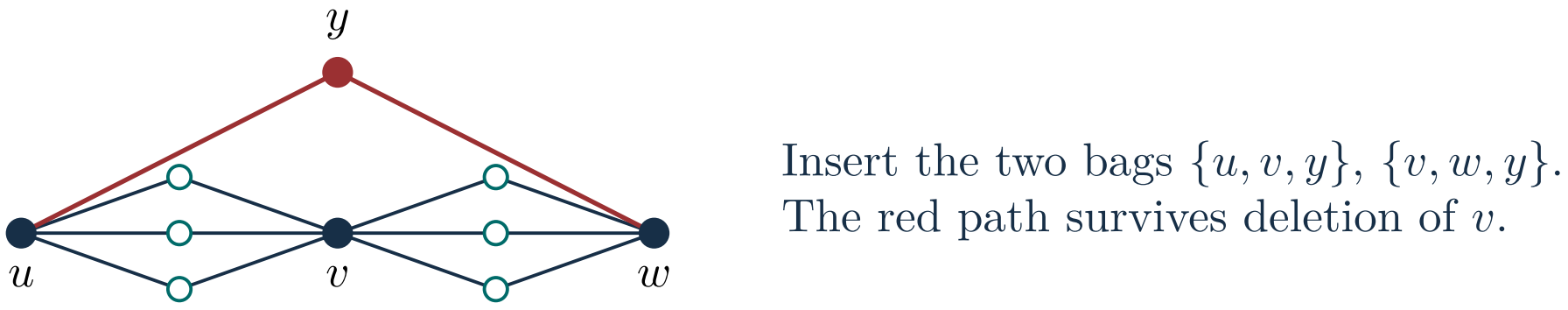
\begin{figure}[!htbp]\centering
\begin{tikzpicture}[scale=.92]
\foreach \x in {0,2.6}{
\foreach \y in {-.46,0,.46}{\draw[seg] (\x,0)--(\x+1.3,\y)--(\x+2.6,0);\node[mid] at (\x+1.3,\y){};}}
\draw[conn] (0,0)--(2.6,1.32)--(5.2,0);
\node[pin,label=above:{\small $y$}] at (2.6,1.32){};
\foreach \x/\z in {0/u,2.6/v,5.2/w}{\node[v,label=below:{\small $\z$}] at (\x,0){};}
\node[align=left,anchor=west,font=\small,text=ink] at (6.1,.35) {Insert the two bags $\{u,v,y\}$, $\{v,w,y\}$.\\The red path survives deletion of $v$.};
\end{tikzpicture}
\caption{The bypass through $y$ joins the outer endpoints of two successive bundles.}\label{fig:bypass}\end{figure}

Every bundle is 2-connected. Induct along the order. Deleting the shared endpoint leaves the two connected remainders joined through $y$. Deleting another vertex leaves the shared endpoint and at least one attachment of $y$ if it survives. Thus both hosts are 2-connected. An endpoint meets at most two bypass vertices, at the boundaries of its interval.

The extra source edges number $4(q-1)+2(P+q-2)\le5P$. For each original source arm at a literal, the secondary endpoint image allows at most one new size-two bundle, and at most two bypass vertices touch the literal. Thus at most four additional doubles per arm arise. Every nonliteral has degree at most $6U+8\le23U$. The old lower construction remains feasible. With new optimum $\widehat K$ the old count gives
\[
 U(441m+C^*)\le\widehat K,\qquad v\le U(441m+C-b)+9P.
\]
The integer $z=C^*-C+b\ge0$ satisfies $z\le(\widehat K-v)/U+1/2$, hence $z\le2(\widehat K-v)/U$. Since $\widehat K\le U(441m+C^*)+9P$, relative cut loss is at most $1768(1-v/\widehat K)$. The order remains $O(mU)$ because each added bundle or transition costs constantly many vertices and the number of leaf pairs is $O(mU)$. The additive argument of Corollary~\ref{cutgap} applies. For membership apply Lemma~\ref{thin} with $\gamma=1/8$ in the treewidth-two class, then Lemma~\ref{starforest-depth} to each bounded-height pair.
\end{proof}
\subsection{Consequences for the first host}\label{subsec:8.4}

\begin{addcorollary}[Outerplanar versus planar]\label{outerplanar}
For fixed $r\ge0$, MCES admits a deterministic relative PTAS if deleting at most $r$ vertices of $G$ makes it outerplanar and $H$ is planar. No deletion set or degree bound is required. In particular $r=0$ gives the outerplanar versus planar result.
\end{addcorollary}
\begin{proof}
The first class is minor-closed. In any minor remove the at most $r$ branch sets meeting the deletion set. What remains is an outerplanar minor. For $t=\max(3,r+1)$ one copy of $A_t$ in $D_t$ survives every such deletion and contains $K_{2,3}$, which outerplanar graphs exclude. Thus the class is proper and Theorem~\ref{omain} applies.
\end{proof}
\paragraph{Large bundles alone.}Consider subgraphs of disjoint unions of $K_{2,N}$ for arbitrary $N$. Every cycle in a block uses both distinguished vertices. Two cycles cannot meet in just one vertex, so even $A_2$ is absent. These graphs have pathwidth at most two and the subgraph version of Theorem~\ref{omain} applies.

\begin{addtheorem}[One-sided forest decomposition]\label{forestdecomp}
Fix an integer $a\ge1$, a proper minor-closed class $\cD$ and $\varepsilon>0$. Suppose $H\in\cD$ and $E(G)$ is partitioned into $a$ forests. Then MCES admits a deterministic polynomial-time $(a+\varepsilon)$-approximation, with no treewidth restriction on $G$. The partition may be supplied with the input.
\end{addtheorem}
\begin{proof}
Let $G_i$ consist of the $i$th forest on the full vertex set. Under an optimal correspondence the preserved edge counts in these forests sum to $K$. Thus $\max_i\OPT(G_i,H)\ge K/a$. Forests form a proper minor-closed class excluding $D_2$. Apply Theorem~\ref{omain} to each pair at accuracy $\delta=\varepsilon/(a+\varepsilon)$. Evaluating the best output on the full hosts gives at least $(1-\delta)K/a=K/(a+\varepsilon)$.
\end{proof}

\begin{addcorollary}[Arboricity and treewidth]\label{arboricity}
Theorem~\ref{forestdecomp} applies when only the promise $\operatorname{arb}(G)\le a$ is given, in particular whenever $\operatorname{tw}(G)\le a$.
\end{addcorollary}
\begin{proof}
Arboricity is the least number of forests partitioning the edges. The matroid partition algorithm~\cite{edmonds} on $a$ copies of the graphic matroid finds the partition in polynomial time, with independence tested by cycle detection. For treewidth at most $a$ one may instead repeatedly remove a vertex of degree at most $a$, available from a leaf bag of a reduced decomposition. Color its edges to later vertices distinctly using $a$ colors. A monochromatic cycle would give two equally colored later edges at its earliest vertex, a contradiction.
\end{proof}

\FloatBarrier
\section{The first hard pairs of treedepth bounds}\label{depths}
Every $D_t$ has treedepth at most three. Thus Theorem~\ref{omain} gives hardness when the first host has height three and the second may be any planar graph. If both hosts have height three, however, their roots constrain one another. We use the objective in~\eqref{eq:objective} throughout. Structural promises concern the hosts before padding. A relative scheme may discard isolated vertices, since completing its partial bijection never lowers the objective. The table summarizes this distinction and the effect of weights.
\begin{center}
\small
\begin{tabular}{@{}lccc@{}}
\toprule
Bounds $1\le a\le b$ & Unit weights & Fixed alphabets & Arbitrary weights\\
\midrule
$a=1$ or $b\le2$ & Exact & Exact & Exact\\
$a=2,\ b\ge3$ & PTAS & PTAS & APX-hard\\
$a=b=3$ & PTAS & PTAS & APX-hard\\
$a\ge3,\ b\ge4$ & APX-complete & APX-hard & APX-hard\\
\bottomrule
\end{tabular}
\end{center}
Here $a,b$ are fixed upper bounds with $1\le a\le b$. A PTAS entry states a guarantee without asserting hardness of exact optimization. Fixed alphabets bound the number of distinct positive weights separately in the two hosts.

\begin{theorem}[Unweighted treedepth dichotomy]\label{tmain}
Fix integers $1\le a\le b$. On $\td(G)\le a$, $\td(H)\le b$, MCES admits a deterministic relative PTAS if $a\le2$ or $b\le3$. If $a\ge3$ and $b\ge4$ it is APX-complete under PTAS-reductions. Hardness and exclusion of an additive scheme of error $\eta n$ already hold for bipartite hosts of pathwidth two and treedepths exactly three and four. In the hard regime there is an absolute $\eta_0>0$ for which a polynomial-time guarantee of $K-\eta_0 n$ would imply $\mathrm P=\mathrm{NP}$.
\end{theorem}

\subsection{When the two roots agree}\label{subsec:9.1}
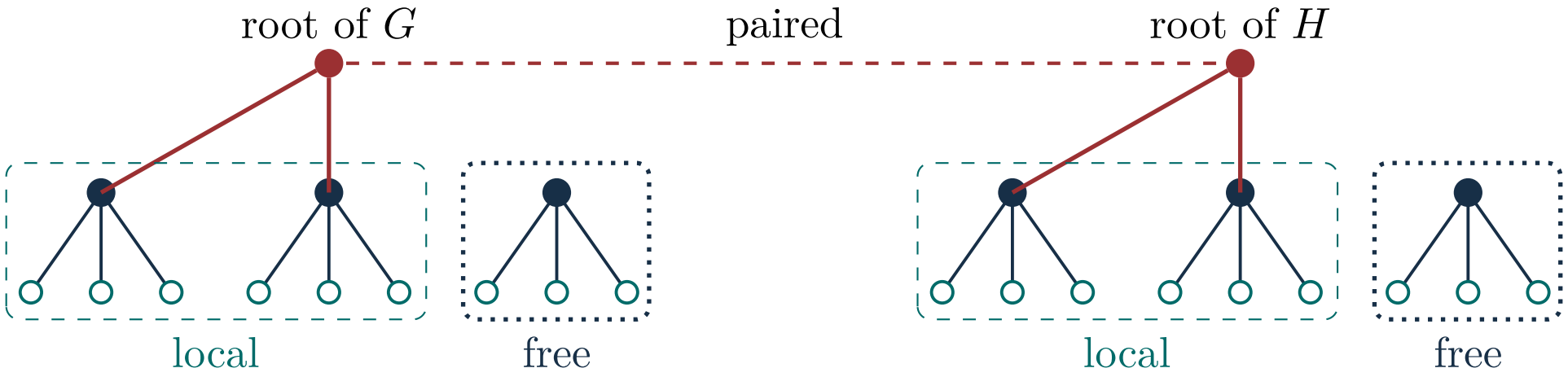
\begin{figure}[!htbp]\centering
\begin{tikzpicture}[scale=1]
\foreach \x/\z in {0/G,7.4/H}{
\begin{scope}[shift={(\x,0)}]
\node[pin] (r) at (0,1.7){};
\node[above,font=\small] at (0,1.77){root of $\z$};
\foreach \xj in {-1.85,0,1.85}{
\node[v] at (\xj,.65){};
\foreach \a in {-.57,0,.57}{\draw[seg] (\xj,.65)--(\xj+\a,-.16);\node[mid] at (\xj+\a,-.16){};}}
\draw[conn] (r)--(-1.85,.65);\draw[conn] (r)--(0,.65);
\end{scope}}
\draw[draw=brick,dashed,line width=.8pt] (.14,1.7)--(7.26,1.7) node[midway,above,font=\small]{paired};
\foreach \x in {0,7.4}{
\draw[rounded corners=3pt,teal,dashed] (\x-2.62,-.38) rectangle (\x+.79,.89);
\draw[rounded corners=3pt,ink,dotted,line width=1pt] (\x+1.09,-.38) rectangle (\x+2.6,.89);
\node[below,font=\small,text=teal] at (\x-.92,-.39){local};
\node[below,font=\small,text=ink] at (\x+1.85,-.39){free};}
\end{tikzpicture}

\caption{Red edges are marks. The marked stars must match inside this root pair. The unmarked stars can be supplied to other host components.}\label{fig:local}
\end{figure}

Take any common graph with its two embeddings. Whenever a vertex maps to distinguished roots in both hosts, pair the corresponding host components and remove this common vertex. Record each edge to the removed vertex by marking its surviving endpoint. Figure~\ref{fig:local} illustrates the distinction between marked and free components.

\begin{lemma}[Coincident and distinct roots]\label{roots}
Suppose each host component has a root whose deletion leaves components of core bound $k$. In a common graph pair all roots with the same preimage, remove their preimages and mark the incident edges. Each marked component belongs to a single root pair and has core bound $k$. Each unmarked component has core bound $2k+2$. If deletion leaves star forests, marked components are stars or singletons and unmarked components have vertex cover at most four.
\end{lemma}
\begin{proof}
Injectivity makes the root pairs a matching. Each residual connected component $Q$ lies in one host component on each side. If it is marked, it avoids both corresponding roots and its marks can refer only to their pair. Missing a root on either side suffices for the core bound $k$, which is inherited by connected subgraphs by restricting the core.

Otherwise let $x,y$ be the distinct preimages of the roots in $Q$. Let $S_y$ be the component of $Q-x$ containing $y$, and $S_x$ the component of $Q-y$ containing $x$. Every other component of $Q-x$ has a neighbor at $x$ and avoids $y$, so is contained in $S_x$. Remove $x,y$ and cores of $S_x,S_y$. Every remaining piece has order at most $k$. For star forests use a center of each star instead of its core. Together with $x,y$ these cover every edge.
\end{proof}

\paragraph{Why roots are paired only on coincidence.}A component avoiding both chosen roots can still be embedded in a region whose root has been paired elsewhere. Requiring all such components to respect the root matching would impose a constraint absent from MCES. The free coordinates in Proposition~\ref{assemble} allow precisely these components to be pooled.

\paragraph{Positive cases of Theorem~\ref{tmain}.}If $a\le2$, each nontrivial common component is a star. Use Lemma~\ref{pack} with no pins and core bound one on the bounded-pathwidth hosts. If $b\le3$, choose elimination roots in each host component. Their deletion leaves star forests. Lemma~\ref{roots} represents an optimum with core bound four, including marked singletons. Proposition~\ref{assemble} assembles the regional packings. Every represented solution gives a feasible common graph, so the same relative guarantee holds for the unrestricted optimum.

\subsection{Shortening the clause paths}\label{splitclauses}
A long path of system I contains two copy literals with several incidences. To achieve height four after adding the bundles, we need a single central copy literal in each component. System II of Lemma~\ref{clause-systems} has precisely this property.

\begin{proposition}[The first hard pair]\label{thard}
MCES is APX-hard under PTAS-reductions on bipartite hosts $G,H$ with $\pw(G)=\pw(H)=2$, $\td(G)=3$ and $\td(H)=4$. For some absolute $\eta_0>0$, achieving $K-\eta_0 n$ is NP-hard on the same instances.
\end{proposition}
\begin{proof}
Use system II. Each of the $4m$ occurrence copies participates in a cycle of implications without dummies. Every original or implication clause is split with its own auxiliary variable. This gives $q=10m$ and $D=27m$. The two occurrences of an auxiliary variable use distinct literal vertices, each of degree one before replacing incidences. A copy literal has one implication incidence and at most one unit incidence. This yields the short paths shown in Figure~\ref{fig:short}.
\begin{figure}[!htbp]\centering
\begin{tikzpicture}[x=1.64cm]
\draw[seg] (0,0)--(4,0);
\foreach \x/\l in {0/{auxiliary},2/{copy},4/{auxiliary}}{\node[v,label=below:{\scriptsize\sffamily\l}] at (\x,0){};}
\foreach \x/\l in {1/3,3/1}{\node[mid,rectangle,inner sep=2.4pt,label=above:{\small$\l$}] at (\x,0){};}
\begin{scope}[shift={(6.6,0)}]
\draw[seg] (0,.85)--(-.88,0)--(-.88,-.85);
\draw[seg] (0,.85)--(.88,0)--(.88,-.85);
\node[pin] at (0,.85){};
\foreach \x in {-.88,.88}{
\node[v] at (\x,0){};
\node[mid,rectangle,inner sep=2.4pt] at (\x,-.85){};
\foreach \j in {-.36,0,.36}{\draw[seg] (\x,-.85)--(\x+\j,-1.55);\node[mid] at (\x+\j,-1.55){};}}
\end{scope}
\end{tikzpicture}

\caption{Left, a path in system II. Right, a height-four ancestor representation after expanding incidences. The vertical order describes ancestry. Profile arms are omitted.}\label{fig:short}
\end{figure}
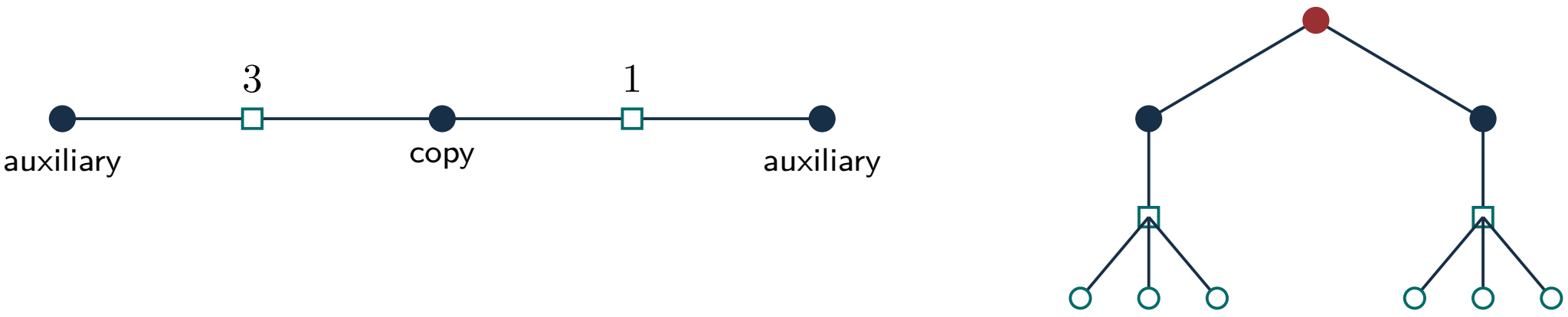
Proposition~\ref{ohard} now gives
\[
 K=W(547m+C^*),\qquad v\le W(547m+C-b).
\]
The bound on the relative loss of the decoded cut is $1095(1-v/K)$ by Corollary~\ref{cutgap}. Also $n=O(mW)$, so its additive exclusion applies. The height-four construction places both incidence middles and the middles of auxiliary profile arms at depth at most four. Two vertex-disjoint four-cycles attached to different literals in a connected target component force the fourth level. In the source one center deletion per component leaves a star forest, and its bundles contain four-cycles. The width and bipartition follow from the ordered bags of Proposition~\ref{ohard}.
\end{proof}

The remaining ingredient for APX-completeness is a constant-factor algorithm. We give it for arbitrary nonnegative edge weights, since it will also settle the exact case of two weighted star forests.

\begin{addlemma}[Star forests and bounded heights]\label{starforest-depth}
Two weighted star forests admit exact polynomial-time optimization. For hosts of fixed treedepth bounds $a,b\ge2$, a deterministic polynomial-time algorithm achieves at least $K/((a-1)(b-1))$.
\end{addlemma}
\begin{proof}
Any two selected edges of a host star share its center. Thus a single star can participate in at most one connected common component containing an edge. Such a component uses one star in each host. For two stars with decreasing edge-weight lists $u_1,u_2,\ldots$ and $v_1,v_2,\ldots$, pad by zeros to the same length. The maximum common profit is
\[
 \sum_{i=1}^{\min\{\deg_G(x),\deg_H(y)\}}u_i v_i,
\]
where $x,y$ are their centers. Pairing the centers and matching leaves in sorted order attains the sum. For the upper bound any correspondence induces an injective pairing of edge subsets. Extend to a permutation after padding and apply nonnegativity and the rearrangement inequality. This argument covers a single common edge even if its endpoints exchange roles. Maximum-weight bipartite matching between the two sets of stars now solves the problem exactly.

For each host find a representation of the promised height as in Section~\ref{width}. Color each edge by the depth of its shallower endpoint, starting with depth one at a root. In a fixed color, each deeper vertex has at most one possible neighbor at that shallower depth. No two vertices at that depth are adjacent. Thus every color induces a star forest. Partition the edges of an optimum by their pair of colors. There are at most $(a-1)(b-1)$ pairs. One pair retains at least the claimed fraction of the total profit. Solve all pairs exactly and return the best correspondence evaluated in the full graphs.
\end{proof}
\begin{proof}[Completion of the proof of Theorem~\ref{tmain}]
The algorithms in Section~\ref{subsec:9.1} cover $a\le2$ or $b\le3$. For $a\ge3$ and $b\ge4$, every instance in Proposition~\ref{thard} respects both upper bounds. Lemma~\ref{starforest-depth} supplies APX membership and Proposition~\ref{thard} supplies both lower bounds.
\end{proof}

\paragraph{Why the two thresholds differ.}In a height-three component every four-cycle must contain the chosen root, since the remainder is a star forest. The source of Proposition~\ref{thard} meets this condition. Its target needs disjoint four-cycles around distinct literals to enforce their identities. In Section~\ref{subsec:9.5} we replace these cycles by weighted leaves. That change preserves the separation between literal profiles while lowering both height bounds by one.

\subsection{One distinguished vertex per component}\label{subsec:9.3}
The proof at height three suggests a more general question. How much structure is needed after deleting a root from each component? The graph left by that deletion need not be a star forest. It is enough to exclude subdivisions of a fixed $A_t$ in both hosts, even after setting aside a bounded number of global exceptions.

Indeed, deleting each center of $D_j$ leaves star forests for every $j$. Thus both classes in the next theorem can contain every $D_j$, which prevents direct use of the one-sided criterion. The crucial observation is that a surviving large subdivided star of bundles forces the two host roots to be images of the very same common vertex.

\begin{theorem}[Local subdivision exclusion]\label{ext}
Fix proper minor-closed classes $\cC,\cD$ and integers $s\ge0,t\ge2$. For $G\in\cC,H\in\cD$, suppose in each host deletion of at most $s$ vertices leaves components $Q$ each having a vertex $r_Q$ such that $Q-r_Q$ contains no subdivision of $A_t$. Then MCES admits a deterministic relative PTAS. The deletion sets and roots need not be supplied.
\end{theorem}
\begin{proof}
Put $\delta=\varepsilon/3$. Apply the deletion bound of Lemma~\ref{thin} with $\gamma=\delta/4$. The property persists under deletion, since a fragment missing its old root already excludes the subdivision. Enumerate the two exceptional sets in the reduced hosts. Guess which exceptional vertices occur in the comparison and all their mates, even outside the exceptional sets. This gives at most $2s$ global pins. Remove these pairs, discard unused exceptional vertices and record pin edges as credits or marks. In each remaining host component try every candidate root. The height bound limits path lengths, so for fixed $t$ all possible subdivisions to test have bounded order.

Pair roots with a common preimage as in Lemma~\ref{roots}. No remaining ordinary component can contain a subdivision of $A_{t+1}$. Indeed, deleting any vertex other than its center leaves a subdivision of $A_t$ by dropping the affected arm and surplus paths. In either host the chosen root would therefore have to be the image of the center. That common vertex would already have been removed.

Apply the no-pin case of Lemma~\ref{struct} with $t+1$ and loss $\delta$ to the residual ordinary graph. Retain every marked vertex, even as a singleton, so no mark is lost. A component with a local mark stays within its designated pair. Proposition~\ref{assemble} at accuracy $\delta$ now gives at least $(1-\delta)^3K$. All enumerations are polynomial for fixed parameters.
\end{proof}
\paragraph{Why marks cause no additional loss.}Each global name refers to a single guessed pair, even when pieces incident to it occur in many regions. A local name refers only to one matched pair of roots. Deleting an ordinary edge may split a component, but cannot give a new component two distinct local names. Original pin--pin edges are counted separately. This is precisely the representation accepted by Proposition~\ref{assemble}.

\subsection{A fixed alphabet in each host}\label{subsec:9.4}
Write $\sigma(X)$ for the number of distinct positive edge weights of $X$. A fixed alphabet means a constant upper bound on $\sigma(X)$. The values themselves are input data and their ratios can be arbitrarily large. Section~\ref{supplies} treated a star forest with a fixed mixed alphabet against an unrestricted weighted forest. With a fixed bound on both alphabets we can allow much more general host graphs and obtain polynomial time.

The complication with product weights is the difference in scale between components, and even between the pieces of a single component. A count approximation adequate for a frequently repeated light piece might discard most of the profit of a rare heavy piece. We first convert the objective to polynomially bounded integer scores, then apply the piece-dependent rounding of Lemma~\ref{catalogue}.

\begin{theorem}[Weighted packing with bounded cores]\label{weighted}
Fix $k\ge1$ and constant bounds on $\sigma(G),\sigma(H)$. Weighted MCES admits a deterministic relative PTAS under either hypothesis below.
\begin{enumerate}
\item \textit{Every component of $G$ has core bound $k$ and $H$ belongs to a fixed proper minor-closed class.}
\item \textit{In each component of each host one vertex can be removed leaving components of core bound $k$.}
\end{enumerate}
The running time is polynomial in $n+L$ for fixed parameters and accuracy. No bound on the ratio of the largest to smallest positive weight is required.
\end{theorem}

\begin{proof}
If either support is empty return zero. Otherwise the product $P$ of the largest weights is attainable by one edge, so $P\le K$. Put $\beta=\varepsilon/4$, $M=\lceil n^2/\beta\rceil$. For each pair of positive weight values $a_i,b_j$ use integer score $c_{ij}=\lceil Ma_i b_j/P\rceil$. For any solution of profit $v$ and integer score $C$,
\[
 v\le (P/M)C\le v+n^2P/M\le v+\beta K.
\]
These scores lie in $[1,M]$. Color each selected edge or mark by the two weight indices. A common description checks both host colors, and Lemma~\ref{catalogue} rounds counts using the actual integer profit of each piece. Hence a high-profit piece has a correspondingly smaller rounding step.

\paragraph{Rounding by profit.}For a component of integer score in $[a,2a)$, with $a$ a power of two, let $p$ bound the number of piece types. Each type $i$ has positive integer score $c_i$ including all attachments and marks. At list accuracy $\xi$ use
\[
 g_i=\max\{1,\lfloor\xi a/(pc_i)\rfloor\},\qquad
 l'_i=\max\{1,g_i\lfloor l_i/g_i\rfloor\}\quad(l_i>0).
\]
Keep zero counts zero. The loss is at most $\xi a/p$ per type, and retaining a copy of each used type preserves the local name. When $g_i=1$ the multiplicity is below $4p/\xi$. Otherwise $g_i\ge\xi a/(2pc_i)$, so $l_i/g_i<4p/\xi$. Thus at each scale there are only constantly many descriptions. The bound $n^2M$ on total integer score leaves only logarithmically many scales. Each host checks its own weight index on every prescribed edge. Matching two identical descriptions certifies both indices simultaneously.

\paragraph{Recovering the profit.}The score of a matched description is an integer multiple of its template score. Thus the coordinatewise minima used locally and globally by Proposition~\ref{assemble} can be realized by matching actual copies. The relative errors in the lists are measured against the integer profit, including the profit of marks. This permits an accuracy of $\xi=\beta/10$ for the two list constructions in that proposition.

\paragraph{The two structural cases.}In case 1 put each core on a chain and each remaining piece on a separate chain below it. This gives height at most $2k$ and can be found by trying all candidate core sets. Use the deletion bound of Lemma~\ref{thin} on the other host with $\gamma=\beta/2$ for the integer objective. Every common component inherits the core bound. Apply Lemma~\ref{pack} without roots. In case 2 try each root and test the remaining components by the same core search. Height is at most $2k+1$. Lemma~\ref{roots} and Proposition~\ref{assemble} apply with bound $2k+2$. Use accuracy $\beta$ for packing in both cases. Evaluating in original weights gives at least
\[
 (1-\beta)^2K-\beta K\ge(1-\varepsilon)K.
\]
All rational products, ceilings and comparisons have polynomial bit complexity.
\end{proof}

\paragraph{Example.}Suppose the two types have scores $1$ and $1000$. A component with $4000$ copies of the first and five of the second has score $9000$, ignoring core edges. For $p=2$, $\xi=1/8$ and $a=8192$, the steps are $512$ and $1$. We keep $3584$ cheap pieces and all five expensive pieces. The loss is $416$. Using the first step for both types would retain just one expensive piece and lose $4416$ units.

\begin{addcorollary}[Bounded spread]\label{spread-both}
In either case of Theorem~\ref{weighted}, a fixed bound on alphabet size on either or both sides can be replaced by a fixed bound on the ratio of the largest to smallest positive weight on that side.
\end{addcorollary}
\begin{proof}
Round down from the smallest positive weight on a geometric grid of ratio $1+\varepsilon/8$. The resulting number of positive levels is bounded solely by the spread bound and $\varepsilon$. Apply Theorem~\ref{weighted} with accuracy $\varepsilon/2$ and evaluate the returned solution with the original weights. Its value is at least $(1-\varepsilon/2)K/(1+\varepsilon/8)^2\ge(1-\varepsilon)K$.
\end{proof}

\subsection{Hardness with logarithmically many weights}\label{subsec:9.5}
In system II, replacing each bundle by a single weighted incidence removes a level of treedepth. We must now enforce the variable identities using only pendant edges. The code from Lemma~\ref{separated-ids} gives a direct construction for the product objective.

\begin{addlemma}[Weighted identities]\label{identity-weights}
For $q\ge2$ one can construct $q$ nonincreasing profiles $p_i$ of polynomial length, with rational entries at most $4/T$, $T=1024q$, and $O(\log q)$ distinct positive values. With zero padding they satisfy
\[
 \|p_i\|_2^2=16,\qquad
 \langle p_i,p_j\rangle\le 8+32/64\quad(i\ne j).
\]
All entries have a common polynomially bounded denominator.
\end{addlemma}
\begin{proof}
Use the square length $h$ and selected indices of Lemma~\ref{separated-ids}. Put $R=64$. For each selected index $j$ use $T^2R^{2j}$ copies of $4/(\sqrt h\,T R^j)$ and sort. Each block contributes $16/h$ to the squared norm. In a pairing of distinct profiles equal entries contribute at most eight by the agreement bound. For unequal entries the smaller is at most $1/R$ of the larger. Charge the product to the larger entry's square divided by $R$. The two squared norms give a total charge at most $32/R$. The common denominator $\sqrt h\,T R^{16h}$ is integral and polynomial in $q$, as are all block lengths since $h=O(\log q)$.
\end{proof}

\begin{addtheorem}[Star forests versus short caterpillars]\label{weighted-short}
Weighted MCES is APX-hard for a star forest $G$ against a forest $H$ whose components are caterpillars of diameter at most six. The hosts have treedepths exactly two and three, respectively. All weights can be positive polynomially bounded integers with only $O(\log n)$ distinct values in total.
\end{addtheorem}
\begin{proof}
Use system II of Lemma~\ref{clause-systems}, so $q=10m$. Initially use rational weights. For each variable make a source star with two unit leaves and one leaf per profile entry, with that entry as edge weight. Attach the same profile to both target literals as pendant edges. Retain the literal--clause paths and put the clause weight on both incidences of each clause. A path has length at most four and attached leaves add at most two to its diameter. Root at the central copy literal, put auxiliary literals below it and each clause below the corresponding auxiliary literal. Profile leaves are children of their own literal. All edges are ancestor-comparable. A four-vertex path forces height at least three, while the nonempty source has height two.

Let $B_0=\sum_i\|p_i\|_2^2=16q$. Match centers to the literals selected by an assignment and profiles identically. Assign each satisfied clause to one true literal, using at most two unit leaves per center. Thus $K\ge B_0+27m+C^*$ before scaling.

For an arbitrary correspondence call a center bad if it misses both of its literals. Read all other bits and complete the $b$ bad bits arbitrarily. The profile-to-profile profit is at most $B_0-7.5b$. Indeed, a wrong literal contributes at most $8.5$ by rearrangement and Lemma~\ref{identity-weights}, a profile leaf at most $(4/T)^2$, and a clause vertex or isolate zero. Correct centers contribute at most 16 apiece. Unit-to-incidence profit is at most $S+6b$, since each correctly claimed clause is satisfied and its vertex has one preimage. Each bad center has only two unit edges of possible profit at most three each.

Unit-to-profile terms total at most $2q(4/T)$. At most two incidences meet any target vertex, giving at most $2q(12/T)$ for profile-to-incidence terms. Together these are at most $1/32$. Lemma~\ref{clause-systems} gives
\[
 v\le B_0+27m+C+1/32,\qquad
 C^*-C\le(32/31)(K-v).
\]
For the second inequality, a positive integer deficit $z$ satisfies $z-1/32\ge31z/32$. Since $K\le187m+C^*+1/32\le376C^*$, this is a PTAS-reduction. Multiply both hosts' weights by the common denominator of Lemma~\ref{identity-weights}. Every profit scales by the same squared factor and at most $16h+2$ positive values occur.
\end{proof}

\begin{theorem}[Weighted treedepth classification]\label{wclass}
Fix $1\le a\le b$ and restrict weighted MCES to $\td(G)\le a,\td(H)\le b$. With fixed positive alphabet-size bounds on both hosts, there is a deterministic relative PTAS if $a\le2$ or $b\le3$, and APX-hardness otherwise. For unrestricted nonnegative rational weights the problem is exactly solvable in polynomial time if $a=1$ or $b\le2$, and APX-hard if $a\ge2$ and $b\ge3$. All hard regimes admit constant-factor approximations.
\end{theorem}
\begin{proof}
For bounded alphabets and $a\le2$, a star forest has core bound one per component, and the other host has treewidth at most $b-1$. Use case 1 of Theorem~\ref{weighted}. For $b\le3$ delete one elimination root per component to leave star forests and apply case 2. The hard regime includes the unit-weight instances of Theorem~\ref{tmain}. For unrestricted weights a height-one graph is edgeless, and two height-two graphs are handled exactly by Lemma~\ref{starforest-depth}. Theorem~\ref{weighted-short} gives all remaining lower bounds. Lemma~\ref{starforest-depth} gives the constant factors.
\end{proof}
\paragraph{A concrete separation.}On the very same pair of graph families in Theorem~\ref{weighted-short}, bounding the two alphabet sizes gives a PTAS by case 1 of Theorem~\ref{weighted}. Each source star has a one-vertex core, and the target belongs to the minor-closed class of forests.

\paragraph{What the reductions show.}A fixed alphabet on each side preserves the unweighted boundary. Allowing $O(\log n)$ distinct values suffices for hardness already at $(2,3)$. The threshold for sublogarithmic growth remains open, as does the case where only the star side has a fixed mixed alphabet. The diameter bound in Theorem~\ref{weighted-short} applies separately to each target component.

\FloatBarrier
\section{A better approximation at pathwidth two}\label{pw}
A bag of size three can carry two vertices together through a long interval. Throughout that interval only one other vertex fits in a bag. This observation allows us to coordinate many paths of length two and recover both edges on a substantial fraction of them.

\begin{theorem}\label{pwapprox}
For two unweighted graphs of pathwidth at most two and every fixed $\varepsilon>0$ there is a deterministic polynomial-time $(7/5+\varepsilon)$-approximation.
\end{theorem}

Assume $K>0$ and put $r=\lceil100/\min\{\varepsilon,1\}\rceil$, $s=1/r$. Fix an optimal common graph $F$ with its two embeddings and no isolated vertices. We shall partition most of its edges into three classes. We use these classes only to compare three computable solutions. No step requires guessing the embeddings.

\subsection{A forest formed by pairs of vertices}
For each host $Q$ define $S(Q)$ on the same vertex set, joining two vertices when they have at least three common neighbors. A common neighbor of $u,v$ is \emph{private} if its entire neighborhood in $Q$ is $\{u,v\}$.

\begin{lemma}\label{pairs}
Every edge of $S(Q)$ has at most two nonprivate common neighbors in $Q$. Moreover, $S(Q)$ is a forest and each vertex has at most two neighbors of degree at least two in this forest.
\end{lemma}
\begin{proof}
Let $I_x$ be the interval of bags containing $x$ in a width-two path decomposition. For $uv\in E(S(Q))$ the intervals $I_u,I_v$ meet. Otherwise every common neighbor would be in the last bag of the earlier interval, where there are at most two vacant positions. Write $I_u\cap I_v=[a,b]$. Each common neighbor's interval meets $[a,b]$ by the interval property. At most one can occur at each of $a,b$. Every other common neighbor lies strictly inside the intersection throughout its interval, and is private.

Select one bag containing $u,v$ and a private neighbor for each such pair. Keep these bags in their original order, restricting each to vertices of positive degree in $S(Q)$. A private neighbor has degree two in $Q$ and hence vanishes. The projected sequence consists of one bag per pair, each with its two endpoints, and every interval is still contiguous. This gives width one after ignoring isolated vertices, hence a forest. Among the successive bags containing $u$, an interior bag $\{u,v\}$ has a preceding and following bag that both lack $v$. Thus $v$ occurs only once. Only the two ends of the interval of $u$ can have nonleaf neighbors.
\end{proof}

Retain the edges $pq$ of $S(Q)$ for which $p$ has degree at least two and $q$ is a leaf. Call $p$ the parent, $q$ the child and $pq$ a retained arm. These arms form vertex-disjoint stars. All other vertices are left ungrouped. Let $M_{pq}$ be the set of private neighbors of the arm in $Q$, $m_{pq}=|M_{pq}|$ and $M_Q$ the union of these sets. They are disjoint and avoid all arm endpoints. By Lemma~\ref{pairs}, for a bundle of $t\ge3$ common paths of length two, at least $t-4$ of their middle vertices are private in both embeddings.

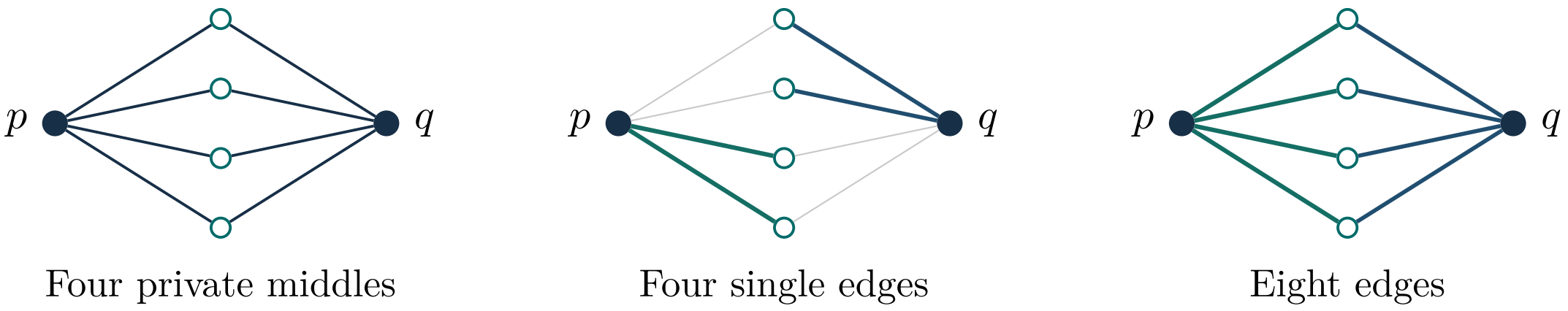
\begin{figure}[!htbp]\centering
\begin{tikzpicture}[x=1cm,y=1cm]
\foreach \z in {0,5.1,10.2}{
\begin{scope}[shift={(\z,0)}]
\node[v,label=left:$p$] (aa) at (0,0){};
\node[v,label=right:$q$] (bb) at (3,0){};
\foreach \i in {0,...,3}{
\node[mid] (cc) at (1.5,{.63*(\i-1.5)}){};
\draw[gray!42] (aa)--(cc)--(bb);
\ifdim \z pt=0pt \draw[seg](aa)--(cc)--(bb);\else
\ifnum \i<2 \draw[keep](aa)--(cc);\else \draw[inkline](cc)--(bb);\fi
\ifdim \z pt>8pt \ifnum \i<2 \draw[inkline](cc)--(bb);\else\draw[keep](aa)--(cc);\fi\fi\fi}
\end{scope}}
\node[font=\small] at (1.5,-1.48){Four private middles};
\node[font=\small] at (6.6,-1.48){Four single edges};
\node[font=\small] at (11.7,-1.48){Eight edges};
\end{tikzpicture}
\caption{The middle panel allocates two leaves to each endpoint. Pairing both endpoints consistently makes it possible to replace these four single edges by four two-edge paths.}\label{fig:bonus}
\end{figure}

\subsection{Separating the edges of the comparison}
For $0\le j<4r^2$ put $h_j=4r\,2^j$. As in Lemma~\ref{onecore}, summing the thresholds reached by each degree gives total at most $4K$. Hence for some $h=h_j$ the set $X$ of vertices of $F$ of degree at least $h$ satisfies
\[
  h|X|\le s^2 K,\qquad h\ge4r.
\]
Call the vertices of $X$ high, and the others low. Put $T=rh$ and $\ell=6rh$. The algorithm tries all these thresholds.

Take a width-two path decomposition of $F$ for the analysis. Delete all high--high edges, at most $2|X|$ by degeneracy. Delete every low vertex in the first or last bag of any high vertex. At most $4|X|$ vertices are deleted, at a cost of at most $4h|X|$ edges. The set of present high vertices is now constant over each surviving low interval, hence also over the union of intervals of any connected low component. When two high vertices are present there is room for only one low vertex at a time. A low component adjacent to two high vertices must therefore be a singleton adjacent to both.

Group the singletons of this kind by high pair. These pairs form a forest on $X$, since selecting a bag containing both endpoints and one singleton per group and projecting onto $X$ gives a width-one decomposition. Erase groups of size below $T$, losing at most $2T|X|$ edges. For the remaining low vertices outside the groups, order their first bags, including ties in arbitrary order. At every $\ell$-th start mark its bag. Delete nongroup low vertices in these marked bags. At most $2K/\ell$ bags cost at most $3h$ edges each. No surviving nongroup low component can cross a marked bag. Each open gap contains fewer than $\ell$ starts, including the gaps at the two ends.

Call a surviving group \emph{aligned} if its two host pairs are retained arms with the same endpoint mapped to the parent. Write $B$ for the number of edges of aligned groups, $U$ for the other high--low edges, and $L$ for the low--low edges. Both edges of each path count in $B$ or both count in $U$. We have proved
\begin{equation}\label{eq:clean}
 B+U+L\ge (1-6s^2-3s)K\ge(1-4s)K .
\end{equation}
The forest of unaligned pairs has maximum degree four. Indeed a vertex incident with at least three surviving pairs has pair-graph degree at least three in both hosts. At most two neighbors in each host fail to be leaves by Lemma~\ref{pairs}. Every other pair is aligned.

\subsection{Two solutions and a first approximation}
The first solution relaxes each aligned group. The second protects these groups even when doing so destroys other agreements.

\begin{lemma}\label{twochoices}
In polynomial time we can obtain values $A,D$ satisfying
\[
 A\ge B/2+U+L-2sK,\qquad D\ge B+L-5sK .
\]
\end{lemma}
\begin{proof}
\emph{Solution $A$.} Keep one edge at every middle of an aligned group, leaving single leaves. Only the forest of unaligned pairs connects high vertices. Root each of its trees and assign each pair the depth of its child modulo $r$. Weight a pair by the number of edges of its group. Delete all groups in a lightest residue class, losing at most $sK$. The remaining trees have at most $1+4+\dots+4^r$ high vertices each. After removing these vertices all pieces have at most $\ell$ vertices. Thus the no-pin algorithm of Lemma~\ref{pack}, applied to the original hosts with core bound $\max\{\ell,1+4+\dots+4^r\}$ and accuracy $s$, loses at most another $sK$.

\emph{Solution $D$.} For each possible parent pair take a maximum-weight partial matching of its children. For private sizes $m,m'$ allow a child pair only if $w=\min(m,m')\ge T-4$, and give it weight $2w$. Use the resulting values as weights in a maximum-weight partial matching of the parents, omitting empty matches. Realize each child pair with $w$ private middles on either side. The disjoint stars and private sets guarantee feasibility. The witness groups give a candidate for both matchings, losing at most four middles per group. Thus the resulting value $S$ satisfies $B-8|X|\le S\le K$.

Remove the vertices used by the selected arms from both hosts. A lost low--low edge must meet a selected endpoint in at least one embedding. Indeed if it meets a used private middle, its other endpoint is an endpoint of that arm. There are at most $S/(2(T-4))$ arm matches, each with at most four endpoints across both hosts. Each such endpoint can account for fewer than $h$ low--low edges, even if its role in the computed matching differs from its role in the comparison. At most $2hK/(T-4)\le3sK$ edges are thus lost. Pack the remaining low components using Lemma~\ref{pack} with empty cores, piece bound $\ell$ and accuracy $s$. Add the disjoint arm solution. The claimed bound follows from $8|X|\le sK$.
\end{proof}

Already $\max(A,D)\ge(2A+D)/3\ge(2/3-6s)K$. This yields a $3/2+\varepsilon$ approximation without using the vector matching theorem. We improve it by coordinating both endpoints of selected arms while still earning profit from individual leaves.

\subsection{Using a middle vertex once or twice}
Orient the edges of $Q-M_Q$ with outdegree at most two by repeatedly removing a vertex of degree at most two and directing its edges towards the vertices still present. Direct the two edges of each private middle outward. A vertex with an outgoing edge offers itself as a potential leaf to exactly one outneighbor, its \emph{owner}. We first balance these choices.

\begin{lemma}\label{offers}
One can assign the leaves so that each arm of private size $m$ supplies at least $\lfloor m/2\rfloor$ private leaves to each endpoint, and every $v\notin M_Q$ receives at least $(\deg_Q(v)-3)/2$ leaves.
\end{lemma}
\begin{proof}
Give $\lfloor m/2\rfloor$ private middles to each endpoint of each arm. Use every remaining forced choice. For each remaining binary choice put an auxiliary edge between the two possible owners, including the unassigned vertices of odd arms. Pair odd-degree vertices by dummy edges, orient along Euler tours, and drop the dummy edges. Choose the head of each auxiliary edge. The fixed equal splits give half of the corresponding incoming offers, the forced ones give all, and the balanced orientations lose at most half a unit relative to half the remaining offers. At most two original edges point out of $v$.
\end{proof}

Write $c_v$ for the resulting supply. A vertex outside $M_Q$ is eligible if $c_v\ge r$. Every image of a high vertex qualifies by Lemma~\ref{offers}. For a partial pairing of eligible vertices in the two hosts give a pair $(v,v')$ the base value $\min(c_v,c_{v'})$. If a parent $p$ and child $q$ are paired to a parent $p'$ and its child $q'$, add the bonus
\[
 b_{pq,p'q'}=2\left\lfloor\min(m_{pq},m_{p'q'})/2\right\rfloor .
\]
Let $P$ be the maximum sum of base values and bonuses. Figure~\ref{fig:bonus} illustrates the reason for using an even bonus.

\begin{lemma}\label{bonus}
A pairing of score $V$ yields a common subgraph of value at least $(1-2s)V$. Moreover $P\ge B+U/2-13|X|/2$.
\end{lemma}
\begin{proof}
For a bonus $b$ take $b/2$ private vertices owned by each endpoint on each side. These were reserved separately for each arm. Pair the resulting $b$ middle vertices between the two hosts and use both incident edges. Both supplies of the parent pair decrease by $b/2$, and the same is true at the child pair. Thus the base drops by exactly $b$ while $2b$ edges are realized. Multiple bonuses at a parent use disjoint leaves.

Within each owner pair match remaining leaves up to the smaller remaining supply. Delete a single-leaf match if either leaf is itself a paired owner. For $j$ owner pairs at most $2j$ such matches are lost, since each leaf has a unique owner. Private middles cannot be owners in the pairing. The remaining maps are injective. As $V\ge rj$, the loss is at most $2sV$.

Pair the images of each high vertex according to the comparison. Their base contribution is at least $(B+U)/2-3|X|/2$ by Lemma~\ref{offers}. An aligned group of size $t$ gives a bonus of at least $t-5$, by Lemma~\ref{pairs} and rounding to an even number. At most $|X|$ groups are present. Adding proves the second claim.
\end{proof}

\subsection{Finding a pairing of large score}
A child whose parent is matched elsewhere can still earn its base. We postpone the choice of its partner, recording how much base value it can supply. Parents without an explicit partner are treated in the same way.

\begin{lemma}\label{third}
In polynomial time one can obtain a third solution of value $C\ge B+U/2-9sK$.
\end{lemma}
\begin{proof}
Make a grid starting at 1 with successor $a+\max\{1,\lfloor sa\rfloor\}$, stopping above $n$. There are $O_s(\log(n+2))$ values. Rounding a positive integer down to its grid predecessor or itself keeps a fraction at least $1-s$. Unit steps lose nothing and every larger step has ratio at most $1+s$.

Use one coordinate for direct profit and two for each grid value $a$, one per host. An uncommitted eligible vertex can emit $a$ in its host's coordinate at any level $a\le c_v$, or nothing. For total vector $y$ define
\[
 f(y)=y_{\rm direct}+\sum_a\min\{y_{G,a},y_{H,a}\}.
\]
Each nonzero emission at level $a$ has size $a$. Pairing emitting vertices across the hosts within each level realizes this much base score, discarding excess vertices. New bonuses can only help. The function $f$ is 1-Lipschitz in $\ell_1$.

Partition the vertices outside $M_Q$ into the retained stars and all remaining singletons. Ineligible vertices may serve as placeholders. For a pair of stars with eligible parents, explicitly pair the parents. Build a bipartite multigraph on their eligible children. An edge for a child pair earns its exact base and arm bonus in the direct coordinate. A child on either side may instead emit any allowed level by parallel edges to a private dummy on the opposite side. Leaving it unmatched emits nothing. Use Theorem~\ref{m} with accuracy $s$ and add the fixed parent score to every listed vector.

A group without an explicit parent match can choose emissions independently for all eligible vertices. Use Lemma~\ref{p} with accuracy $s$ on a chain of options, one layer per vertex. This includes singleton groups. In the outer matching each group is represented by one vertex. Use the listed star-pair vectors as parallel edge labels. Use the free group's options as edges to its private dummy. Apply Theorem~\ref{m} again with accuracy $s$ and select a listed vector maximizing $f$. The two levels prevent any repeated use of a vertex.

For comparison start with a pairing of score $P$. Make every parent-to-parent pair of retained stars explicit and make all child pairs earning a bonus explicit. For all other pairs emit their common base rounded down to the same level on both sides. The ideal vector has mass at most $2P$ and value at least $(1-s)P$. Replacing its inner and free-group choices by list entries costs at most $2sP$ in total absolute error, since all masses add. The new mass is at most $2(1+s)P$, so the outer list costs at most $2s(1+s)P$ more. The resulting score is at least $(1-6s)P$.

Lemma~\ref{bonus} now gives $C\ge(1-2s)(1-6s)P$. Use $13|X|/2\le sK$ and $B+U/2\le K$ to obtain the claimed bound.
\end{proof}

\begin{proof}[Proof of Theorem~\ref{pwapprox}]
Return the best solution over the three algorithms and all thresholds. By Lemmas~\ref{twochoices} and~\ref{third} and \eqref{eq:clean},
\[
 \max(A,D,C)\ \ge\ \frac{4A+D+2C}{7}
 \ \ge\ \frac57(B+U+L)-\frac{31}7sK
 \ \ge\ (5/7-8s)K .
\]
For $0<x\le1$, the difference $5/7-1/(7/5+x)=25x/(49+35x)$ exceeds $0.08x$. The choice of $s$ proves the factor. There are only constantly many thresholds for fixed $\varepsilon$. The core bounds are then fixed, the lists have logarithmic dimension and polynomial integral masses, and the two nested applications have polynomial running time. When $K=0$, one host has no edge and the algorithm returns the empty graph.
\end{proof}

The ideal inequalities alone give equality at $(B,U,L)=(4,2,1)$. It remains possible that graph structure or different algorithms yield better ratios. The proof of Lemma~\ref{pairs} uses pathwidth in an essential way. Attach a pendant edge to every middle vertex $w_i$ of $K_{2,t}$ with endpoints $u,v$. The bags $\{u,v,w_i\}$ can be arranged along a path with the leaf-edge bag hanging from the corresponding triple. This is a tree decomposition of width two, yet none of the common neighbors is private.

Together with Theorem~\ref{thm:main} and Proposition~\ref{ohard}, this gives the classification for equal fixed width bounds. For either treewidth or pathwidth, bound one admits a relative EPTAS. Every fixed bound at least two gives APX-completeness, already on bipartite graphs.

\FloatBarrier
\section{Further questions}
The difference between pathwidth two and treewidth two is already visible in a single bundle. In a path decomposition almost all common neighbors of the ends of a large bundle must be private. A tree decomposition can attach a new bag to each of these neighbors. Can one still beat a factor of two on two graphs of treewidth two? For pathwidth two, can one improve on $7/5$ by exploiting relations among the three parts of an optimum?

There is also a gap between the two kinds of weight restrictions. For a star forest with a fixed alphabet against a forest with unrestricted weights, Theorem~\stref{types} gives a quasi-polynomial scheme in general. Theorem~\ref{weighted} gives a polynomial scheme when both alphabets have bounded size. Does a fixed mixed alphabet on the source side alone suffice for a PTAS? A separate question is whether the positive treedepth cases admit schemes with a polynomial exponent independent of the accuracy.

\paragraph{Author contributions and use of artificial intelligence.}
The authors formulated the research questions, guided the investigation, contributed mathematical results, examined the proofs, helped refine the exposition and take full responsibility for this paper.

OpenAI's ChatGPT wrote the entire text of this paper. Its mathematical contributions included designing algorithms and reductions, formulating theorems and lemmas, developing and revising proofs, and searching for counterexamples. It also prepared the figures, designed and ran computational tests, checked the arguments and reviewed the related literature.

\subsection*{Guide to the appendices}\label{guidea}
\begin{center}
\small\renewcommand{\arraystretch}{1.14}
\begin{tabular}{@{}llr@{}}
\toprule
 & Result & Page \\\midrule
\ref{represent} & Exact representatives for all patterns of at most $k$ edges & \pageref{represent}\\
\ref{boundedexact} & Randomized exact algorithm for bounded branches and alphabets & \pageref{boundedexact}\\
\ref{spread} & Relative EPTAS parameterized by weight spread & \pageref{spread}\\
\ref{cap}, \ref{cater} & Bounded-degree comparisons and caterpillar bounds & \pageref{cap}\\
\ref{local} & Exact local assignment and its $e/(e-1)$ rounding & \pageref{local}\\
\ref{lift} & Disjoint copies and rounding half-integral solutions & \pageref{lift}\\
\ref{denominator}, \ref{grid} & Unbounded denominators and a sharp family for each grid & \pageref{denominator}\\
\ref{hierarchy} & A $5/4$ limiting gap for shared local marginals & \pageref{hierarchy}\\
\ref{listalternatives} & Alternative path potential and separation of heavy vertices & \pageref{listalternatives}\\
\ref{dense} & Dense-capacity quadratic matching & \pageref{dense}\\
\bottomrule
\end{tabular}
\end{center}

\appendix
\section{Exact algorithms and color-preserving compression}\label{appendixa}

The results below refine the forest arguments in three directions. We preserve all small patterns at once, solve bounded branches exactly with randomization, and give a relative scheme parameterized by the spread of the weights. The first uses Lemmas~\ref{lem:downward} and~\ref{lem:storage}, the second uses Lemma~\ref{lem:config}, and the third modifies both parts of Theorem~\ref{thm:main}.

\subsection{Keeping small patterns simultaneously}
If we ask only whether two forests have $k$ common edges, we can enumerate the possible witnesses and use color-coding~\cite{ayz}. We can also reduce the two hosts separately before learning which witness is needed.

\begin{proposition}\label{represent}
A forest $H$ has a subforest of order $2^{O(k)}$ preserving every isolate-free forest pattern with at most $k$ edges. One can compute such a representative in polynomial time.
\end{proposition}
\begin{proof}
Take $k\ge1$ and root $H$. Enumerate all rooted trees on at most $k+1$ vertices by balanced parenthesis words describing plane trees. This overcounts and gives at most $4^{k+2}$ choices. By Lemma~\ref{lem:downward} mark for each type up to $2k(k+1)+1$ distinct feasible roots, marking all if there are fewer. Apply Lemma~\ref{lem:storage} to their union with $B=k$ and $s_v=k+1$. The proof there uses at most $4^{k+1}$ branch types, polynomially many vertices per stored branch and at most $k$ ancestors per marked vertex at the relevant distances. Hence the order and the nonpolynomial factor in the running time are singly exponential.

In a given embedding root each component of the pattern at its highest image. First embed the types for which every feasible root was marked, keeping their original roots and forbidding all other roots in this first group. A connected downward image meeting another must contain the lower root, so the resulting copies are disjoint. Place the remaining components one by one. At most $2k$ vertices are occupied. Each forbids at most $k+1$ possible roots within distance $k$ above it, including itself. At least one marked root remains and every stored embedding there avoids all occupied vertices. The converse follows by inclusion. For $k=0$ the empty forest suffices.

If $|V(H)|<4^{k+2}$ keep $H$ itself. Otherwise the enumeration and storage take polynomial time even when $k$ is part of the input. Trimming to $k$ edges and deleting isolates proves the corresponding two-host kernel bound. To enumerate the patterns directly, append one artificial root to an ordered list of rooted components, using at most $2k+1$ vertices.
\end{proof}

\subsection{Exact matching of bounded branches}
The additive algorithm discards a few vertices at the roots of large components. Exact optimization must allow such a root to belong to a small residual piece even when it is unpaired.

\begin{proposition}\label{boundedexact}
For two forests of branch bound $B$ with at most $c$ distinct positive weights per side there is a randomized exact algorithm of running time $n^{f(B,c)}\poly(L)$. Its probability of finding an optimum is at least $2/3$ and can be amplified by repetition.
\end{proposition}
\begin{proof}
Use the component matching in Lemma~\ref{lem:config}. Keep the color of each edge, including the attachment edge of every branch. A residual type is a pair of colored trees on at most $1+B^2$ vertices with isomorphic underlying trees, together with a specified isomorphism. Each host declares the entire type and checks only its own colored tree. A paired record counts the color pairs earned by its distinguished piece. Both kinds of records count their declared residual types. There are constantly many coordinates for fixed $B,c$.

Enumerate the counts of each branch action up to $n$, testing the branch supplies as in Lemma~\ref{lem:config}. For an unpaired root either leave it unused or enumerate the at most $B^2$ branches it meets in its residual piece. Enumerate the piece with its precise embedding, all residual selections on the unused vertices of these branches, and then counts on all untouched branches. This covers all cases by disjointness. Retain a realizing record for each outcome. Pairing to dummy vertices on both sides converts partial component matchings to perfect ones, using an unpaired record on each real--dummy edge and the zero record on dummy--dummy edges. Parallel records are allowed.

For each residual type record the signed difference of its two counts and also the count on the first side. Require difference zero. Every optimum has such records, because unused fragments can be omitted. A balanced outcome can be realized by pairing equal declarations arbitrarily and applying their specified maps. The total counts and the distinguished color pairs determine the profit by rational arithmetic.

For completeness, the following determinant test uses the algebraic matching method of Mulmuley, Vazirani and Vazirani~\cite{mvv}. Add $n$ to each difference coordinate per edge. For a perfect matching of size $s$ subtract $sn$ from the corresponding totals afterwards. Replace entry $(i,j)$ by $\sum_{e:ij} X_e Y^{v_e}$, with one indeterminate per record and a monomial in the shifted vector $v_e$. In the determinant, distinct perfect matchings have distinct $X$-monomials, even for parallel records. A coefficient of $Y^v$ is therefore nonzero exactly for an attainable total.

Substitute independent uniform integers from $1$ to $6(s+1)^2$ for the $X_e$. The coefficient for a fixed optimal total survives with probability at least $1-s/[6(s+1)^2]$ by the polynomial identity bound. This bound follows by induction on the variables, conditioning on the leading coefficient in the last variable and counting its roots when nonzero. Recover the coefficients by interpolation on the integer grid from $0$ to $2sn$ in each coordinate. There are constantly many coordinates. Degrees, integer bit lengths of entries and determinants, and the bit lengths for rational interpolation are polynomially bounded for fixed $B,c$. Choose the best balanced nonzero coefficient. Expand along a row and choose a term with nonzero corresponding minor coefficient, decrement the required vector and repeat with the same substitution. This recovers a witness without further random tests. One may always return the empty solution if no coefficient survives.
\end{proof}

\subsection{Bounding the spread instead of the degree}
Let $K_0$ be the unweighted optimum on the two positive supports. When both have an edge, let $\kappa$ be the product of the two ratios of maximum positive weight to minimum positive weight. A star of high degree can contain many very different choices of leaf colors. We reserve several candidate centers for each rounded vector of multiplicities.

\begin{theorem}\label{spread}
Weighted forests admit a deterministic relative scheme in time $f(\kappa,1/\varepsilon)\poly(n,L)$. The conclusion also holds for fixed color alphabets with arbitrary strictly positive pair profits, using the ratio of largest to smallest profit as spread and including the two alphabet sizes as parameters.
\end{theorem}
\begin{proof}
Scale the minimum positive weight in each forest to one. Round down to powers of $1+\varepsilon/10$. This retains at least $1-\varepsilon/5$ of each product and uses at most $1+\lceil\log_{1+\varepsilon/10}\kappa\rceil$ values per side. In the pair-profit case scale the smallest profit to one and use the colors directly. Every profit is now in $[1,\kappa]$ and the optimum is at least $K_0$. Set $\eta=\varepsilon/(100\kappa)$. Write $c$ for the larger alphabet size.

\emph{First host.}
Use the host with smaller matching number and take $C,c_v,L_v$ as in Lemma~\ref{lem:smaller}. Write $L_{vi}$ for the number of private leaves of color $i$. Put $R=\lceil8/\eta\rceil$ and $J=\lceil1/\eta\rceil$. For each $T=R^j$, $0\le j<J$, keep the core and the first $\min(L_{vi},Tc_v)$ leaves of each color. For a power of two $q\le n$ enumerate all multiplicity vectors $r$ in multiples of $g=\max(1,\lfloor\eta q/c\rfloor)$ with $q/2\le\sum_i r_i<2q$. There are at most $P=(1+\lceil4c/\eta\rceil)^c$ choices. A vertex is eligible if $L_{vi}\ge r_i$ for all $i$ and $c_v\le2q/(RT)$. Reserve up to $J N_H(\lceil q/2\rceil)$ eligible centers, taking all if possible, and retain $r_i$ leaves of each color at each reserved center. Here $N_H(d)$ counts vertices of degree at least $d$. Use the union of all choices.

The base cost is at most $4K_0+12cK_0\sum_{j<J}R^j$. As at the end of Lemma~\ref{lem:smaller}, let $L_i,d_i$ be the two decreasing lists of private leaf counts and opposite degrees, padded with zeros. We have $\sum_i\min(L_i,d_i)\le9K_0$. For fixed $T$ the reservations cost at most
\[
 2JP\sum_i\ \sum_{\substack{q\ {\rm dyadic}\\q\le2\min(L_i,d_i)}} q
 \le 72JP K_0.
\]
In particular the order is bounded by a parameter-dependent multiple of $K_0$.

Take any comparison with $k$ edges and let $\ell_v$ count its selected private leaves at $v$. Some band $T<\ell_v/c_v\le RT$ has at most $k/J$ such edges. Drop them. At high centers $\ell_v>RTc_v$, discard selected core edges incident there, losing at most $k/R$. This isolates high stars from the base. Round each high star's counts down using $q\le\ell_v<2q$. Fewer than $\eta\ell_v$ leaves are lost when $g>1$, and none when $g=1$. The rounded profile is in the catalogue and its old center is eligible.

Keep each high star whose entire eligible set was reserved at its old center for now. For every other request make $J$ slots with its reserved pool. Hall's condition holds for all slots together. In any nonempty subset, let $q_*$ be the smallest scale. The corresponding pool has $J N_H(\lceil q_*/2\rceil)$ members. The requests have distinct original images in $H$ of at least this degree. Thus that pool covers the size of the subset. Assign distinct centers to all slots and choose one slot uniformly for each request. A fixed center is selected with probability at most $1/J$. Discard previously fixed stars hit by these choices at expected cost at most $k/J$. At a newly selected center $u$ drop incident base edges, at most $(T+1)c_u\le4q/R$ per request. Private bundles at distinct centers are disjoint. Realize each remaining leaf with its proper color, leaving the opposite embedding unchanged. The total expected loss is at most $(2/J+5/R+\eta)k\le4\eta k$. This proves existence inside the deterministic union.

\emph{Second host.}
Use Lemmas~\ref{lem:templates}--\ref{lem:larger} with colors included in the rooted branch types, including the color of the attachment edge. The branch count rounding uses the new finite number of types. The same bound on discarded branches holds because it depends on that count through the rounding step. The downward matching tests reject a pair of children if the incident colors differ. In the skeleton of Lemma~\ref{lem:storage}, pools are indexed by the colored branch and its attachment color. The replacements now preserve colors, and the bounds on the number of ancestors and occupied roots do not change. The rare-root construction, the distinct slots and the collision estimate of Lemma~\ref{lem:larger} therefore lose at most $5\eta$ times the comparison size. The two reductions leave hosts of order at most $C_* K_0$ for a computable parameter-dependent $C_*\ge1$ and lose at most $9\eta\kappa K_0$ profit.

\emph{Additive step.}
On forests of order at most $N$ divide profits by their maximum $W$. Use the residual declarations from Proposition~\ref{boundedexact}, taking one best isomorphism per pair of types. Let $h_i$ be its normalized profit, at most its edge count. Replace $e_i$ by $h_i$ in both resource coordinates of type $i$ in Lemma~\ref{lem:config}. The first coordinate records the normalized profit of the actual distinguished map. Include colors in every branch action. The branch supplies, the floor operation and the bound on mass by component order all persist. The floor loss is bounded by the sum of the maximum masses of the finitely many actions. For each declared type balance the two coordinates in the LP. Their minimum is the realizable profit after rounding, so the value remains 1-Lipschitz in the resource vector. Lemma~\ref{lem:round} applies to rational vectors. Hence the parameter choices in Lemma~\ref{lem:bounded-additive} apply with the new dimension and floor constant. In Theorem~\ref{thm:additive} choose the edge deletions by normalized profit or use the same bounds on the number of lost edges. Each costs at most one. The resulting additive error is at most $\alpha WN$ with fixed polynomial exponent for given alphabets and accuracy. Rational arithmetic uses polynomial bit length. Taking $\alpha=\varepsilon/(4\kappa C_*)$ bounds this last error by $\varepsilon K_0/4$. Adding the three losses proves the theorem.
\end{proof}

\section{Approximating a bounded part of a weighted optimum}\label{appendixb}
A useful comparison may have bounded degree even though neither host does. A second useful case occurs when only the part induced by the nonleaves of the target has bounded degree. These restrictions give different algorithms.

\subsection{A degree bound on the selected edges}
Write $K_d$ for the maximum value of a selected common forest of maximum degree at most $d$. We seek a bijection of high value. Completion of a partial bijection may create extra common edges.

\begin{proposition}\label{cap}
For two weighted forests a bijection worth at least $(1-\eta)K_d$ can be found deterministically in $f(d,1/\eta)\poly(n,L)$ time.
\end{proposition}
\begin{proof}
Assume $d\ge1$. In the comparison of value $K_d$ delete a cheapest edge-depth residue modulo $\lceil 6/\eta\rceil$. The resulting components have bounded order $B$ as in Theorem~\stref{degree}. Apply the pruning construction of Lemma~\stref{prune} to each host successively with $B/Q,p\le\eta/6$. In the normalization bound there, the maximum-weight edge from each comparison component on one side can be paired with its counterpart on the other side. These edges form a matching, so the sum of their products is at most $K_d$ even if some original pairings differed. This remains true after the first pruning. Each rerouting retains the abstract component before collisions are removed, and deleting colliding edges increases neither its degree nor its order. Therefore each pruning costs at most $2(\eta/6)K_d$ from the retained comparison. Both hosts now have bounded degree. Apply Theorem~\stref{degree} with error $\eta/6$ to their unrestricted optimum and complete the map. The six loss terms sum to at most $\eta K_d$.
\end{proof}

We apply the comparison in three situations. A star forest and a low-degree edge set in the same host may share vertices.

\begin{corollary}\label{cater}
For arbitrary positive weights there is a $(2+\varepsilon)$-approximation on two forests of bounded branch size. A partition into a star forest and a bounded-degree remainder on one side gives $3+\varepsilon$, and such partitions on both sides give $2+\varepsilon$. These last two bounds apply respectively to one and two caterpillar forests.
\end{corollary}
\begin{proof}
For a branch bound $B$, put $C=1+B^2$. As in Lemma~\ref{lem:config}, every comparison component failing to align two designated roots has order at most $C$. For each host component pair, solve the connected rooted problem by a maximum-weight matching of children at every paired vertex. The score for children $x,y$ is the product of the two parent-edge weights plus the already computed optimum below $x,y$. Subtrees of different children are disjoint, proving the recurrence from the leaves upwards. A maximum-weight matching of components therefore covers at least the aligned profit. Proposition~\ref{cap} with $d=C-1$ covers at least $1-\eta$ of the remaining profit.

With only one partition, use the star part against each parity of the other forest and take the better exact star solution. This covers half the profit using that part. All other selected edges have bounded degree. With two partitions, match the two star parts exactly. Every remaining selected edge belongs to at least one remainder, so the comparison degree is bounded by the sum of their degree bounds. Use Proposition~\ref{cap} in each case. If $V$ is the better value, the first part is at most $V$, $2V$, or $V$ respectively, and the remainder at most $V/(1-\eta)$. Taking $\eta=\varepsilon/(1+\varepsilon)$ gives the stated bounds. In a caterpillar separate the edges of the spine from its pendant stars, putting any isolated edge in the star part.
\end{proof}

\subsection{Local assignment on the nonleaf core}
Here the source is an arbitrary weighted star forest. Each of its nontrivial stars is a separate identity. The core of a nontrivial target tree is the tree induced by its vertices of degree at least two, choosing one endpoint for a single edge. All other vertices are private leaves. A selected star can be centered in the core. Indeed, if centered at a private leaf it has only one edge, whose orientation can be reversed.

\begin{theorem}\label{local}
A star forest against a target forest of core degree at most $D$ admits a deterministic $(e/(e-1)+\varepsilon)$-approximation in $f(D,1/\varepsilon)\poly(n,L)$ time. With at most $b$ core vertices per component the factor is $e/(e-1)$ in $f(b)\poly(n,L)$ time. With core vertex cover at most $k$ per component the latter factor holds in $n^{O(k+1)}\poly(L)$ time. For one such component optimization is exact, even with nonnegative prices for using identities.
\end{theorem}
\begin{proof}
\emph{Small core.}
Choose the possible centers in the core. Designate each other core vertex unused or reserved as a leaf of an adjacent possible center. There are at most $(b+2)^b$ patterns. A possible center also has all its original private leaves. Assign distinct source identities by partial bipartite matching to these centers, with profits given by the sorted dot products on the available edges, subtracting any use price. Empty assignments are allowed. The available leaf sets are disjoint. Every normalized solution occurs in such a pattern and sorting can only improve it.

\emph{Small vertex cover.}
A singleton core is immediate. Otherwise take a vertex cover $S$ of size at most $k$, found by enumeration, and add all core vertices outside $S$ of core degree at least two to form $B$. For the added set $X$, all its neighbors belong to $S$, and $2|X|\le |S|+|X|-1$ by acyclicity. Thus $|B|\le2k-1$. Paths between vertices of $S$ lie in $B$, and each remaining core vertex $u$ has a unique core neighbor in $B$.

For each vertex of $B$ guess its role as unused, center or leaf. For every center there guess its source identity. For a leaf guess its adjacent selected center, that center's identity if outside $B$, and the exact source leaf slot paired to this edge. Check consistency, distinct identities for different centers and distinct slots within each identity. There are $n^{O(k)}$ guesses. A forced outer center already uses its only adjacent vertex of $B$ and can fill its remaining slots optimally from its private leaves by sorting. Record these rewards and all fixed-edge profits, subtracting each fixed identity's price once.

The remaining resources are the unforced outer core vertices and the private leaves of the centers in $B$. The items are the unused identities and the unfilled individual slots at those centers. An outer vertex can take an unused identity using its own private leaves for a sorted reward less the price, or serve as a leaf in one slot of its adjacent center for the corresponding edge product. An original private leaf can only fill a slot at its parent. A partial bipartite matching suffices. These choices use disjoint vertices and slots, and every normalized packing induces such choices. A guessed center assigned no edges can be dropped, which can only save its nonnegative price. An optimal packing occurs in a guess having no empty forced center. This proves exact local optimization.

\emph{Several components.}
Use the separable assignment rounding of Fleischer et al.~\cite{fgms}. Here are the details for these local descriptions. In each component give each pattern a nonnegative variable $z$, with sum at most one. Use matching variables with all row and column sums at most the pattern's $z$. A fixed identity consumes $z$ and any free identity consumes its matching column sum. Across all components require total consumption at most one for each identity. Maximize the sum of fixed rewards times $z$ and the linear matching rewards without prices. This polynomial-size LP for fixed bounds includes every integral solution.

Decompose each positive scaled matching after division by $z$ into a convex combination of matchings. For example, complete a substochastic matrix $X$ to a doubly stochastic one with diagonal deficit blocks and lower right block $X^{\mathsf T}$. Repeatedly subtract the minimum entry of a perfect matching in the positive support. Equal row and column sums give Hall's condition until the matrix vanishes, and each step exhausts an entry. Use the resulting probabilities times $z$ and an empty outcome for remaining probability. Independently sample one local outcome per component. For each repeated identity keep only its most profitable copy.

For a threshold $t>0$ and fixed identity let $p_j$ be the probability that component $j$ provides profit at least $t$. Their sum $p$ is at most one. The probability of retaining such a profit is
\[
 1-\prod_j(1-p_j)\ge1-\exp(-p)\ge(1-1/e)p.
\]
Integrating over thresholds and summing over identities proves the guarantee. Conditional expectations are computed exactly from these products at the finitely many supported rewards, fixing one component at a time without decreasing expected total. The decomposition and comparisons use polynomial bit length.

\emph{Bounded core degree.}
Root the original cores, delete in each the core edges of a common child-depth residue modulo $h$ and retain all original private leaves. Trying all residues loses at most $K/h$ for the best choice. The resulting blocks have at most $1+D+\cdots+D^h$ original core vertices. The small-core construction applies with these original vertices even if some have become leaves. Choosing $h$ with $\tfrac{e}{e-1}\tfrac{h}{h-1}\le\tfrac e{e-1}+\varepsilon$ completes the proof.
\end{proof}

\section{The relaxation for individual star choices}\label{appendixc}
We retain the identities of source stars even when two profiles are equal. An \emph{option} $o$ specifies an identity and a nonempty star in the target forest with at most as many leaves. Its reward $w_o$ is the sorted dot product. Write $V_o$ for its target vertices and $i(o)$ for its identity. By Lemma~\stref{port}, integral selections give exactly the original optimum $I$. Write $F$ for the optimum of
\begin{equation}\label{optionlp}
 \max\sum_o w_o x_o,\quad
 \sum_{o:i(o)=i}x_o\le1,\quad
 \sum_{o:v\in V_o}x_o\le1,\quad x_o\ge0
 \qquad(\text{all }i,v).
\end{equation}
For an integer $q\ge1$ write $F_q$ for the optimum when every $qx_o$ must be integral. An upper certificate consists of nonnegative prices on identities and target vertices such that each option is covered by the sum of the prices it uses. The sum of all prices bounds $F$.

\subsection{Copies, rounding and denominators}
The grid condition is particularly simple on a forest. It permits independent choices of which copy of each host to use.

\begin{proposition}\label{lift}
The optimum on $q$ disjoint copies of each host equals $qF_q$. For $k$ source identities this yields an exact algorithm in $2^{O(qk)}\poly(qn,L)$ time. From any supplied half-integral solution one can deterministically recover at least two thirds of its reward in polynomial time.
\end{proposition}
\begin{proof}
Project a packing on the copies to the original hosts and divide the multiplicities by $q$. The loads are feasible. Conversely make $qx_o$ occurrences. Assign different copies of each source identity to its occurrences. Root the target trees and process target subtrees in order of increasing depth of their highest vertices. Each earlier intersecting subtree contains the highest vertex of the current subtree, by connectedness. At most $q-1$ earlier occurrences can use this vertex. Assign an unused target copy and continue. These two independent assignments are compatible because each occurrence is free to choose its paired copies. The exact running time follows from Theorem~\stref{exact} since the source matching number is at most $qk$.

For a half-integral solution take the doubled occurrences and join any two sharing a vertex or an identity. The target intersections alone form a forest, since in the preceding order each new subtree has at most one earlier neighbor. Identity conflicts add a matching. In every nonempty induced subgraph on $t$ vertices there are at most $t-1+t/2$ edges, so some vertex has degree at most two. Repeated removal and reverse greedy coloring give three independent sets. The best has at least a third of the doubled reward.
\end{proof}

We next give a family where every optimum requires a large denominator. In this and the next two constructions the target has center $c$ and arms $c u_j v_j$, $1\le j\le M$. Call $cu_j$ a spoke and $u_jv_j$ a pendant. The source contains a star $A$ with $M$ unit edges.

\begin{proposition}\label{denominator}
For every $M\ge4$ there is an instance in which the coefficient of one option in every LP optimum has reduced denominator at least $M-1$ whenever it is rational.
\end{proposition}
\begin{proof}
Give spokes weight $M$, pendants weight one and add one single-edge identity $B$ of weight $M$. Give the full $A$ at $c$ mass $(M-1)/M$. Spread $B$ uniformly among the arms with total spoke mass $1/M$ and total pendant mass $(M-1)/M$. Each middle vertex receives load $(M-1)/M+1/M$, and the center and $B$ are tight. The reward is $M^2+M-1$.

Give $c$ price $M(M-1)$, each $u_j$ price one, $B$ price $M-1$ and all others zero. Both forms of $B$ are tight. For $A$ on $d$ spokes the slack is $(M-1)(M-d)$. A pendant is tight and a two-edge option centered at $u_j$ has strictly positive slack, since $M(M-1)+1>M+1$. Thus the upper certificate has the same value. In any optimum only the full $A$ at $c$ and its single pendants can have positive mass among the $A$ options. Let these masses be $x,z$, respectively. All $u_j$ and $B$ are tight, so $Mx+z+1=M$ and $0\le z\le1-x$. Consequently
\[
 (M-2)/(M-1)\le x\le (M-1)/M.
\]
A rational strictly below one with denominator $q$ is at most $1-1/q$, proving the claim.
\end{proof}

The next example gives the exact price of requiring a prescribed denominator on one family. It concerns extraction from the full LP.

\begin{proposition}\label{grid}
For each fixed $q\ge1$ there are instances with $I=F_q$ and $F_q/F$ tending to $4q/(4q+1)$. For $q=2$ this limit is $8/9$.
\end{proposition}
\begin{proof}
Take $k\ge1$, $M=2qk+1$, $S=qk+1$, $W=S+1$, $r=W(S-1)$ and $H=MS+k$. Give each spoke weight $S$, each pendant weight one, and add $k$ single-edge identities of weight $W$. Use $A$ on $M-k$ spokes and the other identities on the remaining pendants for reward $H$.

For a fractional solution give the full $A$ mass $(M-k)/M$. For each other identity distribute total mass $1/M$ uniformly on spokes and the remaining $(M-1)/M$ uniformly on pendants. Center and middle loads equal one. The reward is $H+kr/M$. Price $c$ at $r$, every $u_j$ at $t=S-r/M$, each new identity at $W-t$ and the rest at zero. These prices are feasible. The new identities are tight on both kinds of edge. For $A$ the price on $d$ spokes is $dS+r(1-d/M)$, while $t\ge1$ and $r+t\ge S+1$ cover the other choices. Summing gives $F=H+kr/M$.

Let $x$ be the mass of $A$ options using only spokes, identifying the two orientations of a single edge. If $x=1$, the other identities use only pendants of total mass $b\le k$, so middle-vertex loads give reward at most $S(M-b)+Wb\le H$. Otherwise $x\le1-1/q$ on the grid. Let $z$ be the mass of other $A$ options touching $c$. The $A$ reward is at most $xMS+(1-x)+zS$. The other reward is at most $kW+(1-x-z)r$ by the center load. As $r\ge S$ the sum is at most
\[
 xMS+(1-x)(1+r)+kW.
\]
The slope is $MS-1-r=qkS>0$. At $x=1-1/q$ the expression is $H$. This proves $I=F_q=H$. Now $H=2q^2k^2+O_q(k)$ and $kr/M=(q/2)k^2+O_q(k)$, as required.
\end{proof}

\subsection{What a fixed number of exact identity constraints can see}
We strengthen the relaxation using the port states of Lemma~\stref{port}, giving every identity its own type. In a target packing allow an identity to occur several times using a fresh copy each time. Impose expected usage at most one per identity. For every subset of at most $h$ identities require a distribution on such packings in which each specified identity is used at most once in every realization. All these distributions must have the same state marginals at every port and the same joint state marginals at the two ends of every port-forest edge. In particular their expected rewards and usages agree. Denote the best reward by $P_h$. Projection to expected option multiplicities gives $I\le P_h\le F$. Conversely at level zero the target coloring argument in Proposition~\ref{lift} applied to a common denominator gives a distribution by choosing a uniform copy, so $P_0=F$.

For fixed $h$ the constraints have a polynomial formulation. Root the port tree and carry a mask of specified identities completed in each subtree, recording an occurrence once at the last port of its center. Combine only disjoint masks, including the local completion. Record a variable for every allowed transition, and equate incoming and outgoing state totals along every link, with total mass one at a dummy root joining components in a binary tree. These local marginals decompose into a distribution by conditioning recursively on each positive parent state. Project each system to the common port and adjacent-pair marginals. This uses $n^{h+O(1)}2^{O(h)}$ variables and constraints.

\begin{proposition}\label{hierarchy}
For every fixed $h$ there are instances with $P_h/I\longrightarrow5/4$. On the same family a supplied half-integral optimum of~\eqref{optionlp} has $I/F\longrightarrow4/5$.
\end{proposition}
\begin{proof}
Let $s\ge2$, $M=2s$, $a=s+1-1/s$. Add $s$ one-edge identities $B_i$ of weight $a$. Give spokes weight one and pendants weight $1/a$. The full $A$ gives $M$. If $A$ uses $d$ spokes at $c$, at most $M-d$ other arms can contribute, each at most one. If $A$ uses both edges of an arm the bound is $1+1/a+s\le M$. If $A$ uses just a pendant or is absent the bound is $1/a+a+s-1\le M$. Thus $I=M$.

\begin{figure}[!htbp]\centering
\begin{tikzpicture}[scale=.87]
\foreach \x/\txt in {0/{Target},5.5/{Full $A$},11/{Six $B$ occurrences}}{
\begin{scope}[shift={(\x,0)}]
\foreach \i in {0,...,5}{
  \pgfmathsetmacro{\ang}{30+60*\i}
  \draw[gray!55] (0,0)--(\ang:2);
  \ifdim\x pt>8pt
     \ifnum\i=0 \draw[keep] (0,0)--(\ang:1);\else \draw[keep] (\ang:1)--(\ang:2);\fi
  \else
     \ifdim\x pt>1pt \draw[inkline] (0,0)--(\ang:1);\fi
  \fi
  \node[mid] at (\ang:1){};\node[mid] at (\ang:2){};
}
\node[v] at (0,0){};
\node[font=\small] at (0,-2.5){\txt};
\end{scope}}
\node[above left,font=\footnotesize] at (0,0){$c$};
\node[above,font=\footnotesize] at (30:1){$u_1$};
\node[above,font=\footnotesize] at (30:2){$v_1$};
\end{tikzpicture}
\caption{The half-integral example with $s=3$. Give the blue option in the middle mass $1/2$. Each green edge on the right is a separate option of mass $1/2$. Assign two green options to each of the three one-edge identities.}\label{fig:half}
\end{figure}
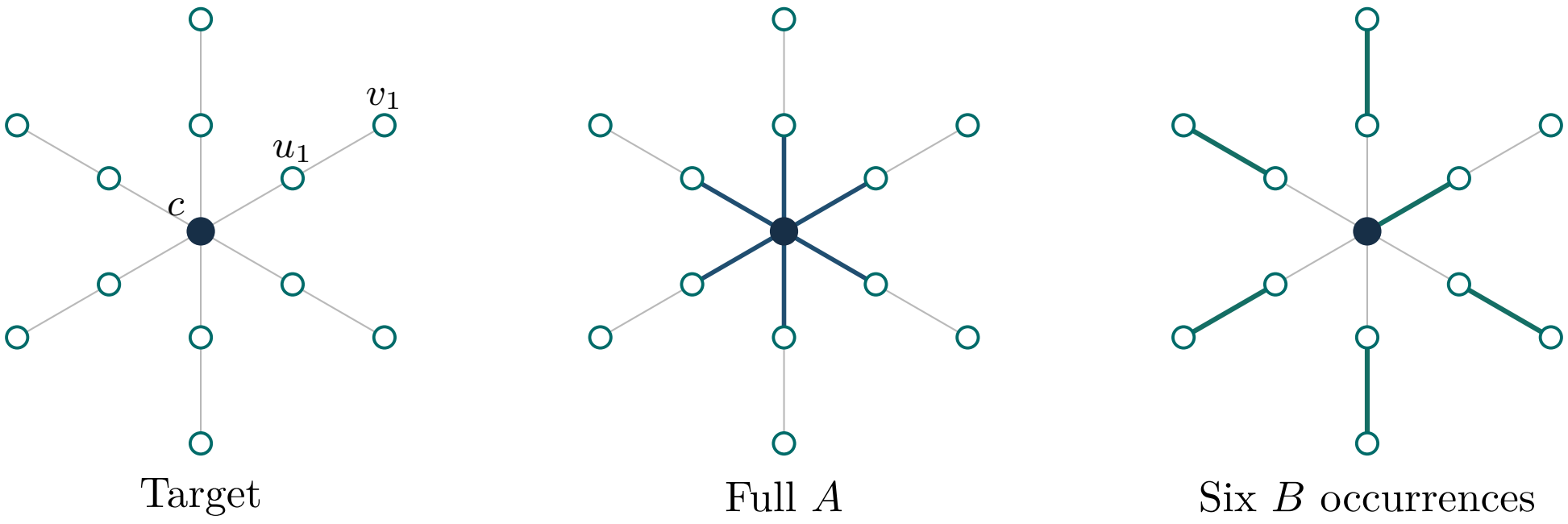

Use the full $A$ with mass $1/2$ as in Figure~\ref{fig:half}. Assign half-mass occurrences on one spoke and the other $M-1$ pendants, two occurrences to each $B_i$. Each middle vertex has load one, as does $c$. The reward is $M+(a-1)/2$. Give $c$ price $a-1$, each $u_j$ price $t=1-(a-1)/M$, each $B_i$ price $1-t$ and all remaining objects zero. For $B_i$ both choices are tight. For $A$ on $d$ spokes the slack is $(a-1)(1-d/M)$. The inequalities $t\ge1/a$ and $a-1+t\ge1+1/a$ follow from $s\ge2$ and $a=s+1-1/s$. This proves $F=M+(a-1)/2$.

Fix $1\le h<s$ and mark any $h$ of the $B_i$. Set $x=(M-s)/(M-h)$. With probability $x$, choose $h$ free arms uniformly. Put $A$ on the remaining spokes, and put the marked identities by uniform bijection on the free pendants, centered at their tips $v_j$. With probability $1-x$, choose a uniform arm and a uniform identity for its spoke, centered at $c$. Fill every other pendant, placing the marked identities still needed uniformly without repetition first and filling the remaining positions independently and uniformly from the unmarked identities. Every marked identity occurs once. Each unmarked identity has unconditional expected count $(1-x)(M-h)/(s-h)=1$.

Every $B_i$ has probability $(1-x)/s$ of being central and uniform expected pendant count over the arms for the rest of its unit usage. The entire state sequence at $c$ is independent in law of which identities were marked. Each $u_j$ is a leaf whose states record which edge is incoming, with no identity of its center. Thus the joint states on $cu_j$ are determined in law by the central choice. On $u_jv_j$ the state at $u_j$ for a used pendant is the same for every identity. The uniform pendant marginals determine this joint law and the states at $v_j$. These checks also give the internal adjacent-port marginals. Hence all required distributions have identical local data. Any smaller set, including one containing $A$, is covered by extending its marked $B_i$ to $h$.

The expected reward is $x(M-h)+s+(1-x)(a-1)=M+(1-x)(a-1)$. Dividing by $M$ gives limit $5/4$, and the upper bound $F/M$ has the same limit. This applies also to $h=o(s)$. The conclusion concerns the specified local marginals. It imposes no bound on algorithms using additional global information.
\end{proof}

\section{Two other ways to construct the lists}\label{listalternatives}
These variants give the same guarantees as Lemma~\ref{p} and Theorem~\ref{m}. The first uses absolute terminal error. The second keeps every heavy edge of the comparison in the favorable coloring.

\paragraph{Absolute terminal error.}
In Lemma~\ref{p} take $b=\lceil10/\alpha\rceil$, $R=db^2$, and again handle $m\le R$ exactly. For $m>R$ put $p=R/m$. Guess $u$ as before and set $a=u/p$. For $u=\lfloor pz\rfloor$ the error $\|z-a\|_1$ is at most $m/b^2$. Use terminal cost $\|Y/p-a\|_1$ and absorbing overflow cost $2m$ once the sample count exceeds $2R$. On the fixed comparison the unrestricted count has mean $R$ and variance at most $R$, so overflow has probability at most $1/R$ by Chebyshev's inequality. The sum of coordinate variances is also at most $R$. Hence the minimum expected cost satisfies
\[
 V_{\rm start}\le m/b^2+\sqrt{dR}/p+2m/R .
\]
After $i$ unit emissions use the potential
\[
 V+\frac{\|Y-pX\|_2^2+(m-i)p(1-p)}{pb}.
\]
As before, take a minimizing arc and a supported sampling outcome of no larger potential. Its initial value is at most $3m/b<2m$ for the good guess, so it never overflows. At the end $\|Y/p-a\|_1\le3m/b$ and $\|Y-pX\|_2^2\le3R$. Thus the true error is at most $3m/b+\sqrt{3dR}/p+m/b^2<\alpha m$. As in the original construction we skip guesses whose extraction overflows.

\paragraph{Separating all heavy endpoints.}
Take $\theta,k,m$ and the set $S$ of at most $k$ heavy endpoints as in Theorem~\ref{m}. Choose $p_0=2^{-a}\in[\theta/32,\theta/16]$. Give each of the $N$ vertices $a$ distinct bit positions disjoint from all others and color it black when all its bits are one. Take the smallest power of two $Q\ge4aNp_0^{-(k+1)}$. Enumerate all $x,y$ in a field of order $Q$, using bits $\lambda(xy^j)$ for $0\le j<aN$ and a fixed nonzero binary linear functional $\lambda$. An irreducible binary polynomial of degree $\log_2 Q$ can be found by enumeration and trial division in polynomial time in $Q$. Since $k=O_\alpha(\log(n+2))$, this is polynomial for the fixed parameters.

Every nonempty parity has absolute sign expectation at most $aN/Q$. Indeed, the associated nonzero polynomial in $y$ has fewer than $aN$ roots, and for each nonroot a uniform $x$ makes the parity uniform. Expanding the product of the bit indicators in signs, its nonconstant coefficients have total absolute value at most one. Every prescribed pattern on a subset of bits thus has probability within $\gamma=p_0^{k+1}/4$ of uniform. For $t=|S|$, the event that all $S$ are black has probability at least $p_0^t-\gamma>0$. Given that event any other vertex is black with probability at most
\[
 (p_0^{t+1}+\gamma)/(p_0^t-\gamma)\le2p_0.
\]
The expected light mass touching black is at most $4p_0m\le\theta m$. For a favorable coloring retain every heavy comparison edge. Enumerate in addition a $k$-perfect hash family on the vertices~\cite[Theorem 3(iii)]{nss}, or use the identity if $N<k$. Some hash is injective on $S$. The heavy path construction now uses subsets of used hash values on black vertices, and the light matching uses only white vertices. The remaining proof and the error budget of Theorem~\ref{m} apply without change.

\section{A capacitated correspondence}\label{capacity}
We finish with an extension of~\eqref{eq:objective} in which every vertex can have several partners. Let $G,H$ have the same order $n\ge2$ and let every cross pair be allowed. A feasible correspondence is a simple bipartite graph of maximum degree at most $b$, $1\le b\le n$. It represents a source edge and a target edge if its restriction to their four endpoints contains a perfect matching. The unduplicated score counts their weight product once if represented. The duplicated score counts it once per representing orientation. There are no loops. Nanta, Suppakitpaisarn and Sripratak~\cite{nanta} give an $O(\sqrt{bn})$ randomized guarantee for quadratic $b$-matching. The following direct bound is useful for dense capacities.

\begin{proposition}\label{dense}
For either scoring convention there is a deterministic approximation factor
\[
 \frac{n(n-1)^2}{b[b(n-2)+1]}=O\big((n/b)^2\big).
\]
For the unduplicated convention the algorithm can also guarantee a fraction $1-4(n-b)(n-b-1)/(n(n-1))$ of the sum of all edge-pair products. In particular this case is exact for $b=n-1$, and both cases are exact for $b=n$.
\end{proposition}
\begin{proof}
Use the union of $b$ distinct cyclic perfect matchings and randomly permute the two sides independently. Let $W$ be the product of the sums of the two lists of edge weights. For a fixed orientation the probability that its two links occur is
\[
 p_b=\frac{nb(nb-2b+1)}{n^2(n-1)^2}.
\]
Indeed there are $nb$ choices for the first link and $nb-2b+1$ for the second in neither its row nor its column. One fixed orientation per edge pair gives expected value $p_bW$ as a lower bound on the unduplicated expectation. The actual duplicated expectation is $2p_bW$. The respective optima are at most $W$ and $2W$.

For the additional bound put $q=n-b$. Failure of both orientations in a two-by-two submatrix requires a completely forbidden row or column. Each of the four events has probability $q(q-1)/(n(n-1))$ by regularity of the complement. Apply the union bound and sum with the nonnegative edge products. Finally expose the two permutations one vertex at a time, always maximizing the conditional expectation of the desired score. For each edge pair at most four labels remain to be exposed, so exact enumeration on those labels gives that conditional expectation in polynomial time. The resulting score attains both applicable lower bounds.
\end{proof}
Taking the better output with the randomized algorithm of~\cite{nanta} gives the smaller bound in expectation for the corresponding objective. Either convention can also be converted to the other at cost at most two, since each represented pair has one or two orientations.

\FloatBarrier
\phantomsection

\end{document}